\documentclass{aa}  

\def\comments{true}

\ifx\comments\undefined
\def\PP#1{}
\def\AJ#1{}
\def\EC#1{}
\def\CB#1{}
\def\TM#1{}
\def\JS#1{}
\def\FA#1{}
\def\LE#1{}
\def\AB#1{}
\def\LE#1{}
\def\UB#1{}
\def\LW#1{}
\def\GS#1{}
\else
\def\PP#1{{\color{blue} \textsl{\small $^{[PP]}[$#1$]$}}}
\def\EC#1{{\color{green} \textsl{\small $^{[EC]}[$#1$]$}}}
\def\AJ#1{{\color{red} \textsl{\small $^{[AJ]}[$#1$]$}}}
\def\CB#1{{\color{orange} \textsl{\small $^{[CB]}[$#1$]$}}}
\def\TM#1{{\color{red} \textsl{\small $^{[TM]}[$#1$]$}}}
\def\JS#1{{\color{brown} \textsl{\small $^{[JS]}[$#1$]$}}}

\def\FA#1{{\color{gray} \textsl{\small $^{[FA]}[$#1$]$}}}
\def\AB#1{{\color{green} \textsl{\small $^{[AB]}[$#1$]$}}}
\def\LE#1{{\color{red} \textsl{\small $^{[LE]}[$#1$]$}}}
\def\UB#1{{\color{orange} \textsl{\small $^{[UB]}[$#1$]$}}}
\def\LW#1{{\color{purple} \textsl{\small $^{[LW]}[$#1$]$}}}
\def\GS#1{{\color{brown} \textsl{\small $^{[GS]}[$#1$]$}}}
\fi

\newcommand{\beforeReferee}[1]{}
\newcommand{\afterReferee}[1]{{#1}}

\newcommand{\ignoreThis}[1]{ }
\def\quoting#1{`#1'}

\makeatletter
\DeclareRobustCommand*{\fieldName}[1]{%
  \begingroup\@fieldName\scantokens{\texttt{\small {#1}}\noexpand}\endgroup}
\begingroup\lccode`\~=`\_\relax
   \lowercase{\endgroup\def\@fieldName{\catcode`\_=\active \let~\_}}
\makeatother

\newcommand\gaia{\textit{Gaia}\xspace}

\newcommand{\orcit}[1]{\protect\href{https://orcid.org/#1}{\protect\includegraphics[width=8pt]{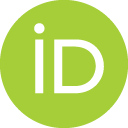}}}

\newcommand\secref[1]{Sect.~\ref{#1}}

\newcommand\figref[1]{Fig.~\ref{#1}}

\newcommand\tabref[1]{Table~\ref{#1}}

\bibpunct{(}{)}{;}{a}{}{,} 

\usepackage{graphicx}
\usepackage{txfonts}
\usepackage{hyperref}
\usepackage{booktabs} 
\usepackage{longtable}
\usepackage{xcolor}
\usepackage[T1]{fontenc}
\usepackage[utf8]{inputenc}

\def\arxivprefixe{arXiv}
\def\arxivprefixesep{:}

\bibpunct{(}{)}{;}{a}{}{,}

\def\deg{\ensuremath{^\circ}}

\providecommand{\Msun}{\,\ensuremath{{\cal M}_{\odot}}\xspace}

\newcommand\gdr[1]{\gaia~DR#1}

\def\gmag{\ensuremath{G}\xspace}

\def\a0{\ensuremath{A_{\rm 0}}\xspace}

\def\apjl{ApJ}%
\def\apjs{ApJS}%
\def\ao{Appl.~Opt.}%
\def\aap{A\&A}%
\def\ltsim{\ifmmode\stackrel{<}{_{\sim}}\else$\stackrel{<}{_{\sim}}$\fi}
\def\arraybackslash{\let\\\tabularnewline}

\newcommand{\dmTable}[1]{\href{https://geapre.esac.esa.int/archive/documentation/GDR4/Gaia_archive/chap_datamodel/sec_dm_main_source_catalogue/ssec_dm_#1.html}{\fieldName{#1}}}

\makeatletter
\DeclareRobustCommand*{\fieldName}[1]{%
  \begingroup\@fieldName\scantokens{\texttt{#1}\noexpand}\endgroup}
\begingroup\lccode`\~=`\_\relax
   \lowercase{\endgroup\def\@fieldName{\catcode`\_=\active \let~\_}}
\makeatother

\makeatletter
\newcount\strlen
\def\getstrlen#1{%
	\strlen=0
	\expandafter\count@chars#1\relax
}
\def\count@chars#1{%
	\ifx#1\relax
	\else
	\advance\strlen by 1
	\expandafter\count@chars
	\fi
}

\newcount\charcount
\newcount\groupmod
\newcommand{\num}[1]{%
	\begingroup
	\getstrlen{#1}%
	\groupmod=\strlen
	\divide\groupmod by 3
	\multiply\groupmod by 3
	\advance\groupmod by -\strlen
	\groupmod=-\groupmod
	\ifnum\groupmod=0
	\groupmod=3
	\fi
	\charcount=0
	\def\tempnum{}%
	\def\finalnum{}%
	\expandafter\group@print#1\relax
	\mbox{\finalnum}%
	\endgroup
}

\def\group@print#1{%
	\ifx#1\relax
	\else
	\advance\charcount by 1
	\edef\tempnum{\tempnum#1}%
	\ifnum\charcount=\groupmod
	\ifx\finalnum\empty
	\edef\finalnum{\tempnum}%
	\else
	\edef\finalnum{\finalnum\space\tempnum}%
	\fi
	\def\tempnum{}%
	\groupmod=3
	\charcount=0
	\fi
    \expandafter\group@print
	\fi
}
\makeatother

\begin{document}

\title{Gaia DR4: Astrometric Binary Processing}
   \author{F.~Arenou\orcit{0000-0003-2837-3899}\inst{\ref{inst:unidia},\ref{inst:lira}}\fnmsep\thanks{Corresponding author: frederic.arenou@obspm.fr}
        \and P.~Panuzzo\orcit{0000-0002-0016-8271}\inst{\ref{inst:unidia},\ref{inst:lira}}
        \and N.~Leclerc\orcit{0009-0001-5569-6098}\inst{\ref{inst:unidia},\ref{inst:lira}}
        \and J.-L. Halbwachs\orcit{0000-0003-2968-6395}\inst{\ref{inst:stras}}
        \and S.~Faes\orcit{0009-0005-3013-7774}\inst{\ref{inst:unidia},\ref{inst:lira}}
        \and W.~Roux\orcit{0000-0002-7816-1950}\inst{\ref{inst:cnes}}
        \and U. Bastian\orcit{0000-0002-8667-1715}\inst{\ref{inst:ari}}
        \and P.~Gavras\orcit{0000-0002-4383-4836}\inst{\ref{inst:rhea}}
        \and H.~Steidelm\"uller\inst{\ref{inst:lohr}}
        \and S.~Klioner\orcit{0000-0003-4682-7831}\inst{\ref{inst:lohr}}
        \and E.~Gerlach\orcit{0000-0002-9533-2168}\inst{\ref{inst:lohr}}
        \and R.~Geyer\orcit{0000-0001-6967-8707}\inst{\ref{inst:lohr}}
        \and J.~Hern\'{a}ndez\orcit{0000-0002-0361-4994}\inst{\ref{inst:esac}}
        \and M.~Ramos-Lerate\orcit{0009-0005-4677-8031}\inst{\ref{inst:tpz}}
        \and C. Babusiaux\orcit{0000-0002-7631-348X}\inst{\ref{inst:ipag}}
        \and J.-B.~Delisle\orcit{0000-0001-5844-9888}\inst{\ref{inst:unige}}
        \and B.~Holl\orcit{0000-0001-6220-3266}\inst{\ref{inst:unige}}
        \and J.~Sahlmann\orcit{0000-0001-9525-3673}\inst{\ref{inst:esac}}
        \and D.~S{\'e}gransan\orcit{0000-0003-2355-8034}\inst{\ref{inst:unige}}
        \and Y.~Damerdji\orcit{0000-0002-3107-4024}\inst{\ref{inst:craag}}
        \and N.~Bauchet\inst{\ref{inst:gepi}}
        \and G.~Cassam-Chena\"i\inst{\ref{inst:gepi}}
        \and D.~Teyssier\orcit{0000-0002-6261-5292}\inst{\ref{inst:esac},\ref{inst:tpz}} 
        \and A.~Barbier\orcit{0009-0004-0983-931X}\inst{\ref{inst:cnes}}
        \and D.~Mohamed\inst{\ref{inst:cnes}}
        \and A.~Polidoro\inst{\ref{inst:cnes}}
        \and D.~Pourbaix$^\dagger$\orcit{0000-0002-3020-1837}\inst{\ref{inst:ulb}}
        }

   \institute{UNIDIA, Observatoire de Paris, Universit{\'e} PSL, CNRS, 5 Place Jules Janssen, 92190, Meudon, France\label{inst:unidia}
    \and LIRA, Observatoire de Paris, Universit{\'e} PSL, Sorbonne Universit{\'e}, Universit{\'e} Paris Cit{\'e}, CY Cergy Paris Universit{\'e}, CNRS, 92190 Meudon, France\label{inst:lira}
   \and Universit\'e de Strasbourg, CNRS, Observatoire astronomique de Strasbourg, UMR 7550, 11 rue de l'Universit\'e, 67000 Strasbourg, France\label{inst:stras}
   \and CNES Centre Spatial de Toulouse, 18 avenue Edouard Belin, 31401 Toulouse Cedex 9, France\label{inst:cnes}
   \and Astronomisches Rechen-Institut, Zentrum f{\"u}r Astronomie der Universit{\"a}t Heidelberg, M{\"o}nchhofstr. 12-14, 69120 Heidelberg, Germany\label{inst:ari}
   \and Starion for European Space Agency (ESA), Camino bajo del Castillo, s/n, Urbanizaci{\'o}n Villafranca del Castillo, Villanueva de la Ca{\~n}ada, 28692 Madrid, Spain\label{inst:rhea}
   \and Lohrmann Observatory, Technische Universität Dresden, Mommsenstr. 13, 01062 Dresden, Germany\label{inst:lohr}
   \and European Space Agency (ESA), European Space Astronomy Centre (ESAC), Camino bajo del Castillo, s/n, 28692 Villanueva de la Cañada, 28692 Madrid, Spain\label{inst:esac}
    \and Telespazio UK S.L. for European Space Agency (ESA), European Space Astronomy Centre (ESAC), Camino bajo del Castillo, s/n, 28692 Villanueva de la Ca\~nada, 28692 Madrid, Spain\label{inst:tpz}
   \and Univ. Grenoble Alpes, CNRS, IPAG, 38000 Grenoble, France\label{inst:ipag}
   \and D{\'e}partement d'astronomie, Universit{\'e} de Genève, chemin Pegasi 51, 1290 Versoix, Switzerland\label{inst:unige}
   \and CRAAG - Centre de Recherche en Astronomie, Astrophysique et G{\'e}ophysique, Route de l'Observatoire BP 63, Bouzareah 16340, Algiers, Algeria \label{inst:craag}
   \and GEPI, Observatoire de Paris, Universit{\'e} PSL, CNRS, 5 Place Jules Janssen, 92190 Meudon, France\label{inst:gepi}
   \and Institut d'Astronomie et d'Astrophysique, Universit{\'e} Libre de Bruxelles CP 226, Avenue Roosevelt 50, 1050 Brussels, Belgium\label{inst:ulb}
   }

\date{Received ??? / Accepted ???}


\abstract
 {The {\gaia} Data Release 4 (DR4) provides high-quality astrometric solutions for approximately two billion sources. However, a significant fraction of these objects are unresolved binary or multiple star systems whose motion deviates from a standard single-star model.}
 {Using the epoch astrometric data, we aim to systematically identify the unresolved non-single star candidates and determine their parameters, using the most appropriate binary star models.}
 {We present the selection of input data, the theoretical models for photometrically constant or variable (VIM) sources, the processing pipeline, the filtering adopted to eliminate outliers and the validation of the catalogue. The input data were selected to try to achieve sample completeness, in order to allow for unbiased statistical analyses of the physical properties of unresolved binary systems.}
 {Our processing strongly increases the number of astrometric binary stars compared to \gdr{3}, providing \afterReferee{more than} 3.6 million  orbital solutions. In addition, there are 0.5 million orbital candidate solutions requiring further analysis, and 3.3 million acceleration or jerk solutions. For luminous companions, this catalogue will significantly improve our understanding of unresolved binaries by refining binary orbital properties and physical parameter distributions, placing tighter constraints on  binary formation and evolution. Regarding dark companions, this dataset will enable the detection of a few thousand substellar companions and a few dozen candidate black holes or neutron stars.}
 {}
 
\titlerunning{{\gaia} DR4: Astrometric Binary Processing}
\authorrunning{DPAC astrometric binary development Unit}

\maketitle
\nolinenumbers

\section{Introduction}\label{sec:cu4nss_intro}
Binary and multiple star systems are fundamental laboratories of modern stellar astrophysics. They allow for precise mass determinations, the validation of stellar physics on the Hertzsprung-Russell diagram, and the improvement of models of star and planet formation, as well as of the chemical evolution of the Milky Way. However, characterising multiple star systems has historically been hampered by numerous selection biases, limited sample sizes, and astrometry far less precise than the sub-milliarcsecond level required to provide large volume-limited orbital solutions across all stellar types, separations and mass ratios.

The European Space Agency's (ESA) \gaia mission \citep{DR1-DPACP-18} has revolutionised this landscape. Building on the legacy of Hipparcos \cite[e.g.][]{1997A&A...323L..53L}, which provided the first astrometric orbits for a small sample of nearby systems, \gaia combines exceptional astrometric accuracy, complete sky coverage, and multi-instrument, multi-epoch data processing. While previous data releases (DR1, DR2, EDR3) focused mainly on single-star astrometric solutions, the systematic processing of non-single star (NSS) solutions began with the release of \gdr{3} data \citep[DR3;][]{DR3-DPACP-185}, which provided the largest catalogue of non-single-star solutions to date: over 165,000 astrometric orbits and over three hundred thousand acceleration-based solutions \citep{DR3-DPACP-163, DR3-DPACP-100}.

These astrometric binary orbits have since made profound contributions to several areas of astrophysics. By solving the $\sin(i)$ inclination degeneracy inherent in radial velocity measurements, astrometry enables model-independent mass determinations across the Hertzsprung-Russell diagram, thereby refining the empirical stellar mass-luminosity relation \citep[e.g.,][]{Chevalier2023}. Beyond single-star calibration, this capability has facilitated large-scale population studies of stellar companions \citep{2026arXiv260924321S} and the identification of hierarchical triple systems \citep{2023A&A...670A..75C, 2024A&A...692A.247B}. Astrometric orbits have also proven particularly effective for uncovering unseen compact companions, including white dwarfs \citep{2024MNRAS.529.4840G, 2024MNRAS.529.3729S}, compact object candidates in young clusters \citep{2026ApJ..1009L..30L}, and, notably, dormant stellar-mass black holes in wide orbits such as \gaia BH1 \citep{ElBadry2023a} and \gaia BH2 \citep{ElBadry2023b}, while contributing to systematic searches for dormant neutron star companions \citep{ElBadry2024NS1, Tanikawa2024}. Finally, extending this precision down to the substellar regime \citep[e.g.,][]{Winn2022} has enabled the detection of the mission's first astrometric exoplanet candidates (the Gaia-ASOI-* sample) and simultaneously helped to rule out equal-mass binaries that can mimic planetary signals \citep{DR3-DPACP-100, Marcussen2023}. 

\gaia Data Release 4 \citep[\gdr{4}, ][]{DR4-DPACP-297} represents the next major advance. With a temporal baseline of about 66 months, nearly double that of DR3, and a correspondingly increased number of observations, DR4 substantially improves sensitivity to longer-period systems and lower-amplitude orbital signals, and is shown here to expand the NSS catalogue of astrometric binaries to over 7 million solutions. The number of astrometric orbits of \gdr{3} \citep{DR3-DPACP-163} is increased by a factor $>20$ (discussed in \secref{ssec:cu4nss_astrobin_DR5}), representing now 3 orders of magnitude more than available ground-based orbits. Thanks to this dataset, significant performance verification papers attached to \gdr{4} already show the improvement to expect for the mass-luminosity relation \citep{DR4-DPACP-234}, and the increase of known dormant black holes by one order of magnitude \citep{DR4-DPACP-225}. Large numbers of brown dwarfs and exoplanets \citep{DR4-DPACP-248,DR4-DPACP-292} have been obtained, thanks also to the astrometric pipeline alternative to the one presented here \citep{DR4-DPACP-223} that concentrates on substellar sources.

The processing of the astrometric binaries presented in this paper builds on the initial pipeline and methodology of \citet{DR3-DPACP-163}, extending and refining these algorithms to accommodate the longer temporal baseline of \gdr{4}. We successively describe the algorithm in \secref{sec:cu4nss_astrobin}, the input data in \secref{ssec:cu4nss_astrobin_input}, the various NSS models in \secref{ssec:cu4nss_astrobin_models}, then the analysis and validation of the catalogue in \secref{sect:validation}, and foresee the \gdr{5} potential improvements, \secref{sect:conclusion}.

\section{Detecting and measuring astrometric binaries}\label{sec:cu4nss_astrobin}

\subsection{Overview of the algorithm}\label{ssec:cu4nss_astrobin_overview}
The aim of this processing is to generate astrometric solutions for unresolved binaries, i.e., binary stars for which \gaia is not able to separate the individual components. In this case, the centroid position measured by \gaia is the one of the photocentre of the system. The position of the photocentre on the sky depends on the flux ratio between the components and their relative positions with respect to the barycentre of the system.

For a binary system where the two components have a constant luminosity, the photocentre will follow an elliptical orbit around the barycentre with a semi-major axis $a_0$ given by the relation:
\begin{equation}
    a_0=\left(\frac{\mathcal{M}_2}{\mathcal{M}_1+\mathcal{M}_2}-\frac{F_2}{F_1+F_2}\right)\cdot(a_1+a_2)
\end{equation}
where $\mathcal{M}_1$, $F_1$, and $a_1$ are the mass, flux, and semi-major axis of the orbit of the primary (brightest) component, while $\mathcal{M}_2$, $F_2$, and $a_2$ refer to the secondary (faintest) component, $a_1$ and $a_2$ being linked by the relation:
\begin{equation}
  a_1\cdot \mathcal{M}_1=a_2 \cdot \mathcal{M}_2~.
\end{equation}
The orbital period, eccentricity, orientation in space, and epoch of periastron are the same as the orbits of the two individual components. If the flux from the faintest component is negligible compared to the primary, we will have $a_0 \simeq a_1$. Conversely, if the two components are similar in mass and luminosity, $a_0$ will be very small, producing an astrometric effect similar to an exoplanet around a star.

The orbit gives access to the astrometric mass function
\begin{equation}
    f({\cal M}) = \frac{(a_0/\varpi)^3}{(P/365.25)^2}
    = (\mathcal{M}_1+\mathcal{M}_2)\left( \frac{\mathcal{M}_2}{\mathcal{M}_1+\mathcal{M}_2} 
                       - \frac{F_2}{F_1+F_2}\right)^3 
                       \label{eq:ac4nss_massfunc}
\end{equation}
with $P$ being the orbital period in days, which simplifies to $\frac{\mathcal{M}_2^3}{(\mathcal{M}_1+\mathcal{M}_2)^2}$ for a dark companion.

The observed motion of the photocentre on the sky can be fitted with different models, each adapted to the characteristics of the binary system, such as the orbital period relative to the mission data range or the presence of a variable component:
\begin{itemize}
    \item Acceleration Model: when the orbital period is significantly longer than the mission time interval, the trajectory is an open arc. It can be described by a single-star model plus a constant or time-linear acceleration (\secref{ssec:cu4nss_astrobin_acceleration}).
    \item Orbital Model: when the period does not exceed the mission time interval, or if a sufficient fraction of the covered orbit allows constraining the motion, all orbital parameters can be estimated (\secref{ssec:cu4nss_astrobin_orbital}).
    \item Variability-Induced Mover (VIM) Models: the photocentre may also shift between the two components as a result of photometric fluctuations in one of them. These cases are handled by VIM models (\secref{ssec:cu4nss_astrobin_VIM}).
\end{itemize}

A large fraction of the processing recipe for astrometric binaries is similar to what was done for \gdr{3}, described in \cite{DR3-DPACP-163} and \citet[][Sect. 7.2]{2022gdr3.reptE...7P}. However, several major upgrades have been introduced for \gdr{4}:
\begin{itemize}
    \item Model selection: while \gdr{3} model selection was mostly based on an Occam's Razor logic (favouring the least complex model based on goodness-of-fit and significance), \gdr{4} may prefer an orbit over an acceleration solution: a Bayesian Information Criterion (BIC) is now used to evaluate and select the best model.
    \item Full-Catalogue acceleration: the acceleration solutions were tested against the entire Gaia catalogue, rather than a restricted input list (\secref{ssec:cu4nss_astrobin_input}).
    \item Spurious solution mitigation: due to the potentially large presence of spurious solutions (due e.g. to the contamination by another star), a \quoting{scan-angle model} test has been applied (\secref{ssec:cu4nss_astrobin_scanangle}).
    \item Enhanced robustness: the statistical estimation of the orbital solutions have been improved through outlier rejection and use of an astrometric excess noise (jitter).
    \item Campbell elements: the outputs of the orbital models now use the more convenient Campbell elements.
    \item New VIM models: additional models accounting for varying degrees of variability-induced motion which could not be applied to \gdr{3} are now available.
\end{itemize}


\subsection{Properties of the input list}\label{ssec:cu4nss_astrobin_input}
In principle, the search for binary systems should be performed across the entire Gaia catalogue. In practice, blindly searching for a periodic motion through 2 billion sources remains far too CPU-intensive, making an input list reduced by at least one order of magnitude mandatory. 

For \gdr{3}, this was managed by exclusively selecting sources with a poor single-star astrometric fit (\fieldName{ruwe} $> 1.4$). While this allowed the detection of a significant fraction of astrometric binaries, the adverse effect was that low-amplitude signals were missed, while large spurious signals from partially resolved or contaminated sources were preferentially selected.

For \gdr{4}, this criterion was dropped in favour of a better selection function based on the principle that astrometric sensitivity decreases with distance and with epoch measurements uncertainty, which itself degrades with magnitude. Furthermore, the primary purpose of a large survey is to obtain statistically complete samples, allowing for the unbiased determination of the statistical properties of binary stars. These aspects governed the creation of an input list logically based on a combination of targeted sub-samples:
\begin{enumerate}
    \item A distance-limited sample.
    \item A magnitude-limited sample.
    \item A complement sample to capture scientifically important targets (e.g. compact companions) that may fall outside the first two categories.
\end{enumerate}

Beginning with this last point, it is possible to search for a binary signature without searching for a specific period by identifying sources that exhibit significant acceleration. It was therefore possible, at a computational cost only slightly higher than that of the astrometric solution for single stars, to run an acceleration search on the entire Catalogue. This provided a base list of potential binaries described in \citet[][Sect. 6]{DR4-DPACP-208} and \secref{ssec:cu4nss_astrobin_acceleration}.

For the distance-limited sample, the limit was fixed to 500~pc as a fraction of low-mass-function systems ($f({\cal M}) < 10^{-6}$) may be obtained beyond 200~pc. The magnitude-limited sample was fixed to $G < 16.5$ as most of the fainter, more distant, detectable binaries were already present in the acceleration list or in supplementary lists added.

The exact definition of these sub-samples, totalising \num{118530288} unique sources, is detailed in App.~\ref{sec:app_list}.

\subsection{Preprocessing}\label{ssec:cu4nss_pre_processing}
The data preprocessing is described in more detail in 
\citet[][Sect. 11.1.3]{2026gdr4.reptE..11A} and only a summary is provided here.

Each field-of-view transit is composed of up to 9 CCD observations, each of which is supposed to give, roughly, the same along-scan (AL) local plane coordinate \citep[LPC,][Sect. 2.5]{DR4-DPACP-208}. Outliers per field-of-view transit are detected by comparing the AL LPC of the CCD observations to the transit median AL LPC. CCD transits for which the deviation exceeds 3 times the AL LPC uncertainty are rejected and the remaining ones binned per transit, provided a minimum of 5 CCD observations survived the transit cleaning phase. Because the chromaticity was not accounted for in our astrometric solution, the expected dispersion increase of the residuals was accounted for at the preprocessing level by multiplying the CCD observation uncertainties by a Transit Unit-Weight Error factor (\fieldName{tuwe}) when larger than 1.1, concerning about 2.5\% of the sources. After these cleaning, binning and reweighting operations, the transits can be corrected for perspective acceleration. 

Too late in the processing, it was found that some astrometric flags had not been properly accounted for at the preprocessing level \citep[][Sect. 11.1.3.4]{2026gdr4.reptE..11A}, leading to a reprocessing and the publication of supplementary tables, with names ending with suffix {\tt \_supp} which complement, or supersede, the main tables.

\subsection{Processing steps}\label{ssec:cu4nss_astrobin_processing}

After preprocessing, the following models are computed independently, provided they meet specific observational thresholds, e.g.~minimum required number of transits and visibility periods \afterReferee{(groups of observa-
tions separated from other groups by a gap of at least four days)}:
\begin{itemize}
    \item Scan angle model (\secref{ssec:cu4nss_astrobin_scanangle}) strictly used for acceptance testing.
    \item Acceleration solutions (\secref{ssec:cu4nss_astrobin_acceleration}).
    \item Orbital solutions (\secref{ssec:cu4nss_astrobin_orbital}).
    \item Variability-Induced Movers (\fieldName{VIMF}, \fieldName{VIML}, \fieldName{VIMA2}, \fieldName{VIMA4}, \fieldName{VIMO}) (\secref{ssec:cu4nss_astrobin_VIM}).
\end{itemize}

Once the solutions are generated, the module checks their validity against stringent quality criteria. Valid solutions are then sorted by increasing $\mathrm{BIC} = \chi^2 + k\ln N - 2\ln\mathcal{L}_0$, where $k$ is the number of free parameters, $N$ the number of binned transits and $\ln\mathcal{L}_0=-\sum_i\ln\sqrt{2\pi\sigma_i^2}$ with $\sigma_i$ the epoch uncertainties including jitter; for \fieldName{JerkColour}, the $\chi^2$ and BIC are re-evaluated on the binned transits to allow a direct comparison with the other models. The solution with the lowest BIC is forwarded to the combination module \citep[][Sect. 11.8]{2026gdr4.reptE..11A} that tries to combine it with a spectroscopic orbit, if any. If the combination module fails to produce a satisfactory joint solution, or if no combination was attempted (as is the case for VIM models), a final post-processing filter is applied to determine if the purely astrometric solution is robust enough for publication.

The specific observational thresholds and validation criteria for all models are detailed in App.~\ref{sec:app_models}.

\subsection{Astrometric models}\label{ssec:cu4nss_astrobin_models}
The following sections describe the various models that have been tested. The specific parameters for all models are detailed in App.~ \ref{sec:app_params} in the relevant \gdr{4} Tables where they can be found. \afterReferee{In what follows, the reference epoch
$t0=J2017.5$ is being used for the astrometry and the times are expressed in days.}

\subsubsection{Acceleration solutions}\label{ssec:cu4nss_astrobin_acceleration}
The \dmTable{nss_acceleration_astro} solutions with \fieldName{solution_\-type} = \fieldName{JerkColour} describe unresolved binary systems where the orbital period is too large, meaning the fraction of the orbit covered by Gaia observations can be approximated with parabolic motion. Acceleration may also be significant for orbits with shorter periods, if not well covered by the observations.

The along-scan LPC of the photocentre, $w(t)$, as a function of the observation time $t$ and scan direction $\theta$, is expressed as:
\begin{eqnarray}
  w(t)&=&\Delta \alpha_0^*\sin(\theta)+\Delta\delta_0\cos(\theta)+\varpi f_w(t) \nonumber \\
  & & +\mu_{\alpha^*}\Delta t\sin(\theta)+\mu_\delta\Delta t\cos(\theta) \nonumber \\
  & & +\frac{g_{\alpha^*}\sin(\theta)+g_{\delta}\cos(\theta)}{2}\left(\Delta t^2-T_A^2\right) \nonumber \\
  & & +\frac{\dot{g}_{\alpha^*}\sin(\theta)+\dot{g}_{\delta}\cos(\theta)}{6}\left(\Delta t^2-T_B^2\right)\Delta t \nonumber \\
  & & +(\hat{\nu}_{\mathrm{eff}}-\nu_{\mathrm{eff}})\cdot C_w
\end{eqnarray}
where $\Delta t=\frac{t_B-t_0}{365.25}$ is the time interval, in years, between the barycentric time $t_B$ (corrected for the R{\o}mer delay) and the reference epoch $t_0$. 
The constants $T_A$ and $T_B$ largely decorrelate the acceleration terms ($g_{\alpha^*}$, $g_{\delta}$) and jerk terms ($\dot{g}_{\alpha^*}$, $\dot{g}_{\delta}$) from the positional offsets ($\Delta \alpha_0^*$, $\Delta \delta_0$) and from the proper motion, respectively. For \gdr{4}, $T_A = 1.5$~yr and $T_B = 2.0$~yr. The parallax factor in the AL direction, $f_w(t)$, depends on the scan direction, the source coordinates and Gaia's position within the Solar System. \afterReferee{$\hat{\nu}_{\mathrm{eff}}$ and $\nu_{\mathrm{eff}}$ are respectively the estimate of the astrometrically estimated effective wavenumber of the source, 
the pseudocolour, and its default prior, in $\mu$m$^{-1}$ \citep{DR4-DPACP-208}.}

The overall significance of the \fieldName{JerkColour} model is defined as the maximum between the significance of the constant-acceleration term ($s_7$) and the variable-acceleration term ($s_9$). These are defined as the norm of the respective vectors divided by their uncertainties:
\begin{equation}
s_7 = \sqrt{ \frac{g_{\alpha^*}^2 \sigma_{g_{\delta}}^2 + g_{\delta}^2 \sigma_{g_{\alpha^*}}^2 - 2 g_{\alpha^*} g_{\delta} \mathrm{cov}(g_{\alpha^*},g_{\delta})}{ \sigma_{g_{\alpha^*}}^2 \sigma_{g_{\delta}}^2 - \mathrm{cov}^2(g_{\alpha^*},g_{\delta})} }
\end{equation}
\begin{equation}
s_9 =  \sqrt{ \frac{\dot{g}_{\alpha^*}^2 \sigma_{\dot{g}_{\delta}}^2 +  \dot{g}_{\delta}^2 \sigma_{ \dot{g}_{\alpha^*}}^2 - 2  \dot{g}_{\alpha^*}  \dot{g}_{\delta} \mathrm{cov}( \dot{g}_{\alpha^*} ,\dot{g}_{\delta}) }{\sigma_{ \dot{g}_{\alpha^*}}^2 \sigma_{ \dot{g}_{\delta}}^2 - \mathrm{cov}^2( \dot{g}_{\alpha^*} ,\dot{g}_{\delta})} }
\end{equation}

Unlike other NSS models, acceleration solutions were computed by the AGIS pipeline, using unbinned epoch astrometry. This process used the standard error model, weighting and outlier rejection techniques native to the AGIS single-star model \citep[][Sect. 4.1.6]{2026dr4.reptE...4H}, and simultaneously fitted the pseudocolour \citep[][Sect. 4.1.7]{2026dr4.reptE...4H}.

\subsubsection{Orbital solutions}\label{ssec:cu4nss_astrobin_orbital}
The \dmTable{nss_two_body_orbit} solutions with \fieldName{solution\-_type}=\fieldName{Orbital} or \fieldName{Orbital\-Poor\-ly\-Cons\-trained} describe unresolved binary systems where the Keplerian orbital parameters can be constrained.

The orbit of a binary system is described by seven parameters. The first three are the period ($P$), the epoch of periastron passage ($t_P$), and the eccentricity ($e$). The remaining four, the Campbell's elements, are the semi-major axis of the orbit described by the photocentre ($a_0$), the inclination of the orbital plane with respect to the sky ($i$), the position angle of the ascending node ($\Omega$), and the argument of periastron ($\omega$). Contrary to \gaia DR3, Campbell elements, along with their full covariance matrices, are now published directly instead of Thiele-Innes parameters.

The first step in the production of orbital solutions is the construction of a pseudo-periodogram: for all values on a grid of frequencies (smaller than $0.1\rm{ d}^{-1}$), eccentricities and periastron times, we derive $\Delta \alpha_0^*$, $\Delta\delta_0$, $\varpi$, $\mu_{\alpha^*}$, $\mu_{\delta}$ and Thiele-Innes parameters $A$, $B$, $F$, $G$ via a linear fit, and compute the $\chi^2$.
We then select the parameters in the grid with the minimum value of $\chi^2$, and run a Levenberg-Marquardt non-linear fit with Thiele-Innes representation, search for outliers (a maximum of one transit rejected per source), compute and apply a jitter (quadratically added to the transit uncertainties),
and finally run a fit with Campbell representation. 

We then check if the solution is nearly circular (if $e<\sigma_e$ and $e < 0.0005$ or [$e < 0.2$ and $\sigma_\omega > 2\pi$]), and if it is almost face-on (if $1-|\cos(i)| < 0.02$ and $\sigma_\Omega > \pi$). In the first case, we execute a fit assuming $e=0$ and $\omega=0$; the eccentricity reported in the \dmTable{nss_two_body_orbit} table is the value obtained in the last Campbell eccentric fitting, with no associated uncertainty. In the face-on case, we fit assuming $i=0$ and $\Omega=0$; the inclination reported in the \dmTable{nss_two_body_orbit} table is the value obtained in the last Campbell eccentric fitting, with no associated uncertainty.
In both cases, the $\chi^2$ and BIC values are computed using the published eccentricity and inclination.
Sources that are both nearly circular and nearly face-on are treated simply as circular, which may result in inflated uncertainties for $\Omega$ and $t_P$.

Periods shorter than 10 days were not explored, which in hindsight may seem a shame, but it was to avoid a huge number of spurious solutions.

The along-scan LPC of the photocentre $w(t)$, as a function of the observation time $t$, is modelled as:
\begin{eqnarray}\label{eq:cu4nss_astrobin_w_orbital}
  w(t)&=&\Delta \alpha_0^*\sin(\theta)+\Delta\delta_0\cos(\theta)+\varpi f_w(t) \\
  & & +\mu_{\alpha^*}\Delta t\sin(\theta)+\mu_\delta\Delta t\cos(\theta) \nonumber\\
  & & +\sin(\theta)\cdot a_0(1-e^2)\cdot[\cos(\nu(t_B)+\omega)\sin(\Omega) \nonumber\\
  & & +\sin(\nu(t_B)+\omega)\cos(\Omega)\cos(i)]/{(1+e\cdot\cos(\nu(t_B)))} \nonumber \\
  & & +\cos(\theta)\cdot a_0(1-e^2)\cdot[\cos(\nu(t_B)+\omega)\cos(\Omega) \nonumber\\
  & & -\sin(\nu(t_B)+\omega)\sin(\Omega)\cos(i)]/{(1+e\cdot\cos(\nu(t_B)))} \nonumber
\end{eqnarray}
where $\nu(t_B)$ is the true anomaly evaluated at the barycentric time $t_B$, derived from standard Keplerian equations based on $e$, $P$, and $t_P$. Note that this model explicitly excludes any chromaticity terms.

The statistical significance of the orbital model is defined as the semi-major axis of the orbit, $a_0$, divided by its uncertainty ($s = a_0/\sigma_{a_0}$). A highly significant orbit must exhibit a resolvable semi-major axis, whereas spurious solutions typically yield an $a_0$ comparable to or smaller than its uncertainty. Solutions with a significance $> 5$ are published with \fieldName{solution_type}=\fieldName{Orbital}, while those falling below this threshold are flagged as \fieldName{OrbitalPoorlyConstrained}. 

While \fieldName{OrbitalPoorlyConstrained} solutions are very uncertain, they are provisionally retained because they may become useful if external spectroscopic data exist with which they can be combined (becoming \fieldName{AstroSpectroSB1} or \fieldName{AstroSpectroSB2} models), confirming their non-spurious nature. A filtered subset of uncombined poorly constrained solutions has still been published, to ensure that valid long-period binaries (which naturally exhibit low significance due to partial orbit coverage) are not entirely discarded. Users should treat these as \quoting{bonus} solutions and remain aware of their higher susceptibility to noise and low reliability, but part of them may be the reservoir of \gdr{5} orbits. 
As indicated, these solutions have the nominal significance $s < 5$. To filter out these solutions, we defined an alternative significance S/N, $s_{\rm alt} = a_0/(\sigma_\varpi\sqrt{\nu})$ where $\nu$ is the degree of freedom, so that the denominator is representative of the typical uncertainty on the epoch observations, and the semi-major axis can be above noise ($s_{\rm alt}>2$) even if the uncertainty of the semi-major axis is large.

\subsubsection{Variability-induced movers (VIM)}\label{ssec:cu4nss_astrobin_VIM}
Unresolved binaries hosting a variable component can be identified through the motion of their photocentre, which shifts systematically in response to the flux variations \afterReferee{\citep{Wielen96}}. 

\paragraph{Selection of the variable stars}\mbox{}\\
VIM models are only attempted if the source exhibits statistically significant flux variability. This is quantified by computing $\sigma_f$ and $\chi^2_F$:
\begin{eqnarray}
    \sigma_f&=&\sqrt{\frac{1}{N}\sum_i^N{\left(\frac{\bar{F}}{F_i}-1\right)^2}}\\
    \chi^2_F&=&\sum_i^N{\left(\frac{F_i}{\sigma_{F_i}}\right)^2}-\frac{\left(\sum_i^N{\frac{F_i}{\sigma_{F_i}}}\right)^2}{N}
\end{eqnarray}
where $\bar{F}$ is the mean flux in the \gmag band (\fieldName{ref_flux_g}), and $F_i$ is the flux measured at transit $i$. A VIM fit is triggered if $\sigma_f > 0.01$ and $\chi^2_F > 2$.

\paragraph{Fixed VIM (VIMF)}\mbox{}\\
This model assumes that the relative spatial position of the two components remains static over time. The along-scan LPC is defined as:
\begin{eqnarray}
  w(t)&=&\Delta \alpha_0^*\sin(\theta)+\Delta\delta_0\cos(\theta)+\varpi f_w(t) \\
  & & +\mu_{\alpha^*}\Delta t\sin(\theta)+\mu_\delta\Delta t\cos(\theta) \nonumber \\
  & & +\sin(\theta)\cdot\left(\frac{\bar{F}}{F(t)}-1\right)\cdot D_{\alpha^*} + \cos(\theta)\cdot\left(\frac{\bar{F}}{F(t)}-1\right)\cdot D_{\delta} \nonumber
\end{eqnarray}
Here, $D_{\alpha^*}$ and $D_{\delta}$ represent the coordinates of the variable star relative to the photocentre when $F(t) = \bar{F}$. Significance is evaluated based on the norm of the displacement vector $(D_{\alpha^*}, D_{\delta})$ relative to its covariance.

\paragraph{Linear VIM (VIML)}\mbox{}\\
If the relative position between the components changes linearly with time, the offset coordinates in the VIMF equation are replaced by time-dependent terms: $(D_{\alpha^*}+\dot{D}_{\alpha^*}\Delta t)$ and $(D_{\delta}+\dot{D}_{\delta}\Delta t)$. The significance relies on the proper motion derivative vector $(\dot{D}_{\alpha^*}, \dot{D}_\delta)$.

\paragraph{Accelerated VIM (VIMA2 and VIMA4)}\mbox{}\\
For systems where the variable component undergoes accelerated motion (fitted as a parabolic or cubic arc), the VIMA models are applied. VIMA2 handles quadratic temporal terms, while VIMA4 includes cubic constraints. These models introduce $\bar{F}_\mathrm{cms}$, the dimensionless flux factor for which the photocentre coincides with the barycentre:
\begin{equation}
  \bar{F}_\mathrm{cms}=\frac{1+\mathcal{M}_C/\mathcal{M}_V}{\mathcal{M}_C/\mathcal{M}_V}\frac{F_C}{\bar{F}}
\end{equation}
\afterReferee{where $\mathcal{M}_C$ and $\mathcal{M}_V$ are the mass of the constant and variable star respectively.}

The significance of VIMA2 and VIMA4 models scales with the coupled magnitude of the acceleration parameters and this flux factor. The motion and significance are described in App.~\ref{sec:app_vima}.

\paragraph{Orbital VIM (VIMO)}\mbox{}\\
The VIMO model fits the full Keplerian orbit of the variable component.

The motion of the photocentre is
\begin{eqnarray}
  w(t)&=&\Delta \alpha_0^*\sin(\theta)+\Delta\delta_0\cos(\theta)+\varpi f_w(t)\\
  \nonumber
   &+&\mu_{\alpha^*}\cdot\Delta t\sin(\theta)+\mu_\delta\Delta t\cos(\theta)\\
  \nonumber
  &+&\sin(\theta)\cdot \left[1-\frac{\bar{F}_\mathrm{cms}\cdot \bar{F}}{F(t)}\right]\cdot
  a_V(1-e^2)\cdot\\
  \nonumber & & [\cos(\nu(t_B)+\omega)\sin(\Omega)+\sin(\nu(t_B)+\omega)\cos(\Omega)\cos(i)] \\
  \nonumber & & / {(1+e\cdot\cos(\nu(t_B)))}\\
  \nonumber
   &+&\cos(\theta)\cdot \left[1-\frac{\bar{F}_\mathrm{cms}\cdot \bar{F}}{F(t)}\right]\cdot
   a_V(1-e^2)\cdot\\
  \nonumber & & [\cos(\nu(t_B)+\omega)\cos(\Omega)-\sin(\nu(t_B)+\omega)\sin(\Omega)\cos(i)]\\
  \nonumber & & /{(1+e\cdot\cos(\nu(t_B)))}
\end{eqnarray}


The significance for VIMO solutions is defined as: 
\begin{equation}
    s=\frac{\bar{F}_\mathrm{cms}\cdot a_V}{\sigma_{\bar{F}_\mathrm{cms}a_V}}
\end{equation}
where $a_V$ is the semi-major axis of the orbit of the variable component. 

The reference flux for the VIMO solutions is indicated in App.~\ref{sec:app_missing}.

\subsection{Spurious solutions}\label{ssec:cu4nss_astrobin_scanangle}

As noted in \citet{DR3-DPACP-163}, the fitting of the epoch astrometry  with an orbital model or a VIM model can produce spurious solutions. 
The presence of these spurious solutions implied the adoption of very strict filters in \gdr{3}, to mitigate the problem. In particular, for the orbital model, period-dependent criteria on the parallax significance 
($\varpi/\sigma_\varpi > 20000/P$) and on the semi-major axis significance ($s=a_0/\sigma_{a_0}>158/\sqrt{P}$) have been adopted.
These filters resulted in a very small number of orbital solutions at short periods. 
For what concerns VIMs, it was necessary to drop all VIM models except the \fieldName{VIMF}, and impose a limit on the parallax significance at $\varpi/\sigma_\varpi > 30$.

\citet{DR3-DPACP-164} showed that the problem is mostly due to partially resolved sources: sources that are elongated in one direction
produce a bias in the estimated position $w(t)$ and in the epoch photometry which depends on the scanning direction. Due to the satellite's scanning law, $w(t)$ fluctuates periodically, producing a signal at frequencies that are harmonic combinations of the 63-day precession and the 1-year revolution period.

\begin{figure}[!h]
\centering
  \includegraphics[width=\hsize]{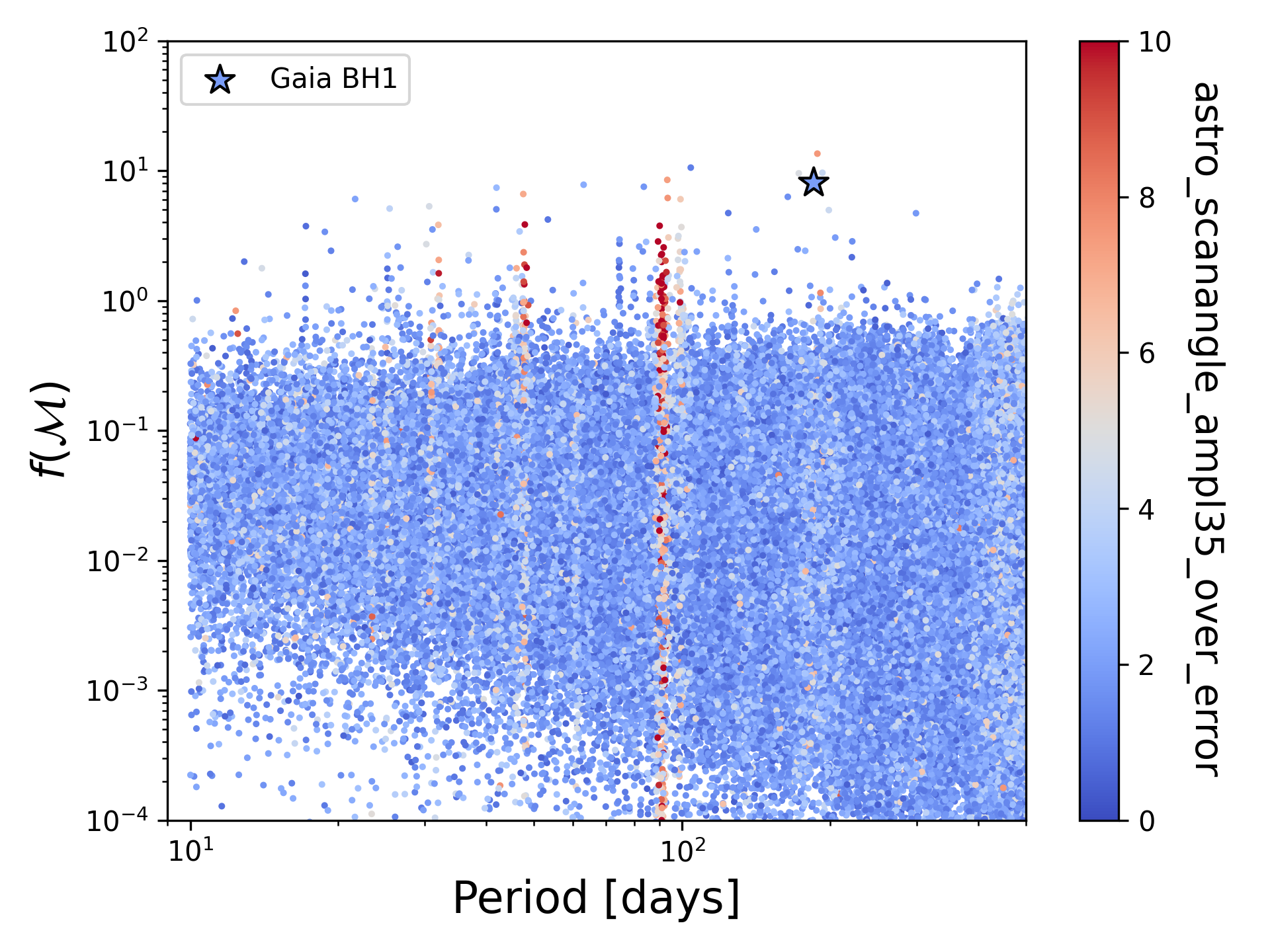}
    \caption{Astrometric mass function versus period, for all astrometric binary solutions with a period shorter than 500 days, colour-coded with the \texttt{astro\_scanangle\_ampl35\_over\_error}.
    }
    \label{fig:orb_spurious_sign}
\end{figure}

In order to identify and reject these cases, we used the fields  \fieldName{ipd_gof_harmonic_amplitude} and \fieldName{ipd_frac_multi_peak} \citep{DR4-DPACP-295,2026dr4reptE...3C},
the number of transits with multiple peaks (matchedObsWithMultiPeaks) and those with blended peaks (matchedObsWithBlendedPeaks),
and the correlation of the astrometric and photometric signals with the scan angle $\theta$.

In detail, we imposed 
\fieldName{ipd_gof_harmonic_amplitude}$<$2, \fieldName{ipd_frac_multi_peak}$<$10, matchedObsWithMultiPeaks$<$6 and matchedObsWithBlendedPeaks$<$6 for all solutions. For orbital solutions with periods below 1 year, we also imposed \fieldName{ipd_gof_harmonic_amplitude}$<$0.5, plus \fieldName{ipd_frac_multi_peak}=0, matchedObsWithMultiPeaks=0 and matchedObsWithBlendedPeaks=0.

For the scan angle signal, we fitted $w(t)$ with a \quoting{scan-angle model} as a function of $\theta$, i.e.:
\begin{eqnarray}
  w(t)&=& c_0 + \Delta \alpha_0^*\sin(\theta)+\Delta\delta_0\cos(\theta)+\varpi f_w(t) \nonumber \\
  & & +\mu_{\alpha^*}\Delta t\sin(\theta)+\mu_\delta\Delta t\cos(\theta) \nonumber \\
  & & + c_{w,3}\cos(3\theta) + s_{w,3}\sin(3\theta) 
\end{eqnarray}
and the \gmag band flux with:
\begin{eqnarray}
  F(t) &=& F_0 + c_{F,2}\cos(2\theta) + s_{F,2}\sin(2\theta) ~.
\end{eqnarray}

The statistical significance of the vectors $(c_{w,3}, s_{w,3})$ and $(c_{F,2}, s_{F,2})$, referred to as SA\_ASTRO\_3PSI and SA\_PHOTO\_2PSI, respectively, were used in the pipeline as a diagnostic to filter likely spurious solutions: solutions with SA\_ASTRO\_3PSI or SA\_PHOTO\_2PSI $\ge 10$ and orbital solutions with SA\_ASTRO\_3PSI or SA\_PHOTO\_2PSI $\ge 5$ and $P<1$~year were filtered out.


These filters removed a large fraction of spurious solutions, and allowed us to substantially relax the filter on the parallax significance, to be $\varpi/\sigma_\varpi > \max(7, 700/P^{2/3})$. 

Replacing the cutoff $20000/P$ used in \gdr{3}, the $P^{-2/3}$ dependence follows directly from Kepler's third law via the  mass function. Since $\sigma_{a_0} \approx 1.25\sigma_\varpi$ on the average for periods shorter than the mission duration, the orbit significance $s = a_0/\sigma_{a_0}$ satisfies the relation $s \approx (\varpi/\sigma_\varpi) (P/365.25)^{2/3} f({\cal M})^{1/3}/1.25$. Thus, the cutoff condition $\varpi/\sigma_\varpi > 700\,P^{-2/3}$ is equivalent to a period-independent condition $f({\cal M}) < (s/k)^3$, where $k \approx 11\,\mathcal{M}_\odot^{-1/3}$. Low significance spurious orbits remain thus indirectly limited to $f({\cal M}) \lesssim 0.3\,\mathcal{M}_\odot$, regardless of the period. This makes it possible to effectively filter out spurious \quoting{black hole} candidates, while preserving genuine binary systems containing compact objects with high significance as well as short-period binaries consisting of main-sequence stars.

Nevertheless, the validation after the production of final archive tables showed that there are still a number of spurious orbital solutions left at some specific periods. These solutions can be identified looking at the power in the higher-order harmonics of the scan angle model.
The \dmTable{spurious_signals} table can now be used by the community to remove a large fraction of such spurious solutions.

Fig.~\ref{fig:orb_spurious_sign} shows 
the astrometric mass function (corrected for the parallax zero-point) versus the period, for published \fieldName{Orbital} solutions with a period shorter than 500 days, colour-coded with the \fieldName{astro_scanangle_ampl35_over_error}. It can be noted that the sequence of solutions with large mass functions at 92 days have a large \fieldName{astro_scanangle_ampl35_over_error}.~We re\-commend excluding those solutions with a period below 1 year and \fieldName{astro_scanangle_ampl35_over_error} $>5$. 
Another approach to identify spurious solutions is to use a bootstrap technique, as demonstrated in \citet{DR4-DPACP-225}. 

For the VIM models, there is a further cause of spurious solutions.
In the fitting procedure, as explained in \citet{DR3-DPACP-163}, it is necessary to include, in addition to the uncertainty on the AL position $(\sigma_w)$, a supplementary term of uncertainty $(\sigma_{\mathrm{mod}})$ due to the uncertainty of the photometric flux; see for example Eq. 18 in \citet{DR3-DPACP-163} for the VIMF model. From the same equation it can be noted that $\sigma_{\mathrm{mod}}$ increases at low flux signal-to-noise ratios and for large separations. This effect produces spurious VIMF solutions with unrealistically large separations for faint sources. As a consequence, we had to filter out all VIM solutions fainter than $G>15$. The other VIM models have the same kind of issue, with $\sigma_{\mathrm{mod}}$ increasing at low flux signal-to-noise ratios and for some regions in the parameter space. Consequently, we had to impose limits on the significance of some parameters and exclude 
solutions with $|F_\mathrm{cms}-1| < 0.1$, see App.~ \ref{sec:app_models} for details.

\section{Analysis and validation of the solutions\label{sect:validation}}

\begin{figure}[h!]
\centerline{
\includegraphics[height=3.5cm]{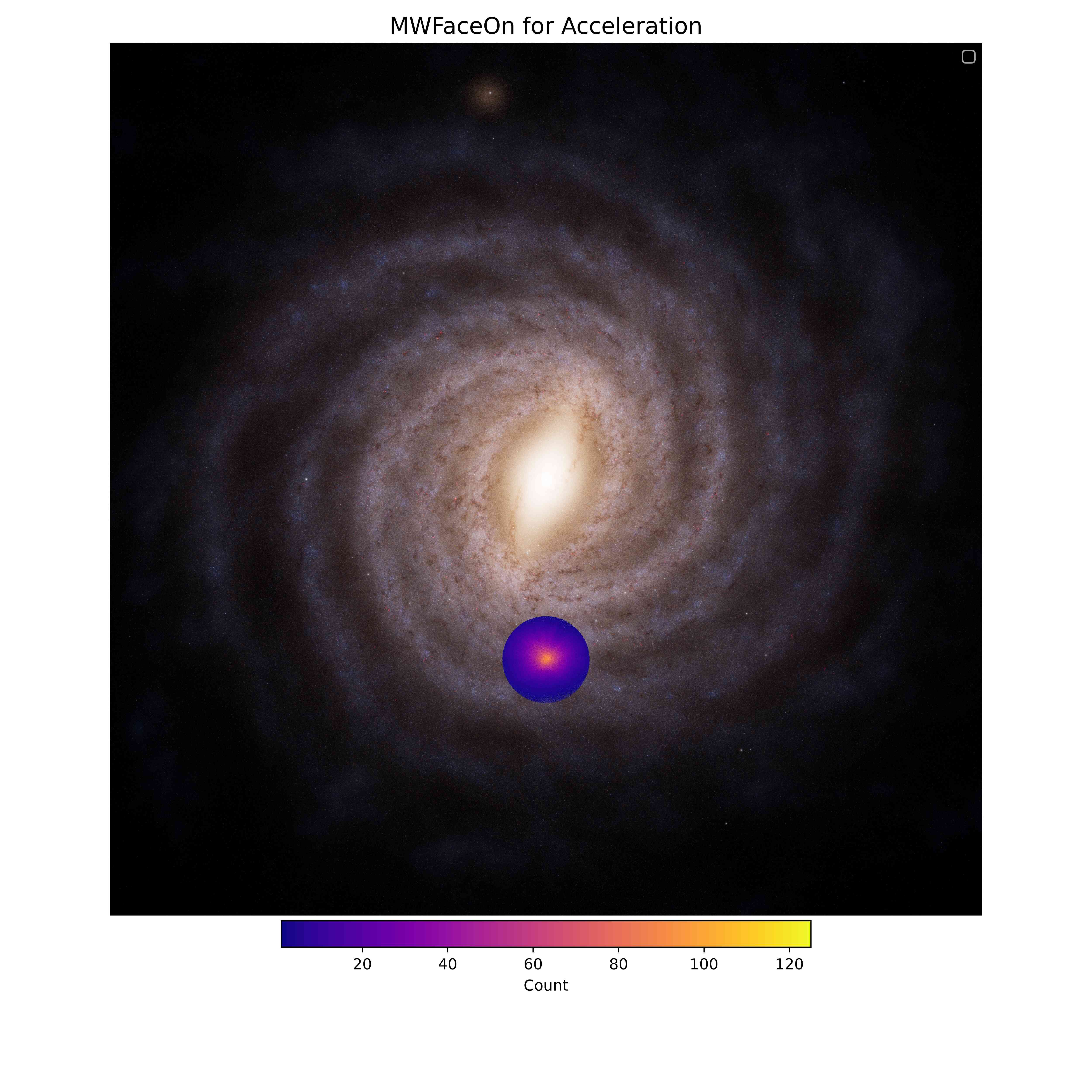}
\includegraphics[height=3.5cm]{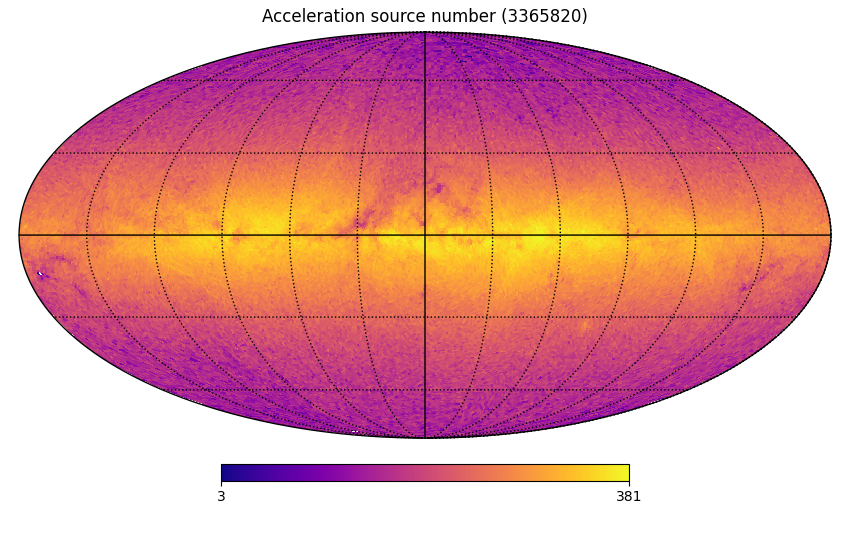}
}
\centerline{
\includegraphics[height=3.5cm]{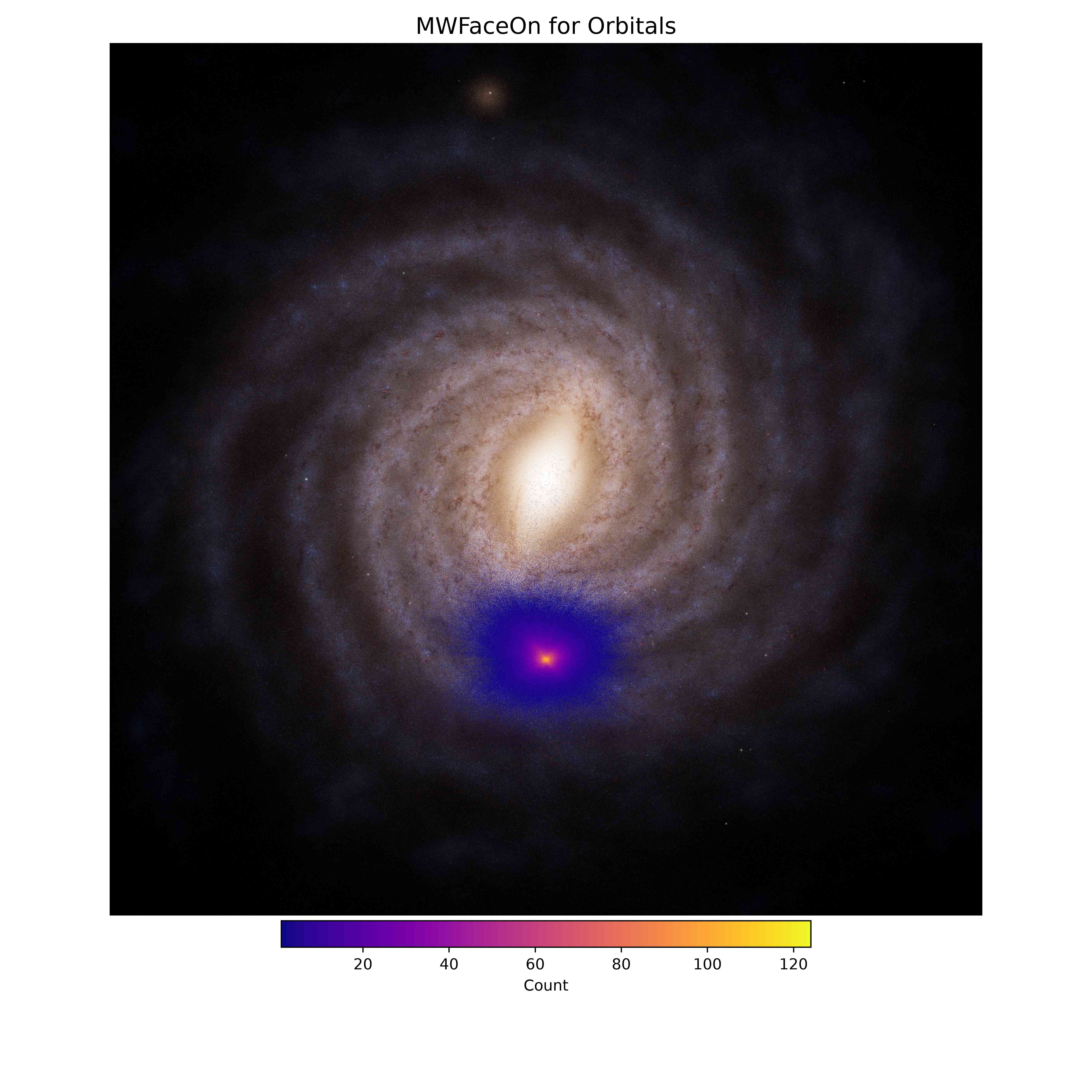}
\includegraphics[height=3.5cm]{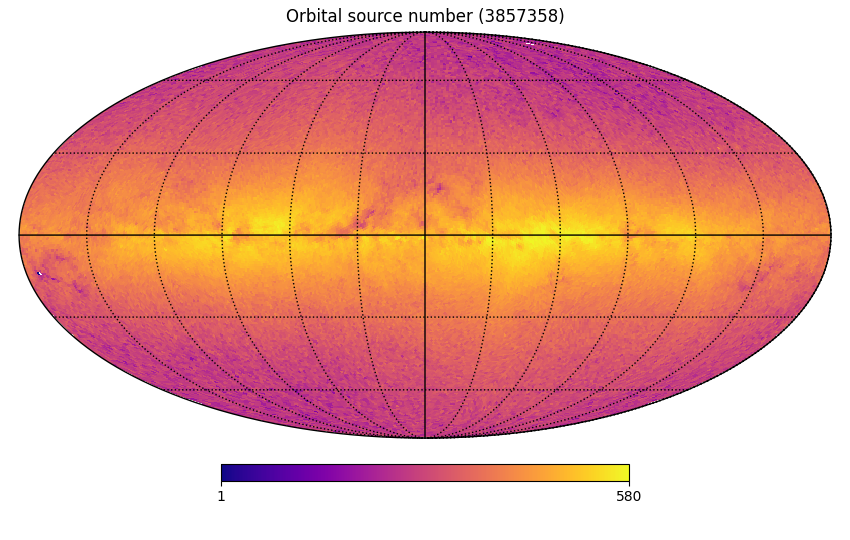}
}
\centerline{
\includegraphics[height=3.5cm]{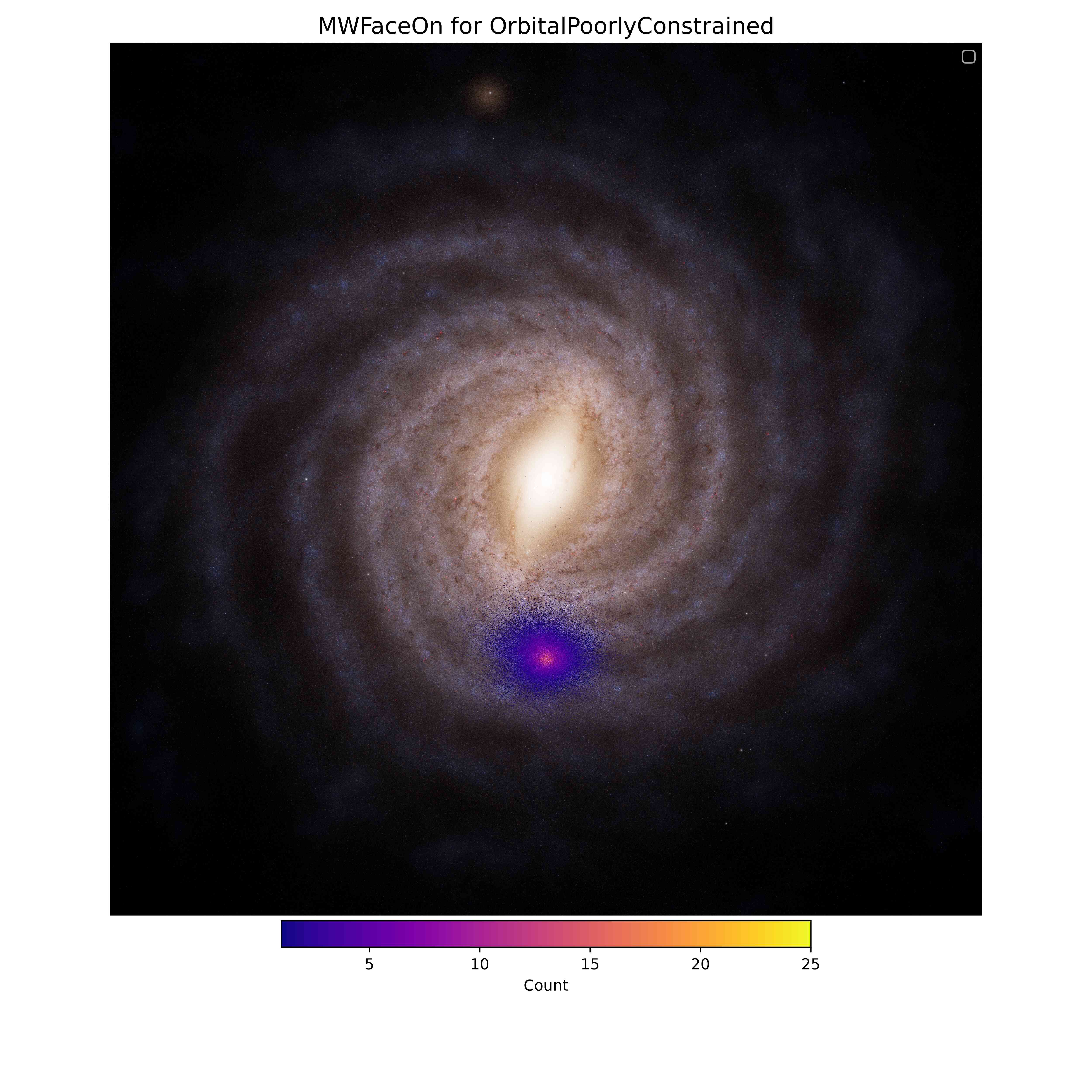}
\includegraphics[height=3.5cm]{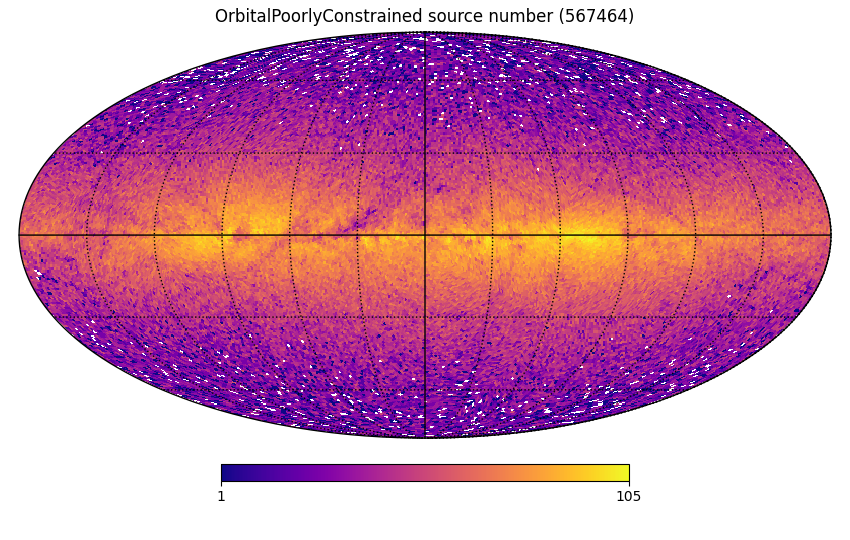}
}
\caption[Distribution on the sky depending on solution types]
        {Distribution  (Galactic coordinates, healpix level 6, see text) 
        of the total number of astrometric binaries .
        {\it Panel a}: \fieldName{Acceleration}, {\it Panel b}: \fieldName{Orbital},
        {\it Panel c}: \fieldName{OrbitalPoorlyConstrained}.
        }
\label{fig:healpixSolDist}
\end{figure}

\begin{figure*}[h]
\centerline{
\includegraphics[height=4cm]{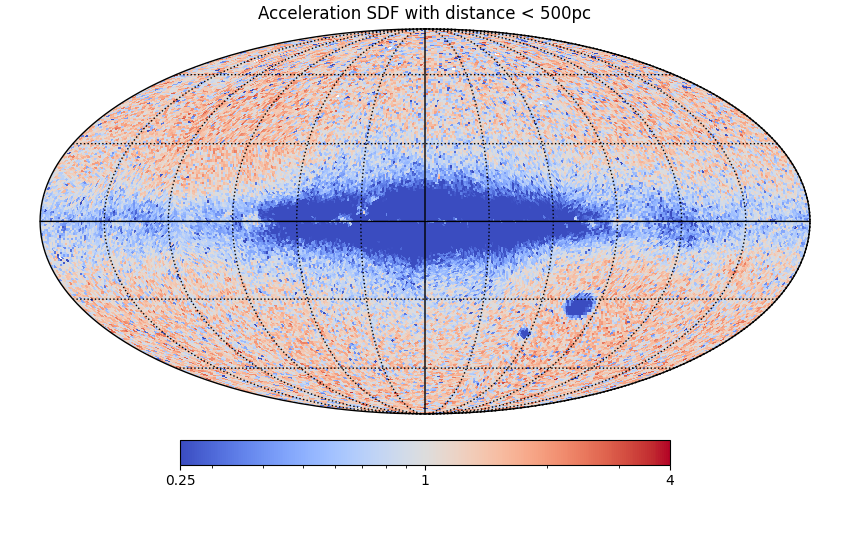}
\includegraphics[height=4cm]{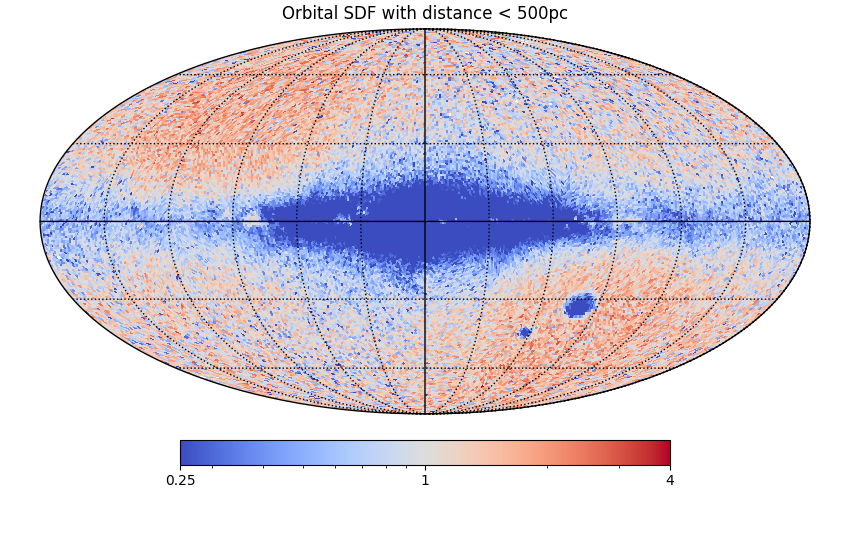}
\includegraphics[height=4cm]{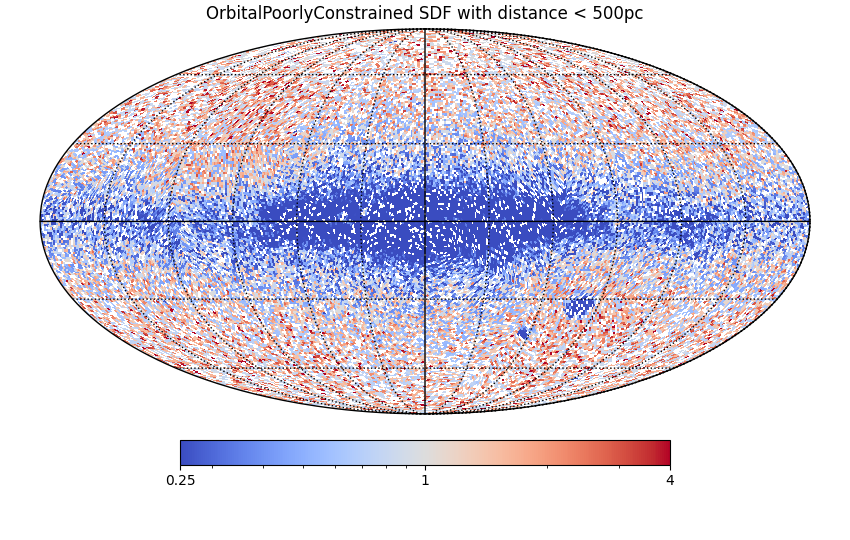}
}
\caption{Sky density factor (Galactic coordinates, healpix level 6, log scale, see text) 
        illustrating the excess or deficit factors of the rate of astrometric binaries compared to their sky average value.
        {\it Panel a}: \fieldName{Acceleration}, {\it Panel b}: \fieldName{Orbital},
        {\it Panel c}: \fieldName{OrbitalPoorlyConstrained}.
        }
\label{fig:healpixSolTypes}
\end{figure*}



\subsection{Completeness}\label{ssec:cu4nss_completeness}
The astrometric binaries are present in three tables, as detailed in \tabref{tab:sol_counts}. 

\begin{table}[h]
  \caption{Number of astrometric solutions per model type in \gdr{4}, whether \fieldName{Orbital*} or possibly subsequently combined with spectroscopic solutions. An asterisk indicates that the count sums the main and \texttt{\_supp} archive tables. TBO=\dmTable{nss_two_body_orbit}, ACC=\dmTable{nss_acceleration_astro}, VIM=\dmTable{nss_vim_fl}.}
  \label{tab:sol_counts}
  \small
  \centering
  \begin{tabular}{llr}
    \hline\hline\noalign{\smallskip}
    \fieldName{solution_type} & Archive table & Count \\
    \hline\noalign{\smallskip}
    \fieldName{Orbital} & TBO* & \num{3421010} \\
    \fieldName{AstroSpectroSB1} & TBO* & \num{262011} \\
    \fieldName{AstroSpectroSB2} & TBO* & \num{1182} \\
    \fieldName{OrbitalPoorlyConstrained} & TBO* & \num{551418} \\
    \fieldName{VIMO} & TBO & \num{200} \\
    \fieldName{JerkColour} & ACC* & \num{3365820} \\
    \fieldName{VIMA2} & ACC* & \num{38} \\
    \fieldName{VIMA4} & ACC* & \num{89} \\
    \fieldName{VIMF} & VIM & \num{2841} \\
    \fieldName{VIML} & VIM & \num{934} \\
    \hline
  \end{tabular}
\end{table}

The distributions in galactic coordinates of the acceleration and orbital solutions are shown in \figref{fig:healpixSolDist}. The high precision of {\gaia} astrometry now makes NSS solutions detectable at distances large enough for extinction to play a role in the detectability of astrometric binaries. It also appears that the acceleration solutions that have been truncated at $\approx 2$~kpc (0.5 mas) could actually have been detected further away.

\begin{figure}[h]
\includegraphics[width=0.24\textwidth]{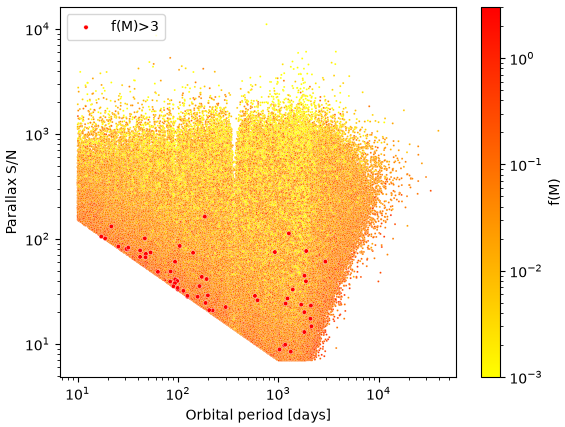}
\includegraphics[width=0.24\textwidth]{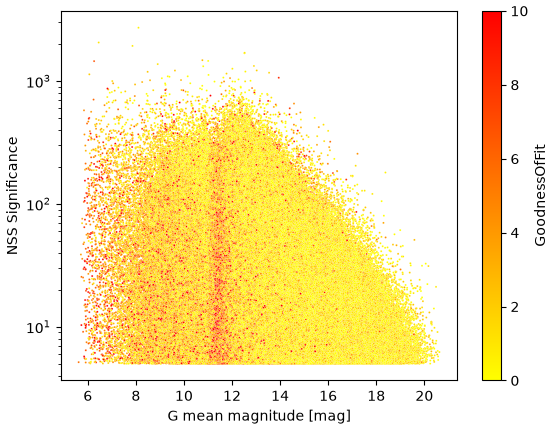}
\caption{Signal-to-noise ratio of the parallax vs.~period coloured by the mass function (left) and signal-to-noise ratio of the semi-major axis (significance) vs.~$G$ magnitude coloured by goodness-of-fit (right) for sources that have an \fieldName{Orbital} or \fieldName{AstroSpectroSB1} solution.}
\label{fig:cuts}
\end{figure}

Although the input list for the binary search, summarised in App.\,\ref{sec:app_list}, had been built with completeness in mind, several constraints compete to complicate the achievement of complete samples.
First, the {\gaia} scanning law implies that several sky regions are more observed than others, e.g.~the ecliptic poles compared to the ecliptic plane. Consequently, for a given limiting distance, a larger number of observations favours orbit detection. To emphasise this aspect,
\figref{fig:healpixSolTypes} shows the sky density factor, defined the following way: in each healpix level 6 for stars up to 500~pc, the number of NSS solutions is divided by the corresponding number of {\gaia} stars. Computing the median of these values of all healpix cells and normalising the values by this median gives the sky density factor that should be around 1 if the rate of NSS solutions is constant over the sky. From \figref{fig:healpixSolTypes}, it appears that, due to the high stellar density in the galactic plane, and especially towards the Galactic centre, many NSS solutions have not been detected, or have been rejected. The rate is larger outside of the plane, and in particular at higher ecliptic latitudes, the larger number of observations allowing a larger number of orbits to be found there.

Then, the quality cuts, summarised in App.\,\ref{sec:app_models}, that have been applied in order to remove potentially spurious solutions, simultaneously removed perfectly good solutions. This is visible in \figref{fig:cuts} for the parallax S/N for small periods and for the significance threshold. Any study of the distribution of orbital periods and binarity rate must absolutely account for these truncations.

\subsection{Statistical properties of orbital parameters}\label{ssec:cu4nss_angles}

Several plots and verifications of the properties of the orbital and acceleration parameters have already been indicated in the online documentation \citep[][Sect. 11.2.5]{2026gdr4.reptE..11A}. We complement this analysis here for two aspects.

First, most parameters expected to be uniformly distributed are indeed uniform, except for the longest periods where there is no surprise to obtain an excess of large eccentricities, and an excess of time and argument of periastron near 0. However, these parameters are of less importance than e.g. the inclination, which is used, for example, to remove the degeneracy on parameters derived from spectroscopic orbits. What can be seen concerning the distribution of the inclination in \figref{fig:dr3dr4inc} and \figref{fig:432437angles}, with a deficit of edge-on orbits, and also of face-on orbits at a smaller extent, is a deviation from what would be expected from an isotropic spatial orientation. The reader is referred to \citet{DR3-DPACP-100}  and \citet{DR4-DPACP-223} for a detailed explanation of the lower sensitivity of Gaia observations to edge-on orbits. With respect to \citet{2025ApJ...981L..23M} that associates the biases to the use of the Thiele-Innes elements, one may note that a final fit using Campbell elements has been used here.

\begin{figure}[h]
\centering
  \includegraphics[width=\hsize]{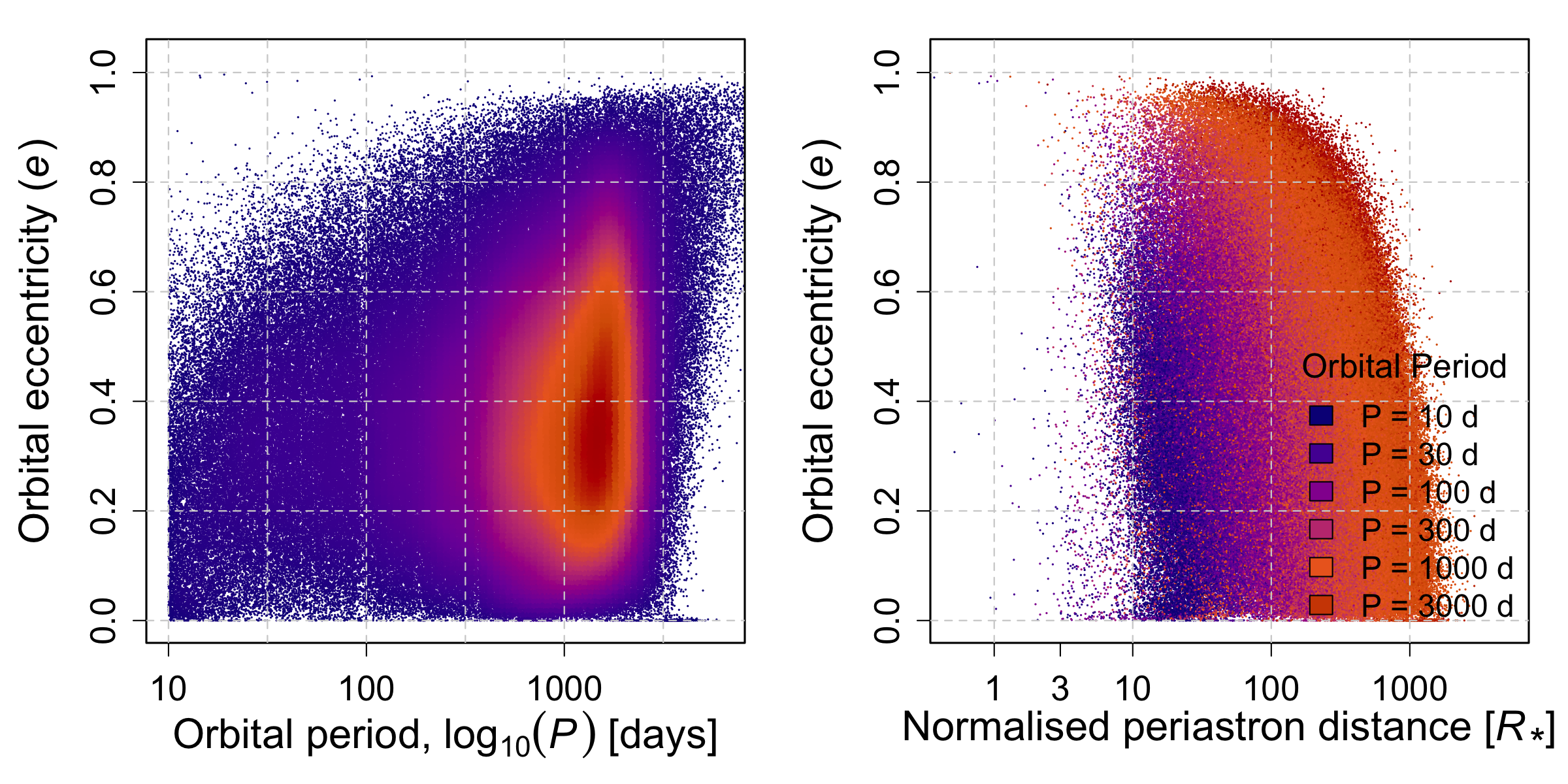}
    \caption{The relations period vs.~eccentricity (left) and eccentricity vs.~periastron distance normalised by stellar radius (right) for orbital solutions within 500~pc.
    }
    \label{fig:period_ecc}
\end{figure}

Another useful verification of the orbital parameters concerns the expected relation between period and eccentricity. We restrict the analysis to \fieldName{Orbital} or \fieldName{AstroSpectroSB1} solutions for sources up to 500~pc, as we expect this volume-limited sample to be statistically complete. We make use of the effective temperature, gravity and extinction as given in the catalogue \citep{DR4-DPACP-237}, acknowledging that this estimation is arguable for unresolved binaries where the secondary contributes significantly to the flux. 

We keep sources with relative parallax precision $\varpi/\sigma_\varpi > 10$ and usable $T_{\rm eff}$ and $\log g$, representing \num{503204} sources in total. 
The period-eccentricity diagram is represented on \figref{fig:period_ecc} left, where we again regret having filtered out periods below 10 days to avoid the excess of spurious solutions. As the period-eccentricity relation depends on the radii of the sources, we need a better insight to check if the distribution behaves as expected.
The component masses were obtained from the table \dmTable{nss_masses} \citep[][Sect. 11.9]{2026gdr4.reptE..11A} when available, otherwise the primary mass was estimated using $T_{\rm eff}$ and $\log g$ and the radius was estimated from the mass and $\log g$. When not available the secondary mass was drawn using lower and upper uncertainties, or $\mathcal{M}_2=0.5\mathcal{M}_1$ on the average was assumed. The periastron distance $r_{p} = a(1-e)$ was then computed with the relative semi-major axis $a$ estimated from the period and the total mass. This allows to represent the eccentricity vs.~the periastron distance divided by the radius, \figref{fig:period_ecc} right. Few sources appear breaking the periastron distance limit below which Roche-lobe overflow would occur, suggesting that most outlying solutions have been filtered out.

Regarding the acceleration solutions (\fieldName{JerkColour}), their verification and astrometric comparisons with the 6-parameter AGIS solutions are described in the online documentation \citep[][Sect.~11.2.5.1, Figs.~11.7 and 11.8]{2026gdr4.reptE..11A}. 
The acceleration components $(g_{\alpha^*}, g_\delta)$ show no correlation with the proper motion components $(\mu_{\alpha^*}, \mu_\delta)$, with a null median difference and a constant robust dispersion over the entire proper-motion range, confirming the absence of contamination between linear and quadratic terms in the fit.
Also, the normalised parallax differences exhibit no systematic bias as a function of either \fieldName{ruwe} or $G$ magnitude down to the selection limit at $G = 18$.

\subsection{Astrometric binaries, from \gdr{3} to \gdr{4}}\label{ssec:cu4nss_dr3to4}

A posteriori, the quality of the \gdr{3} acceleration solutions \citep{DR3-DPACP-163} is demonstrated by the fact that they represented a true reservoir for the \gdr{4} orbits (\fieldName{Orbital} or \fieldName{AstroSpectroSB1}). Among the \gdr{3} \fieldName{Acceleration9}, \num{84293} among \num{91268} (92\%) now become orbits, with an average period of \num{1288}~days.
Concerning the \fieldName{Acceleration7}, \num{166647} among \num{246947} (67\%) become orbits, with an  average period of \num{1705}~days. 

\begin{figure}[h]
    \centering
\includegraphics[width=0.49\textwidth]{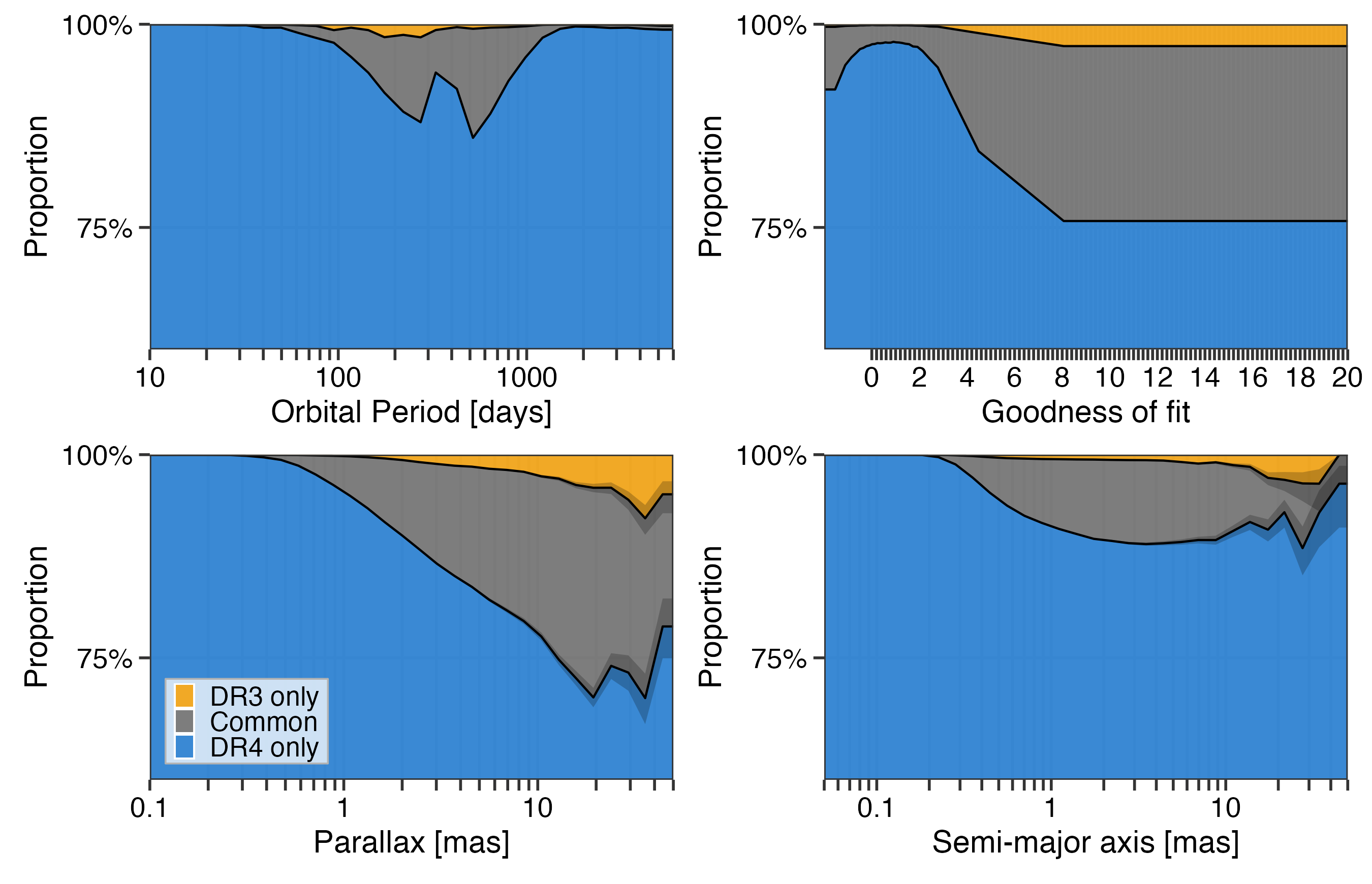}
    \caption{Rate of orbital solutions from \gdr{3} compared to \gdr{4}. The respective proportion (\%) is indicated vs.~\gdr{4} period, goodness-of-fit, parallax and semi-major axis: present in the two solutions in grey, DR3 only in yellow, DR4 only in blue. Binomial uncertainties are indicated around separation lines. Only the top 60\% are shown.}
\label{fig:dr3dr4}
\end{figure}

More surprisingly, a significant fraction (about \num{11000} i.e. 6.5\%) of the \gdr{3} orbits appear not having been confirmed. 
Grouping the orbital solutions (\fieldName{Orbital} +  \fieldName{AstroSpectroSB1}) of \gdr{3} with the \gdr{4} ones, \figref{fig:dr3dr4} counts the percentage of those that are in common (\num{158000}) and those that originate from either release only.
The orbits from \gdr{3} now missing tend to preferentially have periods of less than one year and exhibit poor fit quality, large parallax and semi-major axis, characteristics that do not align with the distribution observed for the dataset as a whole. The interpretation is as follows: with only 34 months of observations, it was difficult to disentangle the parallactic effect from an orbital motion or scan-angle related signals. Consequently, erroneous solutions may have been obtained, accompanied by a poor goodness of fit.

However, this is not the only reason why some solutions may have disappeared. For example, \gdr{4} 2995961897685517312, one of the 21 neutron star candidates selected from \gdr{3} astrometric binary solutions \citep[][]{ElBadry2024NSSamp}, has now been filtered out \afterReferee{due to its short period plus SA\_ASTRO\_3PSI > 5 (\secref{sec:app_models})}.

\def\heighfactor{0.2}
\begin{figure*}[h]
    \centering
\includegraphics[width=\textwidth, height=\heighfactor\textwidth]{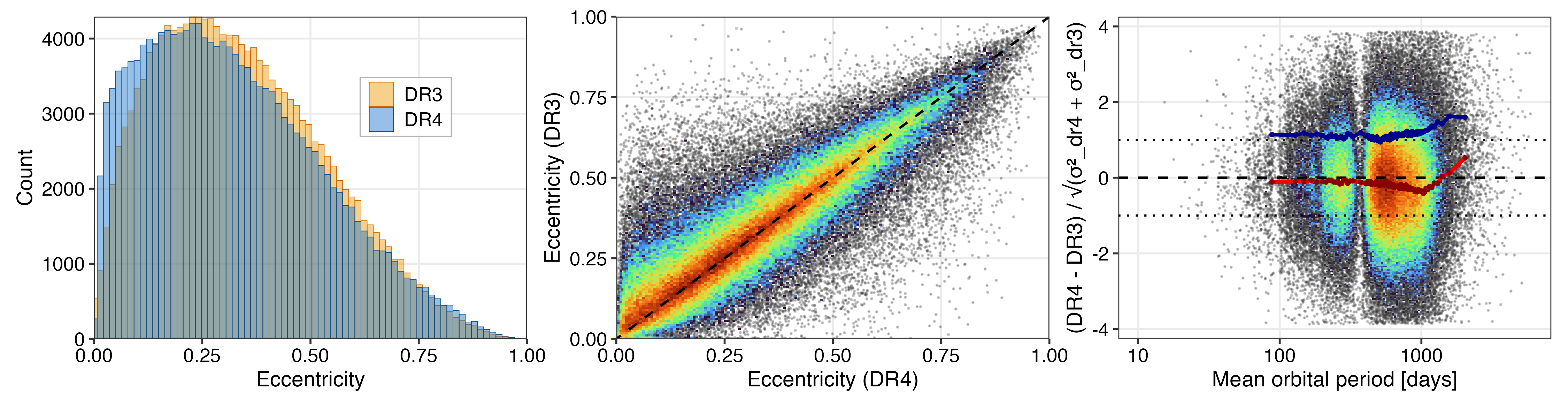}
\includegraphics[width=\textwidth, height=\heighfactor\textwidth]{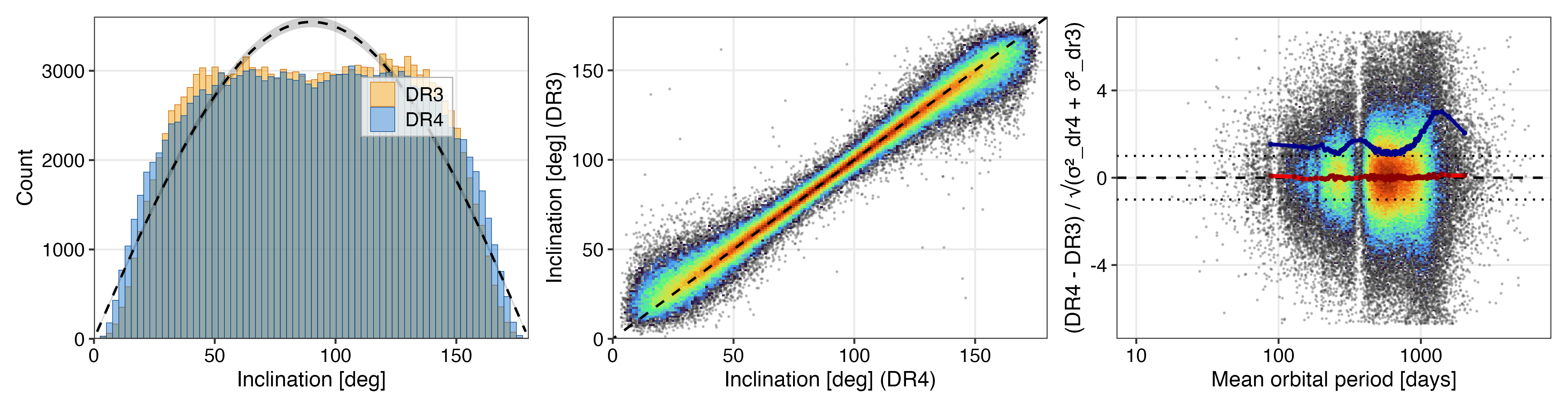}
    \caption{Orbital solutions in common between \gdr{3} and \gdr{4}. Left: histogram for the two orbital solutions (yellow: DR3, blue: DR4); Middle: DR3 vs DR4; Right: differences normalised by the quadratic sum of the uncertainties vs the average of the DR3 and DR4 period, with density of points represented in colour gradient. Running medians (expected around 0) are represented in red and gaussian MAD (expected around 1) in blue.}
\label{fig:dr3dr4inc}
\end{figure*}

Focusing on the orbital solutions (\fieldName{Orbital} + \fieldName{Astro\-Spectro\-SB1}) in common between \gdr{3} and \gdr{4}, there is little remarkable change for most parameters. In particular, the study of the parameter differences suggests that both uncertainties look correctly estimated. There is a bias in parallax, which is due to the known global zero-point difference between the two releases (DR4 being more negative); there are also period and semi-major axis biases at large periods (for orbits not fully covered in DR3). Interestingly, for eccentricity and inclination, \figref{fig:dr3dr4inc}, although there are no significant differences (right panels), the distributions (left panels) are not fully similar, with a larger number in DR4 of low $\sin(i)$ and low eccentricities, due to a reduction of uncertainties.

Solutions may however have their nature changed. For example, \citet{Simon2026} made a radial velocity follow-up of \gdr{3} solutions with mass functions large enough to suggest that the companion is a black hole or neutron star: they discarded all. If we focus on the 9 \fieldName{Orbital} and 2 \fieldName{AstroSpectroSB1} DR3 solutions, what remains now are 5 \fieldName{Orbital} and 2 \fieldName{AstroSpectroSB1} DR4 solutions. \gdr{4} 1864406790238257536 does not change, but is an SB2, \gdr{4} 5593444799901901696 looks like a ternary, as a 20~d period is present \citep{Simon2026}; the periods of \gdr{4} 3640889032890567040, 6588211521163024640 and 6802561484797464832 have significantly decreased, \gdr{4} 6281177228434199296 and 6593763230249162112 have their periods increased, all having now their 84th percentile on the secondary mass \fieldName{m2_upper} $< 1.8$\Msun, as indicated in the \dmTable{nss_masses} table.

\subsection{Astrometric comparisons}\label{ssec:cu4nss_astro}

Insight on the astrometric results can be gained by comparing the orbital solutions with the single-star model (AGIS), using the NSS \fieldName{Orbital} plus \fieldName{AstroSpectroSB1} solutions. 
\figref{fig:NSSvsAGIS} and \figref{fig:NSSvsAGIS2} compare the parallaxes (plots on the left 
and middle) and the pmra (right), plotting the differences NSS-AGIS
(left) or their normalised differences (middle and right). How to
correctly \quoting{normalise} the differences is complex, as the uncertainty on the differences $\Delta$ is
$\sigma_\Delta = \sqrt{\sigma_{\rm {NSS}}^2 + \sigma_{\rm {AGIS}}^2 - 2\rho\,\sigma_{\rm {NSS}}\,\sigma_{\rm {AGIS}}}$ while the correlations $\rho$ between AGIS and NSS are unknown.
To simplify, we assume in a first step that this correlation is constant and that both uncertainties were unbiased when the orbital signal is very small, i.e. for very small orbits. In this case the gaussian MAD of the differences normalised by the quadratic sum of uncertainties can provide a rough estimate of the correlation coefficient by comparison of the observed dispersion with the formal uncertainties. 
Noting $d = (\varpi_{\rm {NSS}} - \varpi_{\rm {AGIS}}) / \sqrt{\sigma_{\varpi\rm {NSS}}^2 + \sigma_{\varpi\rm {AGIS}}^2}$  
then $\mathrm{Var}(d) =  \frac{\sigma_{\rm{NSS}}^2 + \sigma_{\rm{AGIS}}^2 - 2\rho\sigma_{\rm{NSS}}\,\sigma_{\rm{AGIS}}}{\sigma_{\rm{NSS}}^2 + \sigma_{\rm{AGIS}}^2}$, so $\rho \approx \frac{\sigma_{\rm{NSS}}^2 + \sigma_{\rm{AGIS}}^2}{2\,\sigma_{\rm{NSS}}\,\sigma_{\rm{AGIS}}} (1 - \mathrm{MAD}^2(d))\approx 1 - \mathrm{MAD}^2(d)$.
For the 2515 sources with $a_0 < 0.05$ mas, the average correlation was thus estimated to be $\approx$ 0.51, 0.21, 0.41 for parallax, pmra and pmdec respectively. Once the correlation estimated, the MAD of $\Delta/\sigma_\Delta$ should be around 1 if the uncertainties are correctly estimated.

Instead, \figref{fig:NSSvsAGIS} and \figref{fig:NSSvsAGIS2} show that the dispersion (running MAD, in blue) increases with brightness, RUWE and especially semi-major axis, indicating that the AGIS uncertainties are underestimated when the single star model is applied on non-single star, increasing with the perturbation level. This represents a factor 3 underestimation for bright stars and much larger than 5 on proper motions for long periods. This underestimation, which was already present in DR3 \citep{2021MNRAS.506.2269E}, originates from the weighting and excess noise being simultaneously determined in AGIS, as described in \citet[][Sect. 4.5]{DR4-DPACP-215}. 
Due to our assumptions of constant correlation and unbiased uncertainties for small semi-major axis, the underestimation of the uncertainties is probably larger than what \figref{fig:NSSvsAGIS} and \figref{fig:NSSvsAGIS2} show.

One consequence is that the formal precision of AGIS parallaxes of NSS stars which can be found in the \dmTable{all_source_astrometry} table can't be compared at face value to the NSS parallax uncertainty in \dmTable{nss_two_body_orbit} / \dmTable{nss_acceleration_astro} tables without a proper account of the underestimation factor, or it would not be understandable why they superseded the AGIS solution in the \dmTable{gaia_source} table.

With periods near one year, a bias on AGIS parallaxes that have absorbed the orbital motion is present as expected, and a bias on their uncertainties is also present. Apart from this effect, there is no significant difference between AGIS and NSS parallaxes which generally remain at the $\mu$as level (left plots). One may also note that the effect with pseudocolour is rather weak, both for bias and uncertainties, indicating that the absence of chromaticity handling in NSS solutions had no special adverse effect.

\subsubsection{Parallax zero-point}\label{ssec:cu4nss_zp}
Although one can expect that the systematic errors will be much smaller than the random errors for the \gdr{5} final release, they are still significantly present in \gdr{4} parallax, position and proper motion due to suboptimal estimations of the instrument calibrations and satellite attitude \citep[for a general discussion, see][]{DR4-DPACP-207}. We concentrate here on the parallax which is the astrometric parameter which matters most, as it is the one where the relative systematic error is usually the highest. 

Accounting for a significant parallax zero-point is mandatory also for binaries as the physical quantity of interest for orbits is the angular semi-major axis divided by the parallax. For e.g. black holes which can be detected at large distances, correcting the parallax is thus fundamental to estimate the mass function. 

What matters here is whether the calibrated zero-point for single stars applies to unresolved binaries as well, and the answer is positive (for partially resolved binaries, this is another story, as the colour of the two sources may be ill determined).

The reason is that the bias is contained in the epoch astrometry and it doesn't matter whether a single star model or a more elaborate time dependent model is applied. 
Even the fact that AGIS takes into account the chromaticity while NSS doesn't, does not seem to play a significant role, besides increasing slightly the dispersion.
That there is no difference of zero point between the two models has been shown on \figref{fig:NSSvsAGIS} by comparing the parallaxes obtained respectively by AGIS 6p and by the NSS models, showing no significant difference.

The calibrated zero point has itself an error (random and systematic) but its use decreases the systematic errors by nearly one order of magnitude as can be estimated from \citet{DR4-DPACP-207}, making it smaller than the random error. In summary, and this is the important point, the parallaxes for astrometric binaries {\it should be corrected} by the zero-point as estimated in \cite{DR4-DPACP-207} and available in \fieldName{tentative_parallax_bias} of the \dmTable{gaia_source} table.

\subsection{Comparisons with the alternative astrometric algorithm}\label{ssec:cu4nss_altorbits}
To validate current orbital solutions, the most obvious comparison is with the results of astrometric processing used for the discovery of exoplanets \citep{DR4-DPACP-223}. As the orbits from the algorithm described here also go down to the exoplanet domain\footnote{\num{6695} OASPC sources have 
\fieldName{exoplanet_candidate_hrd_proba} $> 0.1$
           OR (\fieldName{m2_lower} < $0.03$ AND \fieldName{lowmass_candidate_hrd_proba} $> 0.5$)
           OR \fieldName{m2_upper} $< 0.03$ in \dmTable{nss_masses}} while the \quoting{exoplanet pipeline} goes up to the stellar companions, we will simply denote the two solutions in what follows by using the respective \fieldName{solution_type} = \fieldName{Orbital}, \fieldName{AstroSpectroSB1} or \fieldName{OrbitalPoorlyConstrained} (noted OASPC) and \fieldName{OrbitalAlternative} (noted \quoting{Alter}).

\begin{figure}[h]
    \centering
\includegraphics[width=0.49\textwidth]{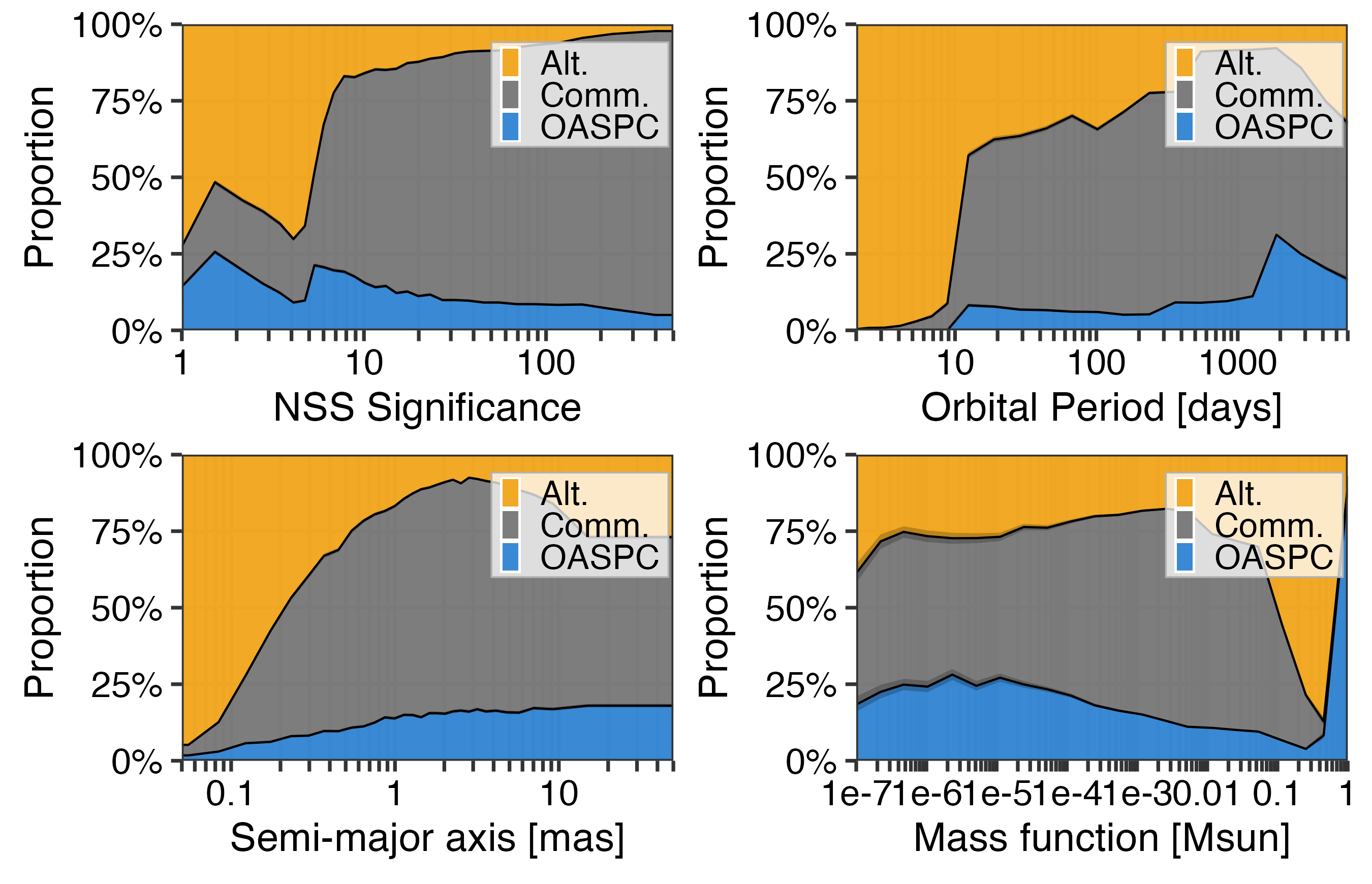}
    \caption{For solutions within 200~pc originating from either \fieldName{Orbital} +  \fieldName{AstroSpectroSB1} + \fieldName{OrbitalPoorlyConstrained}  (noted \quoting{OASPC}), or \fieldName{OrbitalAlternative} solution (noted \quoting{Alter}), the respective proportion (\%) is indicated vs solution significance, period, semi-major axis and mass function. The proportion of solutions common to the two solutions are in grey (noted \quoting{Comm.}), alternative solution only in yellow, OASPC solutions only in blue. Binomial uncertainties are indicated around separation lines.}
\label{fig:432437}
\end{figure}

The main differences between both solutions are the following. Mostly complete to sources within 200~pc, plus a small sample of known exoplanets, the input list of \fieldName{OrbitalAlternative} was roughly a subset of the input list for astrometric binaries. Although the same epoch transit-binned astrometric input data was used, the \fieldName{OrbitalAlternative} did not apply the TUWE factor. The models they tested were different, potentially extending to ternary systems (inner orbital plus outer trend or orbital plus orbital) when better fitting than binary. The period search algorithm was completely different. The parallax S/N and semi-major axis significance thresholds were also much smaller to access lower S/N planetary signals. See \citet{DR4-DPACP-223} for a full description.

Consequently, although it is expected that the OASPC and \fieldName{OrbitalAlternative} solutions are strongly correlated when the same orbital model is applied on a given source, the adopted processing methods, detection levels and filtering are not similar so the list of solutions may be different. 
To illustrate this, solutions of both origin were selected up to 200~pc only (to avoid the too large numbers of more distant OASPC sources). Over the \num{200320} solutions concerning \num{123729} unique sources, 75\% of sources are OASPC, 87\% are alternative and 62\% received both solutions. 

How the respective proportions are distributed as a function of significance, period, semi-major axis and mass function can be seen on \figref{fig:432437}.  When a solution is OASPC only or alternative only, the parameters are those from the solution; for solutions in common, the parameters from the alternative solution have been used for this plot. It appears that the excess of alternative solutions is due to a lower significance threshold, but also going down to much smaller semi-major axis, and periods smaller than 10 days. There may also be some spurious alternative solutions on the high mass function side, which is not a problem per se as the goal of alternative solutions was to detect low mass companions only.

Although not shown here, alternative solutions were also provided for ternary
systems (orbital+orbital or orbital+accelerations or jerk), cf. \citet{DR4-DPACP-223}. It appears that higher multiplicity had a minor effect only on parallax or proper motion of the binary only O/PC solutions.

Also, as has been mentioned, the \fieldName{Orbital\-Poorly\-Constrained} are very uncertain. However, among the \num{9665} solutions within 200~pc, \num{6576} also received an \fieldName{OrbitalAlternative} solution, which provides a sort of validation of the choice to keep these kind of solutions.

Concentrating now on the solutions in common between the two pipelines, \figref{fig:432437astro}, \figref{fig:432437periodecc} and  \figref{fig:432437angles} compare the various parameters of the two kinds of solutions. 
In these plots, we kept only \fieldName{Orbital} and \fieldName{OrbitalPoorlyConstrained} (O/PC) as the \fieldName{AstroSpectroSB1} behave differently as the spectroscopic solution removes the quadrant ambiguity of angles. 
The results concerning the angular parameters, parallax, proper motion and semi-major axis are shown in \figref{fig:432437astro}. As expected, the semi-major axis are more dispersed than the astrometric parameters, but the consistency between both solutions is still clear however.
On top of \figref{fig:432437periodecc} the left and middle plots show that the periods
found by O/PC and Alternative are extremely close, except periods probably below
10 days not searched by O/PC and that may have received an aliased period instead. There are extremely large correlations between the two solutions, going from a majority of nearly identical solutions to few solutions with different periods, so that estimating an average correlation coefficient would be meaningless. Consequently it was chosen for the plots represented on the right to normalise the differences O/PC minus alternative by the O/PC uncertainty only, explaining the very low MAD. On bottom of \figref{fig:432437periodecc}, the eccentricities also appear as very similar, although there is a group of alternative solutions with circular orbits (left and middle plots)\afterReferee{, noting that for circular O/PC solutions the former eccentricity value is indicated, while 0 is indicated for Alternative}. However this \quoting{excess} of circular alternative solutions also hide a \afterReferee{small} deficit of O/PC nearly circular solutions\beforeReferee{, see \secref{ssec:cu4nss_rvorbits}}, also visible \figref{fig:period_ecc} left\afterReferee{, about three hundred solutions, where the \fieldName{JerkColour} has been preferred over the \fieldName{Orbital} solution due to the BIC being incorrectly computed with the non-zero eccnetricity.}. 

The differences concerning the orbital orientation (inclination, position ascending node, argument of periastron) are represented in \figref{fig:432437angles}, with dashed lines representing the expected unbiased distribution. While the two latter angles are uniform and similar in the two algorithms, modulo $\pi$, the inclination has the same deficit of edge-on and face-on orbits. This is present in both solutions, albeit with a notable improvement compared to \gdr{3}, \figref{fig:dr3dr4inc}, indicating that the biases are due to the observation geometry rather than flaws in one algorithm.

Beside rare exceptions, the results thus appear remarkably consistent for what concerns the values of the estimated parameters, cross-validating both solutions, despite the fact that \fieldName{Orbital} and \fieldName{OrbitalPoorlyConstrained} solutions are being mixed in the comparison, with the latter of degraded quality.

\subsection{Comparisons with spectroscopic solutions}\label{ssec:cu4nss_rvorbits}

A significant fraction of systems are multiple rather than binary only, and spectroscopic surveys are more sensitive to inner (short-period) systems while astrometry detects preferentially outer (long-period) systems for comparable masses. Consequently, comparing astrometric binaries to spectroscopic binaries needs first to ensure that we are comparing the same pairs. For this, we can rely on sources with both astrometric and spectroscopic orbits that passed the combination criteria as defined in \citet{2026gdr4.reptE..11A}, Eq. 11.107 and could be combined into \fieldName{AstroSpectroSB1} solutions. Indeed this may exclude outliers due to incorrect astrometric or spectroscopic processing and may thus bias the comparison, but at least the biases on parameters or parameter uncertainties can still be analysed. 

\begin{figure*}[h]
    \centering
\includegraphics[width=\textwidth, height=\heighfactor\textwidth]{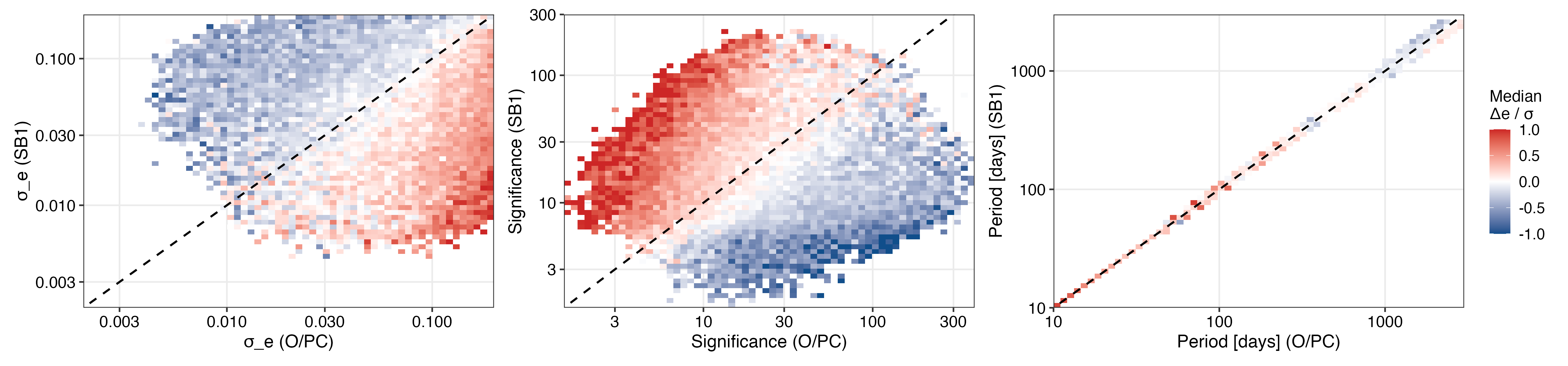}
    \caption{\fieldName{SB1} vs O/PC parameters coloured by the normalised difference on the eccentricity; left: uncertainty on eccentricity; middle: significance; right: period. On both astrometric and spectroscopic side, low S/N orbits suffer from a deficit of low eccentricities.}
\label{fig:Pe432434param}
\end{figure*}

For these \fieldName{AstroSpectroSB1} solutions, we extracted the unpublished initial \fieldName{Orbital} and \fieldName{SB1} solutions that were subsequently combined. We refer to \cite{DR4-DPACP-270} and the online documentation \citep[][Sect. 11.5]{2026gdr4.reptE..11A} for the description of these spectroscopic solutions and to its Sect. 11.8 for the combination. 

The period, eccentricity, argument of periastron and time of periastron comparisons are shown in \figref{fig:432434param}. As the astrometry alone does not know which of the two nodes is the ascending node, the spectroscopic orbit is needed to solve the ambiguity. Consequently, while we put the raw histograms of the numbers of solutions on the left figure for the argument of periastron, we corrected the quadrant for the astrometric orbit parameter in the middle and right figures. 
If we ignore for the moment the eccentricity, comparisons show an excellent agreement: a zero difference between astrometric and spectroscopic orbits, and the dispersion of the normalised differences being 1, strongly suggesting that both orbits have their parameters unbiased and their formal uncertainties representative of the external errors.

Concerning the eccentricity, several points need to be mentioned. First, the bias, decreasing with period, seen on the right figure was already present in \gdr{3} \citep[][Fig. 7.21]{2022gdr3.reptE...7P}. It is most probably related to the \cite{1971AJ.....76..544L} bias on the eccentricity which is a parameter constrained to be positive but that has an intrinsic estimation error. For what matters here, the bias appears on low significance, large eccentricity uncertainty, small periods astrometric solutions. \afterReferee{However, a bias} appears present as well on the low significance, large eccentricity uncertainty, large period spectroscopic solutions, as can be seen on \figref{fig:Pe432434param}. Although the bias is limited to one $\sigma$, accounting for it on e.g. the period-eccentricity relation analysis is of importance.

\section{Discussion and summary\label{sect:conclusion}}

Despite the already large number of solutions, improvements are still possible,
which are discussed here.

\subsection{Improving the solutions}\label{ssec:cu4nss_astrobin_improvements}
The validation period that followed the production phase of the NSS data allowed to find some improvements that would undoubtedly improve both the detection of other companions and the precision of NSS parameters:
\begin{itemize}
    \item The starting date for the operations should be set to JD = 2456941.621854619, just after the fourth payload decontamination and refocus (cf. Table 1.13 of the online Documentation), instead of JD  = 2456991.4814814813. This represents a gain of more than one month and a half compared to what has been used for NSS DR4 processing, that will improve the precision of the solutions, and possibly find new ones.
    \item The period search shall be extended below 10 days.
    \item Solutions which are both circular and face-on can be improved by an adapted model. Edge-on solutions can also be improved.
    \item Further spurious solutions can be discarded and the filtering adapted, cf. \secref{ssec:cu4nss_astrobin_scanangle}.
\end{itemize}

In order to use and improve the solutions, the software {\tt nsstools} has been made available
to the \gdr{4} users.\footnote{\url{https://www.cosmos.esa.int/web/gaia/dr4-nss-tools}}
The tool gives examples of how to fit an orbit using the epoch data and how to plot its orbit. 

A good illustration of its use would be for a source for which no NSS solution has been given in \gdr{4} due to the $P=10$ days lower threshold. For example, Cygnus X-1 (Gaia DR4 2059383668236814720). 

The astrometric+orbital solution  gives 
$\varpi=0.5071\pm 0.0087$ mas (corrected from the preliminary parallax bias), i.e. $d \approx 1972 \pm 34$~pc, 
$a_0=0.0434\pm 0.011$ mas,  
$P=5.6005\pm 0.0018$ days, 
$t_P=-1.3065\pm 0.5229$ days, $\Omega=111^{+49}_{-85}$\deg (through MCMC), 
$i=133.5\pm 21.9\deg$.
This is in nice agreement with 
$P=5.599829 \pm 0.000016$~d \citep{1999A&A...343..861B}, 
$\varpi=0.458\pm 0.035$ mas, $i=152.9\pm 0.7\deg$, $\Omega = 64.1\pm 1\deg$
\citep{2021Sci...371.1046M}.
With a dark companion, $a_1 = a_0 = 0.086 \pm 0.022$ au. Assuming the mass of the primary to be ${\cal M}_1 = 40.6 \pm 7.7\Msun$ \citep{2021Sci...371.1046M}, the derived black-hole mass is then ${\cal M}_2 = 21.8 \pm 7.6\Msun$ in agreement with ${\cal M}_2 = 21.2 \pm 2.2\Msun$ from \cite{2021Sci...371.1046M}.

\subsection{DR3-DR4 evolution and predictions for DR5}\label{ssec:cu4nss_astrobin_DR5}

The $\approx 22\times$ gain in number of orbital solutions between \gdr{3} to \gdr{4} can be surprising. Understanding the reason is also needed to avoid an incorrect prediction for \gdr{5}. Assuming the same filtering and significance threshold would be adopted and noting $T_3=34$ months, $T_4=66$ months, $T_5=10.5$~yr the observation windows for DR3, DR4 and DR5 respectively, it is useful to study the two regimes, $P < T$ where orbits are well covered and $P > T$ where the period distribution drops steeply, i.e. above $T_3 \approx 1000$~d for DR3 and above $T_4 \approx 2000$~d for DR4.

In the $P < T$ regime, below $T_3$ for DR3, the DR3-DR4 increase for the number of orbits is $\approx 13$; the average semi-major axis uncertainties for the DR3 and DR4 samples are respectively $\sigma_{a_0} \approx 0.039$ mas and 0.029 mas. The uncertainty ratio is then perfectly explained by the $1/\sqrt{T}$ expected increase of number of measurements, $0.029/0.039\approx \sqrt{T_3/T_4}$. The number of detected orbits depends mainly on the significance threshold $s > s_{\rm min}=5$ i.e. $a_0 > s_{\rm min}\sigma_{a_0} $. However $a_0 \propto P^{2/3} / d$ so the limiting distance is $d_{\rm max} \propto  1 / \sigma_{a_0} \propto \sqrt{T}$. Around the median distance of the \gdr{4} astrometric binaries ($d \approx 1.3$~kpc), the cumulative number of stars in \dmTable{gaia_source} ($G<17$, $\varpi/\sigma_\varpi>10$) grows only slightly faster than linearly with distance ($\propto d^{1.2}$). Consequently, the expected gain in number of sources below 1000~d from the increase of $d_{\rm max} \propto \sqrt{T}$ should only be a factor $\approx 1.5$ between \gdr{3} and \gdr{4}. This means that the observed factor 13 increase is mostly due to the change of filtering,  the lower significance threshold and lower parallax S/N threshold. 
Between \gdr{4} and \gdr{5}, in the $P < T_4 \approx 2000$~d regime, the limiting distance would increase by $\sqrt{T_5/T_4} = \sqrt{126/66} = 1.38$ (e.g.\ from $1.3$ to $1.8$~kpc, a factor $1.47$ in star counts), which would give $3.44 \times 1.47 \approx 5.0$~million orbits with $P<2000$~d in \gdr{5} compared to $3.44$~million in \gdr{4}.

For periods above $T$, what matters is $P/T$ only. Indeed, the DR3 and DR4 distributions of the normalised period $P/T$ have nearly identical shapes, with median $P/T \approx 0.50$ vs $0.57$ and 90\% quantile $\approx 0.92$ vs $0.95$. For \gdr{5}, the period distribution would consequently shift by a factor $T_5/T_4 = 1.91$ towards longer periods, up to $P \approx 4000$~d. This implies a semi-major axis larger by $1.91^{2/3} = 1.54$, while $\sigma_{a_0}$ decreases by $\sqrt{1.91} = 1.38$. The significance would thus be multiplied by $1.54 \times 1.38 = 2.13$, and so will the limiting distance, from 1.3 to 2.8~kpc. In \dmTable{gaia_source} ($G<17$), this corresponds to a factor $\approx 1.88$ in star counts, or $\approx 2.06$ when adding the $\approx 10\%$ rise of the intrinsic binary period distribution between $2000$ and $4000$~d. Since the $1.91$ period shift maps the $P \gtrapprox 2000/1.91 = 1048$~d orbits of DR4 (1.8 million) into the $P \gtrapprox 2000$~d regime of DR5, multiplying by $2.06$ yields $\approx 3.6$ million orbits with $P \gtrapprox 2000$~d in DR5.

This would give a total of $\approx 8.6$~million astrometric orbits for \gdr{5} over the whole period range, $\approx 2.3\times$ \gdr{4}, not counting the foreseen improvements.

\subsection{Conclusion}\label{conc}
\begin{figure}[h]
\centering
  \includegraphics[width=\hsize]{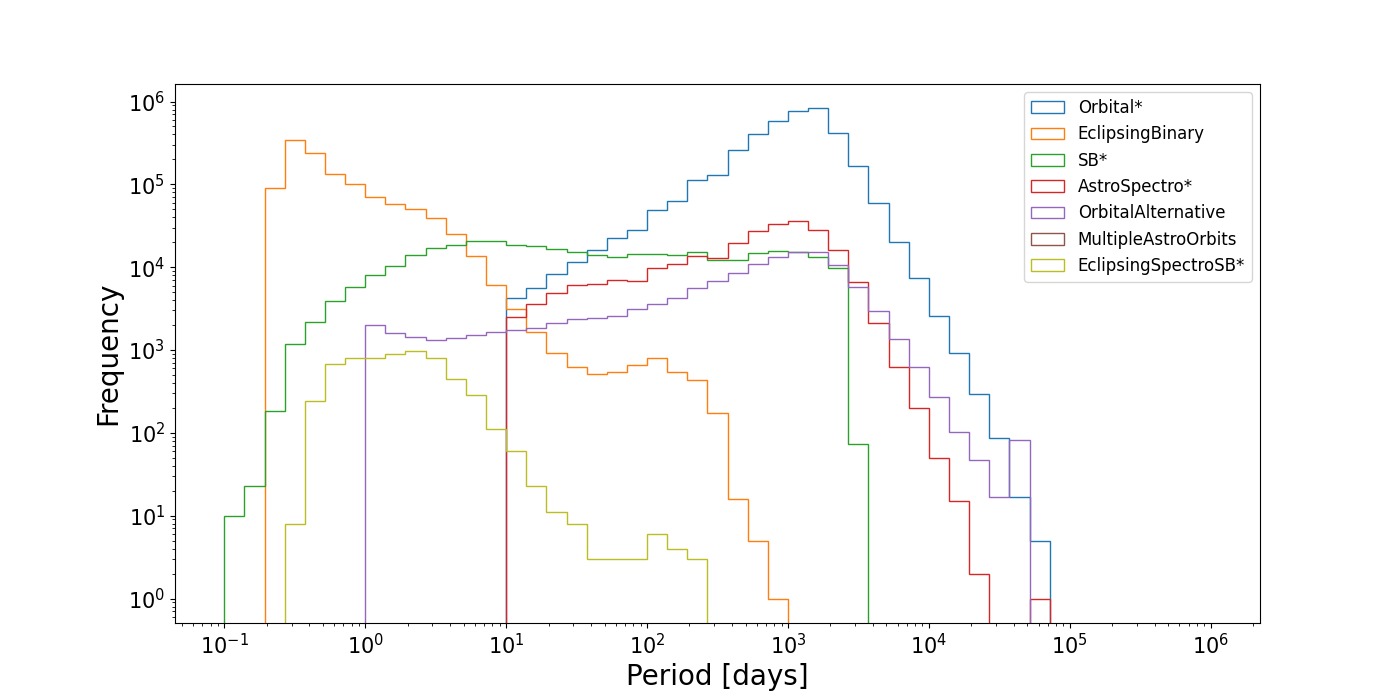}
    \caption{Frequency vs period of all kind of orbital solutions in the \gdr{4} catalogue. The Orbital* (O/PC) represent the major source of orbits over 100~d.
    }
    \label{fig:period_hist}
\end{figure}

\gdr{4} marks a major step forward in the study of unresolved multiple stellar systems, increasing the catalogue of astrometric solutions for non-single-star systems by more than one order of magnitude compared to \gdr{3}. Thanks to an extended time baseline of approximately 66 months and modified processing pipelines, \gdr{4} provides over 3.6 million astrometric orbital solutions, 3.3 million acceleration and jerk models, and 0.5 million low reliability candidate solutions, plus the variety of solution types for objects exhibiting variability-induced motion (VIM). This is the largest sample of orbits to-date, cf. \figref{fig:period_hist}. \citet{DR3-DPACP-100}: \quoting{\gdr{3}: a teaser for the hidden treasure} had indeed foreseen the treasure contained in DR4.

Improvements introduced for this release, notably the shift from RUWE-based input list to samples limited by distance and magnitude, the adoption of a Bayesian Information Criterion (BIC) for model selection, and the modelling of the scan angle to eliminate spurious solutions, have significantly enhanced the sample completeness. The extended time baseline has enabled the effective decoupling of true orbital motions from variations caused by parallax, decreasing the one-year period artefact that affected \gdr{3}. 
The validations show excellent consistency between the two main types of astrometric solutions, as well as between astrometric and spectroscopic solutions. While these validations provide confidence not only in this solution but also in the comparison data, biases (on e.g. inclination, eccentricity) do exist and must be taken into account.

This large catalogue provides the astrophysics community with an essential material for numerous fields of study. Gaia's astrometric orbits provide complete three-dimensional orbital solutions which, combined with parallax, complemented by radial velocities (from Gaia RVS or ground-based spectroscopy), eliminating the classic ambiguity of inclination, allow to obtain absolute dynamical masses, independent of any model. Historically, empirical dynamical masses calibrated via visual binaries were limited to nearby stars, but Gaia now extends this volume by several orders of magnitude, providing dynamical mass calibrations that will allow to test theoretical models of stellar structure and evolution. Already, the mass-luminosity relationship \citep{DR4-DPACP-234} has just been significantly improved.

Regarding the formation and evolution of binaries, by estimating the orbital parameters of hundreds of thousands of binaries with orbital periods ranging from 10 days to $\approx 10$ years, Gaia may make possible to differentiate between primordial eccentricity distributions and dissipation mechanisms. The mass ratio distribution can also be studied as a function of the primary star's mass and metallicity, providing direct observational tests for formation models. In all cases, the main challenge will be accounting for selection effects.

For systems with invisible components, \gdr{4} offers many opportunities for new discoveries. Already, using the alternative astrometric processing, thousands of brown dwarfs and exoplanets have been characterised \citep{DR4-DPACP-248,DR4-DPACP-292}. At the high-mass end of companions, \gdr{4} just increased the known catalogue of dormant stellar-mass black holes by one order of magnitude \citep{DR4-DPACP-225}, and allows for the search of additional compact companions.

\begin{acknowledgements}

This work presents results from the European Space Agency (ESA) space mission {\it Gaia}. {\it Gaia} data are being processed by the {\it Gaia} Data Processing and Analysis Consortium (DPAC). Funding for the DPAC is provided by national institutions, in particular the institutions participating in the {\it Gaia} Multilateral Agreement (MLA). The {\it Gaia} mission website is \url{https://www.cosmos.esa.int/gaia}. The {\it Gaia} archive website is \url{https://archives.esac.esa.int/gaia}. The detailed list of acknowledgements for the {\it Gaia} mission and data processing can be found in \citet{DR4-DPACP-297} and at \url{https://gea.esac.esa.int/archive/documentation/GDR4/Miscellaneous/sec_acknowl}. Instructions for how to acknowledge the use of {\it Gaia} data are given at \url{https://www.cosmos.esa.int/web/gaia-users/credits}.
\end{acknowledgements}

\bibliographystyle{aa}   
\bibliography{dpac,dr4-papers,dr4_ref_complete_link, other}

\begin{appendix}
\section{Input List Selection Criteria}\label{sec:app_list}
The processing was executed on \num{118530288} unique sources, constructed by aggregating the following samples:
\begin{itemize}
    \item Distance-limited list: $\varpi + 2 \sigma_\varpi > 2$~mas, $\varpi > 3 \sigma_\varpi$~mas, \fieldName{visibility_periods_used} $> 12$ \afterReferee{and 6-parameter AGIS solution, i.e.} \fieldName{astrometric_params} $= 95$ (\num{56235757} sources).
    \item Magnitude-limited list: $G < 16.5$, GoF $F_2 > 0$, $\varpi > 0.1$~mas, \fieldName{visibility_periods_used} $> 12$, and \fieldName{astrometric_params} $= 95$ (\num{63483560} sources, of which \num{58403893} were unique from the distance list).
    \item AGIS Accelerations: $G < 18$, $\varpi > 0.5$~mas, $\varpi/\sigma_\varpi > 20$, 2D acceleration significance $> 3$ (or 2D jerk significance $> 3$), \fieldName{visibility_periods_used} $> 11$, and \fieldName{astrometric_sigma5d_max} $< 100$~mas (\num{14253041} sources).
    \item Resolved acceleration solutions (component accelerations found in pairs): \num{539348} sources.
    \item High mass-function recovery list: to prevent the loss of faint, distant stars exhibiting large mass functions, a targeted list was added: \fieldName{ruwe} $> 1.15$, $16.5 < G < 19$, $\varpi + 2 \sigma_\varpi < 2$, \fieldName{ipd_gof_harmonic_amplitude} $< 0.2$, and \fieldName{ipd_frac_multi_peak} $\leq 1$ (\num{1733501} sources).
    \item Black Hole candidate list: sourced from \citet{Muller-Horn2026}, featuring MS or RGB sources with potential BH companions (\num{40692} sources).
\end{itemize}

\section{Acceptance Criteria}\label{sec:app_models}
The definitions of the model \fieldName{efficiency} and of the Gaussianised goodness-of-fit (\fieldName{gof}, $F_2$ statistic) follow \citet[][Sect. 7.6.5.6]{2022gdr3.reptE...7P} and \citet{DR3-DPACP-163}.
\begin{itemize}
\item Common Criteria (All Models):
\begin{itemize}
    \item Efficiency $> 0$
    \item $\sigma_\varpi < \beforeReferee{0.5}\afterReferee{\sqrt{0.5}}$~mas if $G < 18$
    \item SA\_ASTRO\_3PSI $< 5.2$ OR \fieldName{gof} $< 3$
    \item \fieldName{ipd_gof_harmonic_amplitude} $< 2$, SA\_PHO\-TO\_2PSI $< 10$, SA\_ASTRO\_3PSI $< 10$, \fieldName{ipd_frac_multi_peak} $< 10$, matchedObsWithMultiPeak $< 6$, matchedObsWithBlendedPeaks $< 6$.
\end{itemize}

\item Acceleration Solutions (\fieldName{JerkColour}):
\begin{itemize}
    \item Minimum constraints for execution: Transits $> 11$.
    \item Acceptance: \fieldName{gof} $< 25$, $\varpi/\sigma_\varpi > 20$, Significance $> 5$, Degrees of freedom (DoF) $\geq 20$.
\end{itemize}

\item Orbital Solutions:
\begin{itemize}
    \item Minimum constraints for execution: transits $> 13$ and visibility periods $\geq 13$.
    \item General Acceptance: $\varpi/\sigma_\varpi > \max(5, 500/P^{2/3})$, \fieldName{gof} $< 25$, $P > 10$~days, DoF $\geq 20$.
    \item Short-period penalty (if $P < 1$~yr): \fieldName{ipd_gof_harmo\-nic_amplitude} $< 0.5$, SA\_PHOTO\_2PSI $< 5$, SA\_ASTRO\_3PSI $< 5$, \fieldName{ipd_frac_multi_peak} $= 0$, matchedObsWithMultiPeak $= 0$, matchedObsWithBlendedPeaks $= 0$.
    \item Post-processing Publication Criteria (\fieldName{Orbital}): $\varpi/\sigma_\varpi > \max(7, 700/P^{2/3})$, DoF $\geq 25$, \fieldName{visibili\-ty_per\-iod_avail\-able} $\geq 25$, $\sigma_e \leq 0.5$ (if $\sigma_e$ is NaN, $e \leq 0.2$), $\sigma_i \leq \pi/2.5$.
    \item Post-processing Publication Criteria (\fieldName{Orbital\-Poorly\-Constrained}): $\varpi/\sigma_\varpi > \max(15, 1500/P^{2/3})$, DoF $\geq 25$, \fieldName{visibili\-ty_period_available} $\geq 25$, $\sigma_e \leq 0.5$ (if $\sigma_e$ is NaN, $e \leq 0.2$), $e \leq 0.95$, $\sigma_i \leq \pi$, \fieldName{gof} $< 6$, $P \geq 365.25$~days, Significance $\geq 1$, alternative significance $s_{\rm alt} = a_0/(\sigma_\varpi\sqrt{\nu}) > 2$.
\end{itemize}

\item VIM Models:
\begin{itemize}
    \item VIMF: Execution: number of transits $> 8$ and number of visibility periods $\geq 8$. Validity: \fieldName{gof} $< 25$, $\varpi/\sigma_\varpi > 10$, $\sigma_\varpi < 0.1$~mas, $\mathrm{significance} > 5$, $\mathrm{DoF} \geq 30$, $\gmag < 15$, and $\sigma_f > 0.08$.
    \item VIML: Execution: number of transits $> 11$ and number of visibility periods $\geq 11$. Validity: \fieldName{gof} $< 25$, $\varpi/\sigma_\varpi > 10$, $\sigma_\varpi < 0.1$~mas, $\mathrm{significance} > 5$, $\mathrm{DoF} \geq 30$, $\gmag < 15$, $\sigma_f > 0.05$, and $\sqrt{\sigma_{\Delta\alpha^*_{V|B}}^2+\sigma_{\Delta\delta_{V|B}}^2} < 1.0$~mas.
    \item VIMA2 \& VIMA4: Execution: number of transits $> 12$ and number of visibility periods $\geq 12$ for \fieldName{VIMA2}; number of transits $> 14$ and number of visibility periods $\geq 14$ for \fieldName{VIMA4}. Validity: \fieldName{gof} $< 25$, $\varpi/\sigma_\varpi > 10$, $\mathrm{significance} > 5$, $\sigma_\varpi < 0.1$~mas, $\mathrm{DoF} \geq 30$, $\gmag < 15$, $\sigma_f > 0.05$, $\bar{F}_\mathrm{cms}/\sigma_{\bar{F}_\mathrm{cms}} > 3$, $|\rho_g/\sigma_{\rho_g}| > 3$, $\mathrm{norm}(\Delta\alpha^*_{V|B},\Delta\delta_{V|B})/\sigma_{\mathrm{norm}(\Delta\alpha^*_{V|B},\Delta\delta_{V|B})} > 3$, $|\bar{F}_\mathrm{cms}-1| > 0.1$, $|\bar{F}_\mathrm{cms}-1| > 5\sigma_{\bar{F}_\mathrm{cms}}$, and for \fieldName{VIMA4} additionally $\mathrm{norm}(\dot{g}_{\alpha^*},\dot{g}_\delta) / \sigma_{\mathrm{norm}(\dot{g}_{\alpha^*},\dot{g}_\delta)} > 3$.
    \item VIMO: Execution: number of transits $> 14$ and number of visibility periods $\geq 14$. Validity: $\gmag < 15$, $\sigma_f > 0.05$, $\varpi/\sigma_\varpi > \max(10, 1000/P^{2/3})$, \fieldName{gof} $< 25$, $P > 10$~days, $\mathrm{significance} > 5$, $\sigma_\varpi < 0.1$~mas, $\bar{F}_\mathrm{cms}/\sigma_{\bar{F}_\mathrm{cms}} > 10$, $a_V/\sigma_{a_V} > 5$, $|\bar{F}_\mathrm{cms}-1| > 0.1$, $|\bar{F}_\mathrm{cms}-1| > 5\sigma_{\bar{F}_\mathrm{cms}}$, $\mathrm{DoF} \geq 30$, $\sigma_i < \pi$, $\sigma_\Omega < \pi$, $\sigma_\omega < 2\pi$; if $P < 1$~yr: \fieldName{ipd_gof_harmonic_amplitude} $< 0.5$, SA\_PHOTO\_2PSI $< 5$, SA\_ASTRO\_3PSI $< 5$, \fieldName{ipd_frac_multi_peak} $= 0$, matchedObsWithMultiPeak $= 0$, and matchedObsWithBlendedPeaks $= 0$.
\end{itemize}
\end{itemize}

\section{VIMA definitions}\label{sec:app_vima}
The along-scan LPC of VIMA2/VIMA4 has been modelled by:
\begin{eqnarray}
  w(t)&=&\Delta \alpha_{0,Ph}^*\sin(\theta)+\Delta\delta_{0,Ph}\cos(\theta)+\varpi f_w(t) \\
  &+&\mu_{\alpha^*,Ph}\Delta t\cdot\sin(\theta)+\mu_{\delta,Ph}\Delta t\cos(\theta)
  +(1-\bar{F}_\mathrm{cms}) \nonumber\\
  &\cdot& \left[\frac{\rho_g}{2}(\Delta t^2-T_A^2)\cdot(\Delta\alpha^*_{V|B}\cdot\sin(\theta)
  +\Delta\delta_{V|B}\cdot \cos(\theta))\right. \nonumber\\
  &+&\left.
  \frac{\dot{g}_{\alpha^*}\cdot\sin(\theta)+\dot{g}_{\delta}\cdot\cos(\theta)}{6}\left[\Delta t^2-T_B^2\right]\Delta t\right] \nonumber\\
  &+&\left[\bar{F}_\mathrm{cms}-\frac{\bar{F}_\mathrm{cms}\cdot \bar{F}}{F(t)} \right]  \nonumber\\
  &\cdot&\left[\left(1+\frac{\rho_g}{2}\Delta t^2\right)(\Delta\alpha^*_{V|B}\cdot\sin(\theta)+\Delta\delta_{V|B}\cdot\cos(\theta))\right. \nonumber\\
  &+& \Delta t\cdot(\mu_{\alpha^*,V|B}\cdot\sin(\theta)+\mu_{\delta,V|B}\cdot\cos(\theta)) \nonumber\\
  &+&\left.\frac{\dot{g}_{\alpha^*}\cdot\sin(\theta)+\dot{g}_{\delta}\cdot\cos(\theta)}{6}\Delta t^3\right] \nonumber
\end{eqnarray}
The significance for VIMA2 solutions is defined as:

\begin{equation}
    s=\left| \rho_g  \bar{F}_\mathrm{cms} \right|
    \sqrt{\frac{x_n}{x_d}}
\end{equation}

with
\begin{eqnarray}
    x_n &=& \Delta \alpha_{V|B}^{*2} \sigma^2_{\rho F\delta} +\Delta \delta_{V|B}^{2} \sigma^2_{\rho F\alpha} \nonumber\\
    &-&2 \Delta \alpha_{V|B}^* \Delta \delta_{V|B} \mathrm{cov}(\rho_g \bar{F}_\mathrm{cms} \Delta \alpha_{V|B}^{*},\rho_g \bar{F}_\mathrm{cms}  \Delta \delta_{V|B}) \nonumber\\
    x_d &=& \sigma^2_{\rho F\alpha} \sigma^2_{\rho F\delta} -\mathrm{cov}^2(\rho_g  \bar{F}_\mathrm{cms} \Delta \alpha_{V|B}^{*},\rho_g  \bar{F}_\mathrm{cms} \Delta \delta_{V|B})
\end{eqnarray}

Defining the following uncertainties:
\begin{eqnarray}
    \sigma_{\rho F\alpha}^2 & = & \sigma_{\rho F}^2\cdot\Delta \alpha_{V|B}^{*2}+\sigma_{\Delta \alpha_{V|B}^{*}}^2\cdot\rho_g^2 \cdot\bar{F}_\mathrm{cms}^2  \nonumber\\&-&2\cdot\mathrm{cov}(\rho_g \bar{F}_\mathrm{cms},\Delta \alpha_{V|B}^{*})\cdot\rho_g \cdot\bar{F}_\mathrm{cms}\cdot\Delta \alpha_{V|B}^{*}\\
    \nonumber
    \sigma_{\rho F\delta}^2 & = & \sigma_{\rho F}^2\cdot\Delta \delta_{V|B}^{2}+\sigma_{\Delta \delta_{V|B}}^2\cdot\rho_g^2 \cdot\bar{F}_\mathrm{cms}^2\nonumber\\&-&2\cdot\mathrm{cov}(\rho_g \bar{F}_\mathrm{cms},\Delta \delta_{V|B})\cdot\rho_g \cdot\bar{F}_\mathrm{cms}\cdot\Delta \delta_{V|B}\\
       \nonumber
\sigma_{\rho F}^2 & = & \sigma_{\rho_g}^2\cdot\bar{F}_\mathrm{cms}^2+\sigma_{\bar{F}_\mathrm{cms}}^2\cdot\rho_g^2 \nonumber\\&-&2\cdot\mathrm{cov}(\rho_g ,\bar{F}_\mathrm{cms})\cdot\rho_g \cdot\bar{F}_\mathrm{cms}
\end{eqnarray}

The significance for VIMA4 solutions is defined as:
\begin{equation}
    s=\bar{F}_\mathrm{cms}\sqrt{\frac{\dot{g}_{\alpha^*}^2\sigma_{F\dot{g}_{\delta}}^2+\dot{g}_{\delta}^2\sigma_{F\dot{g}_{\alpha^*}}^2-2\dot{g}_{\alpha^*}\dot{g}_{\delta}\mathrm{cov}(\bar{F}_\mathrm{cms}\dot{g}_{\delta},\bar{F}_\mathrm{cms}\dot{g}_{\alpha^*})}{\sigma_{F\dot{g}_{\alpha^*}}^2\sigma_{F\dot{g}_{\delta}}^2-\mathrm{cov}^2(\bar{F}_\mathrm{cms}\dot{g}_{\delta},\bar{F}_\mathrm{cms}\dot{g}_{\alpha^*})}}
\end{equation}

\section{Parameter Definitions (Tables)}\label{sec:app_params}
{
\onecolumn

\begin{longtable}{l|p{0.4\textwidth}|l|l}
  \caption[Parameters for \fieldName{JerkColour} solutions]{Definitions of parameters in the table \dmTable{nss_acceleration_astro} for \fieldName{JerkColour} solutions.}
  \label{tab:cu4nss_params_jerk}\\
 \hline\noalign{\smallskip}
parameter & description & field name & units \\
\hline
$\varpi$ & parallax & {\fieldName{parallax}} & mas\\
$\mu_{\alpha^*}$ & RA comp. of the proper motion& {\fieldName{pmra}} & mas~yr$^{-1}$\\
$\mu_{\delta}$ & Dec comp. of the proper motion &{\fieldName{pmdec}} & mas~yr$^{-1}$ \\
$g_{\alpha^*}$ & RA comp. of the acceleration & {\fieldName{acceleration_ra}} & mas~yr$^{-2}$ \\
$g_{\delta}$ & Dec comp. of the acceleration & {\fieldName{acceleration_dec}} & mas~yr$^{-2}$ \\
$\dot{g}_{\alpha^*}$ & RA comp. of the derivative of the acceleration & {\fieldName{derivative_acceleration_ra}} & mas~yr$^{-3}$ \\
$\dot{g}_{\delta}$ & Dec comp. of the derivative of the acceleration & {\fieldName{derivative_acceleration_dec}} & mas~yr$^{-3}$ \\
$\hat{\nu}_{\mathrm{eff}}$ & Pseudocolour & {\fieldName{pseudocolour}} & nm$^{-1}$ \\
\hline 
\end{longtable}

\begin{longtable}{l|p{0.4\textwidth}|l|l}
  \caption[Parameters for \fieldName{Orbital} and \fieldName{OrbitalPoorlyConstrained} solutions.]{Definition of parameters in the table \dmTable{nss_two_body_orbit} for {\fieldName{Orbital}} and {\fieldName{OrbitalPoorlyConstrained}} solutions.}
  \label{tab:cu4nss_params_orbital}\\
 \hline\noalign{\smallskip}
parameter & description & field name & units \\
\hline
$\varpi$ & Parallax & {\fieldName{parallax}} & mas\\
$\mu_{\alpha^*}$ & RA comp. of the proper motion of the centre of mass& {\fieldName{pmra}} & mas~yr$^{-1}$\\
$\mu_{\delta}$ & Dec comp. of the proper motion of the centre of mass &{\fieldName{pmdec}} & mas~yr$^{-1}$ \\
$a_0$ & semi-major axis of the photocentre orbit & {\fieldName{semi_major_axis}} & mas \\
$\omega$ & argument of the periastron & {\fieldName{arg_periastron}} & degrees\\
$\Omega$ & position angle of the nodes line& {\fieldName{pos_ascending_node}} &degrees\\
$i$ & inclination & {\fieldName{inclination}} &degrees\\
$e$ & eccentricity & {\fieldName{eccentricity}} &\\
$P$ & period & {\fieldName{period}} & days\\
$t_P$ & time of the periastron & {\fieldName{t_periastron}} & days\\
\hline 
\end{longtable}

\begin{longtable}{l|p{0.4\textwidth}|l|l}
  \caption[Parameters for \fieldName{VIMF} and \fieldName{VIML} solutions]{Definition of parameters in the table \dmTable{nss_vim_fl} for {\fieldName{VIMF}} and {\fieldName{VIML}} solutions.}
  \label{tab:cu4nss_params_vimf}\\
 \hline\noalign{\smallskip}
parameter & description & field name & units \\
\hline
$\varpi$ & Parallax & {\fieldName{parallax}} & mas\\
$\mu_{\alpha^*}$ & RA comp. of the proper motion of the centre of mass& {\fieldName{pmra}} & mas~yr$^{-1}$\\
$\mu_{\delta}$ & Dec comp. of the proper motion of the centre of mass &{\fieldName{pmdec}} & mas~yr$^{-1}$ \\
$D_{\alpha^*}$ & Offset in RA wrt reference photocentre position of the variable component & {\fieldName{vim_d_ra}} & mas \\
$D_\delta$ & Offset in Dec wrt reference photocentre position of the variable component & {\fieldName{vim_d_dec}} & mas \\
$\dot{D}_{\alpha^*}$ & Time derivative of the offset in RA wrt reference photocentre position of the variable component & {\fieldName{derivative_vim_d_ra}} & mas~yr$^{-1}$ \\
$\dot{D}_\delta$ & Time derivative of the offset in Dec wrt reference photocentre position of the variable component & {\fieldName{derivative_vim_d_dec}} & mas~yr$^{-1}$ \\
\hline 
\end{longtable}

\begin{longtable}{l|p{0.4\textwidth}|l|l}
  \caption[Correspondence of parameters for \fieldName{VIMA2}/\fieldName{VIMA4}]{Definition of parameters in the table \dmTable{nss_acceleration_astro} for \fieldName{VIMA2} and \fieldName{VIMA4} solutions.}
  \label{tab:cu4nss_params_vima}\\
 \hline\noalign{\smallskip}
parameter & description & field name & units \\
\hline
$\varpi$ & parallax & {\fieldName{parallax}} & mas\\
$\mu_{\alpha^*,Ph}$ & RA comp. of the proper motion of the photocentre& {\fieldName{pmra}} & mas~yr$^{-1}$\\
$\mu_{\delta,Ph}$ & Dec comp. of the proper motion of the photocentre &{\fieldName{pmdec}} & mas~yr$^{-1}$ \\
$\rho_g$ & acceleration coefficient & {\fieldName{acceleration_rho}} & yr$^{-2}$ \\
$\bar{F}_\mathrm{cms}$ & flux factor making the photocentre in the same place as the barycentre & {\fieldName{flux_factor_cms_vim}} & \\
$\Delta\alpha^*_{V|B}$ & Offset in RA of the variable comp. wrt the barycentre & {\fieldName{d_ra_var_bary}} &mas\\
$\Delta\delta_{V|B}$ & Offset in Dec of the variable comp. wrt the barycentre & {\fieldName{d_dec_var_bary}} &mas\\
$\mu_{\alpha^*,V|B}$ & RA proper motion of the variable component wrt the barycentre & {\fieldName{pm_ra_var_bary}} &mas~yr$^{-1}$\\
$\mu_{\delta,V|B}$ & Dec proper motion of the variable component wrt the barycentre & {\fieldName{pm_dec_var_bary}} & mas~yr$^{-1}$\\
$\dot{g}_{\alpha^*}$ & RA time derivative of the accel. of the variable star & {\fieldName{derivative_acceleration_ra_var}} & mas~yr$^{-3}$\\
$\dot{g}_{\delta}$ & Dec time derivative of the accel. of the variable star & {\fieldName{derivative_acceleration_dec_var}} & mas~yr$^{-3}$\\
\hline 
\end{longtable}

\begin{longtable}{l|p{0.4\textwidth}|l|l}
  \caption[Correspondence of parameters for \fieldName{VIMO}]{Definition of parameters in the table \dmTable{nss_two_body_orbit} for \fieldName{VIMO} solutions. Due to an editorial mistake, the field \fieldName{ref_flux_g} was not populated in the archive for VIMO solutions.}
  \label{tab:cu4nss_params_vimo}\\
 \hline\noalign{\smallskip}
parameter & description & field name & units \\
\hline
$\varpi$ & parallax & {\fieldName{parallax}} & mas\\
$\mu_{\alpha^*}$ & RA comp. of the proper motion of the barycentre& {\fieldName{pmra}} & mas~yr$^{-1}$\\
$\mu_{\delta}$ & Dec comp. of the proper motion of the barycentre &{\fieldName{pmdec}} & mas~yr$^{-1}$ \\
$\bar{F}_\mathrm{cms}$ & flux factor making the photocentre in the same place as the barycentre & {\fieldName{flux_factor_cms_vim}} & \\
$a_V$ & semi-major axis of the orbit of the variable wrt the barycentre & {\fieldName{semi_major_axis}} & mas \\
$\omega$ & argument of the periastron & {\fieldName{arg_periastron}} & degrees\\
$\Omega$ & position angle of the nodes line& {\fieldName{pos_ascending_node}} &degrees\\
$i$ & inclination & {\fieldName{inclination}} &degrees\\
$e$ & eccentricity & {\fieldName{eccentricity}} &\\
$P$ & period & {\fieldName{period}} & days\\
$t_P$ & time of the periastron & {\fieldName{t_periastron}} & days\\
\hline 
\end{longtable}

}

\section{Comparisons with AGIS, the alternative astrometric pipeline and SB1}\label{sec:app_alter}

\def\heighfactor{0.18}
\begin{figure*}[h]
    \centering
\includegraphics[width=0.33\textwidth, height=\heighfactor\textwidth]{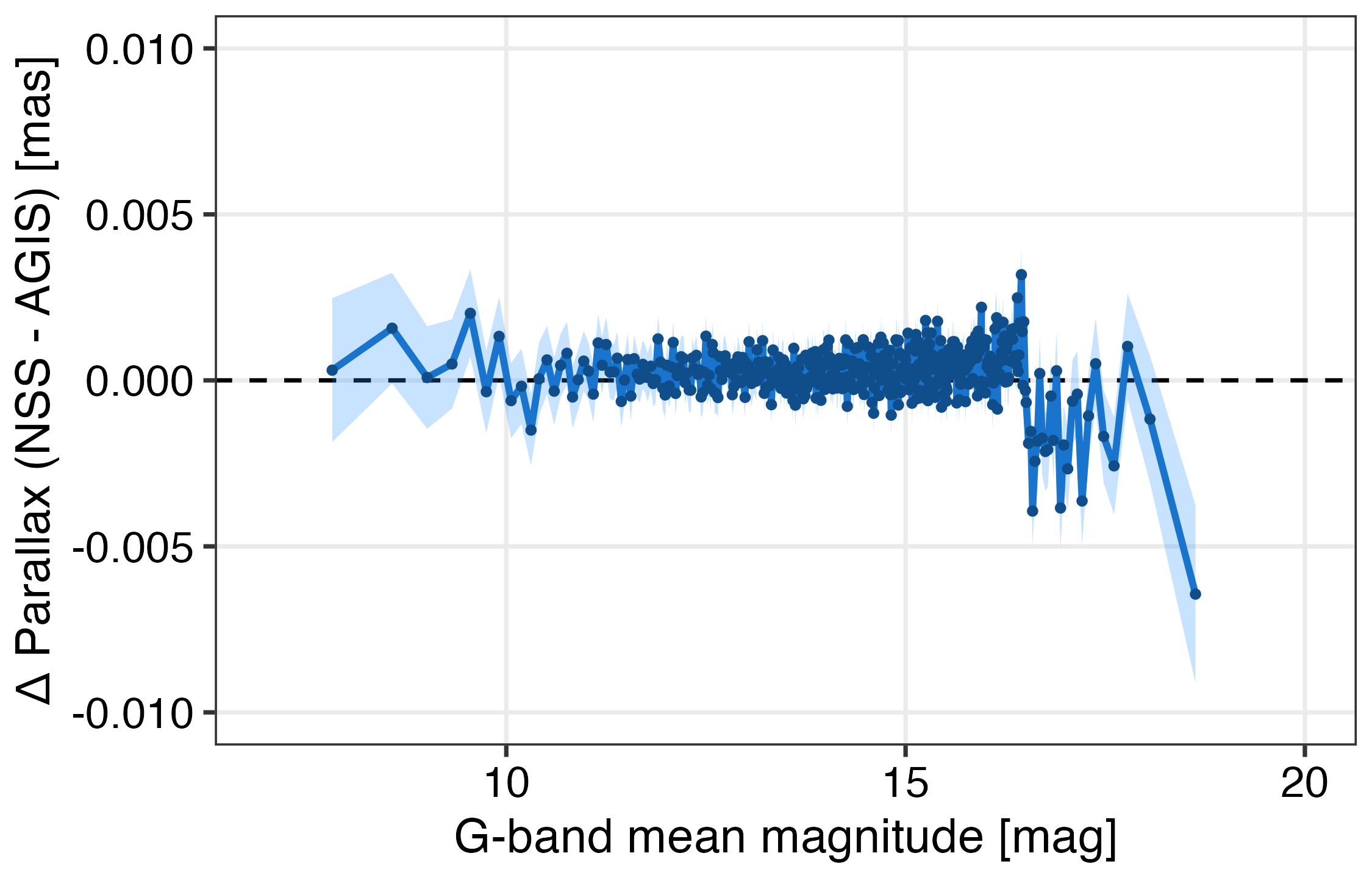}
\includegraphics[width=0.33\textwidth, height=\heighfactor\textwidth]{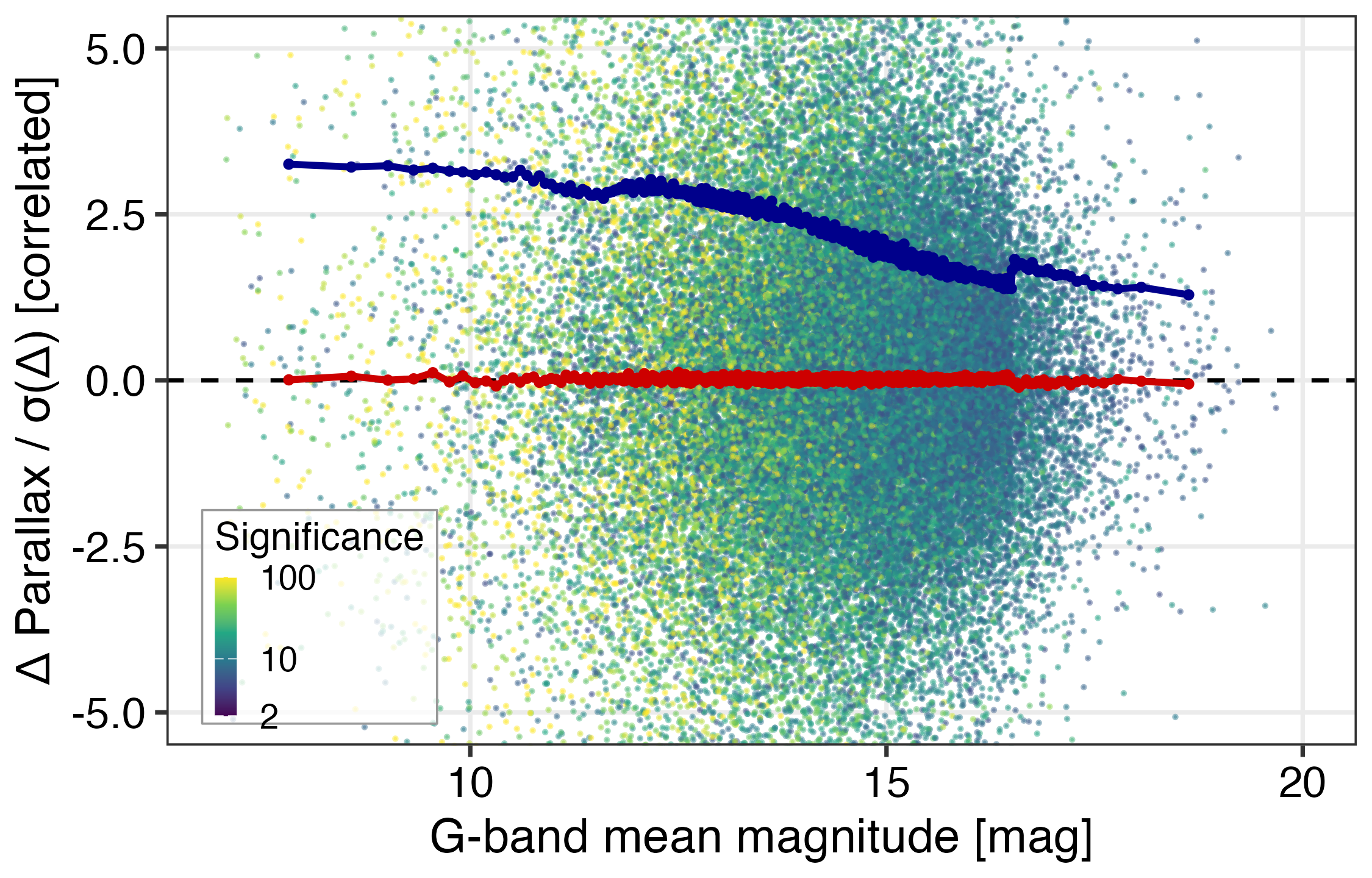}
\includegraphics[width=0.33\textwidth, height=\heighfactor\textwidth]{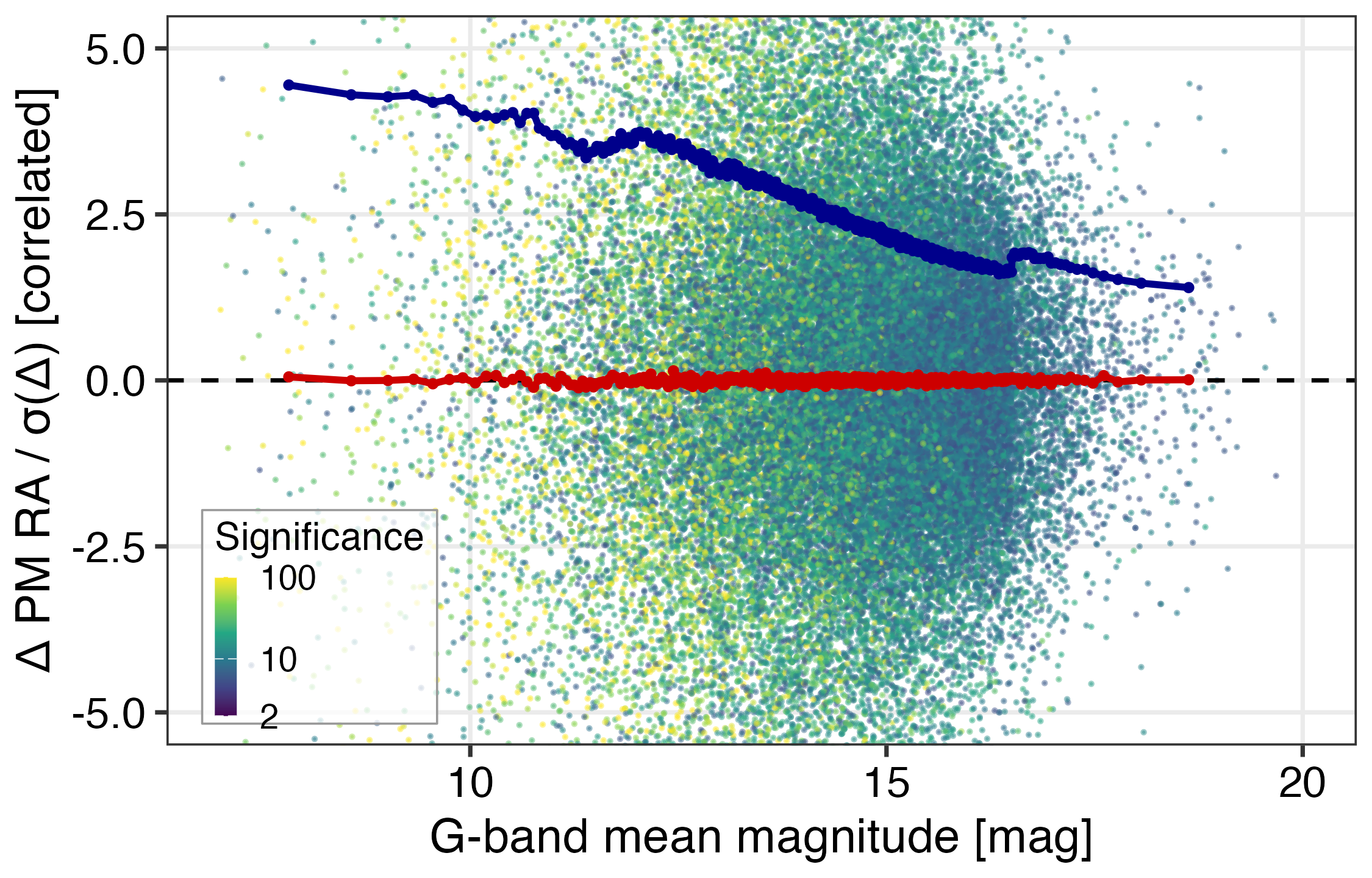}

\includegraphics[width=0.33\textwidth, height=\heighfactor\textwidth]{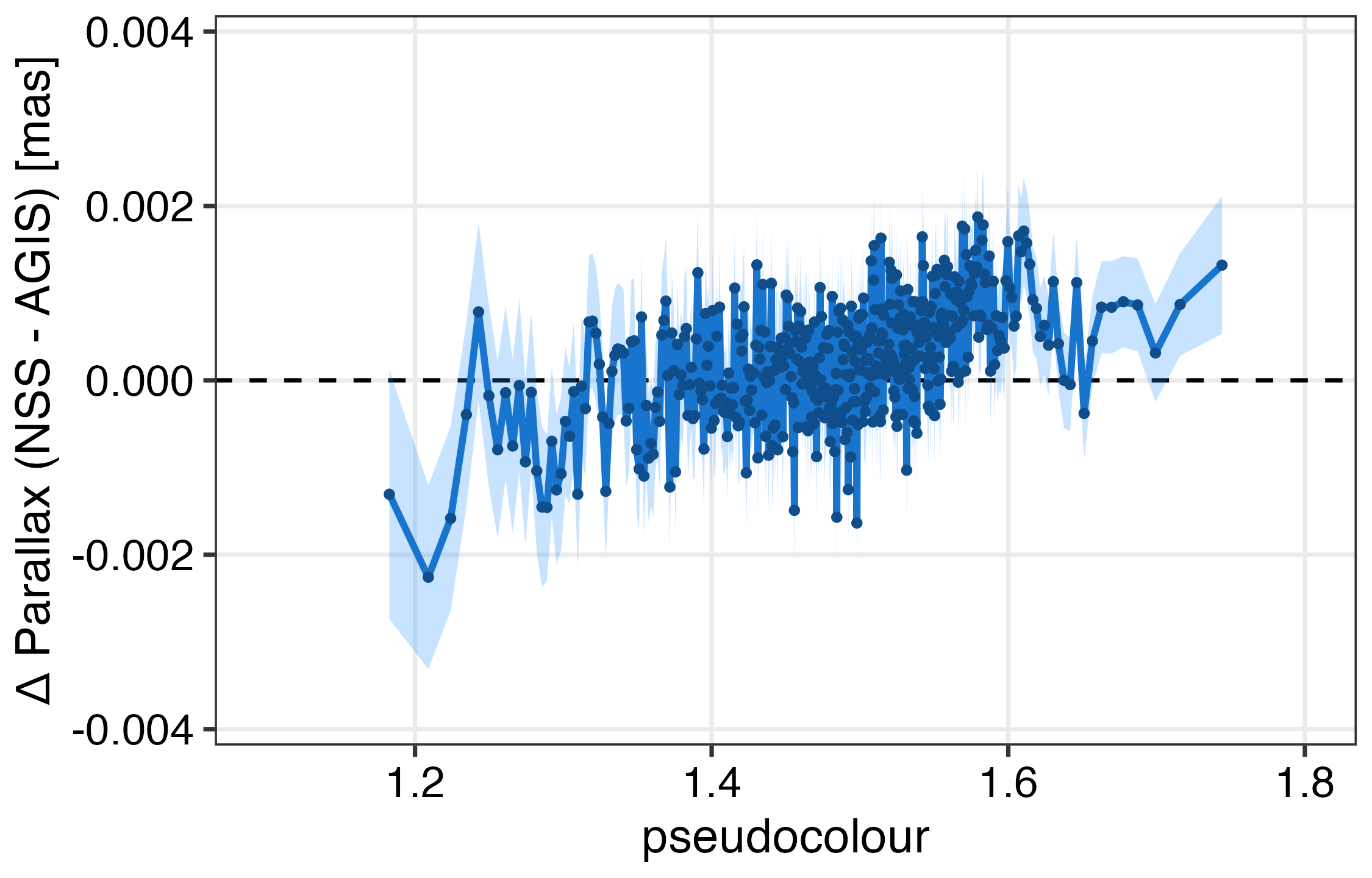}
\includegraphics[width=0.33\textwidth, height=\heighfactor\textwidth]{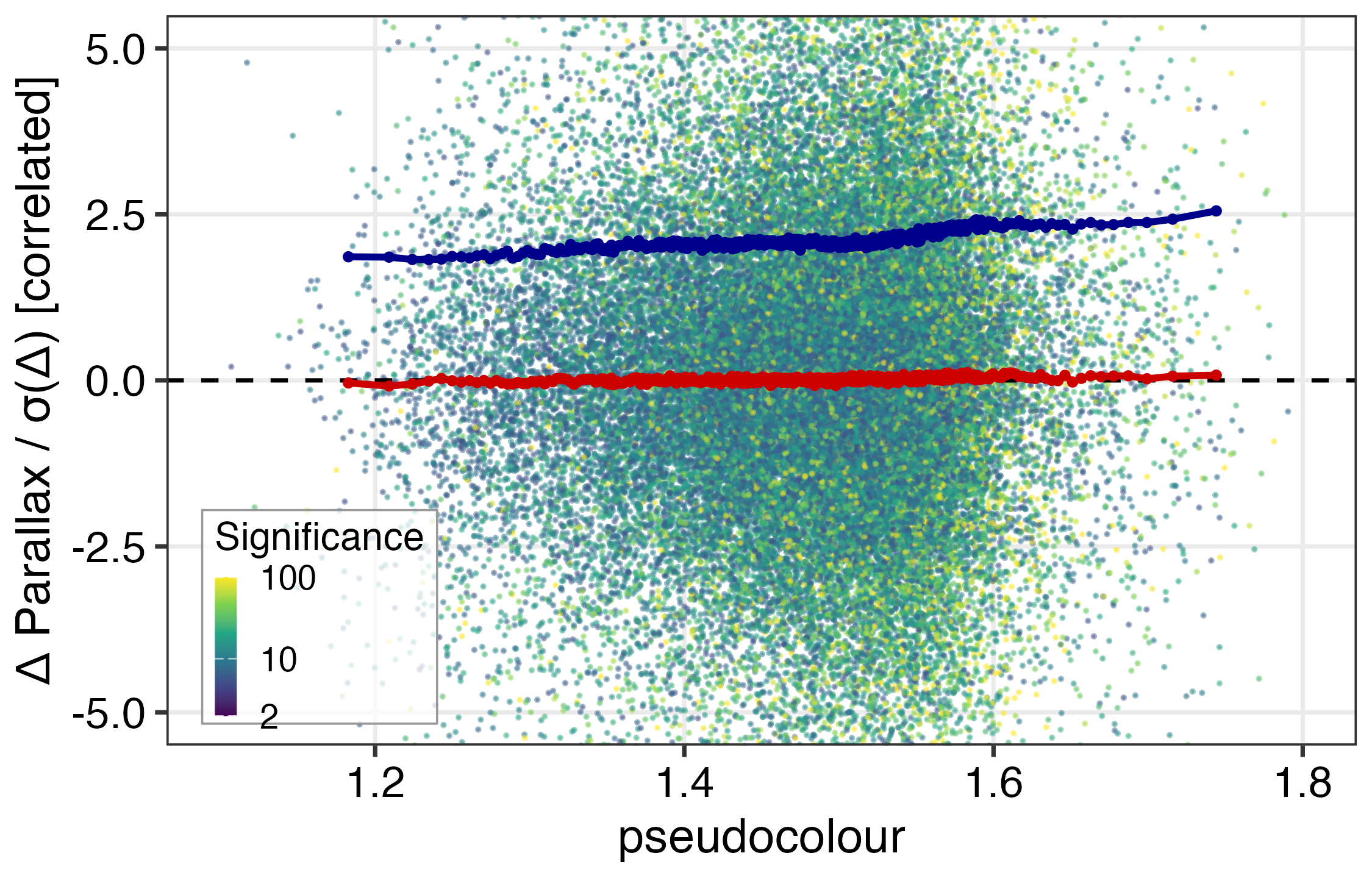}
\includegraphics[width=0.33\textwidth, height=\heighfactor\textwidth]{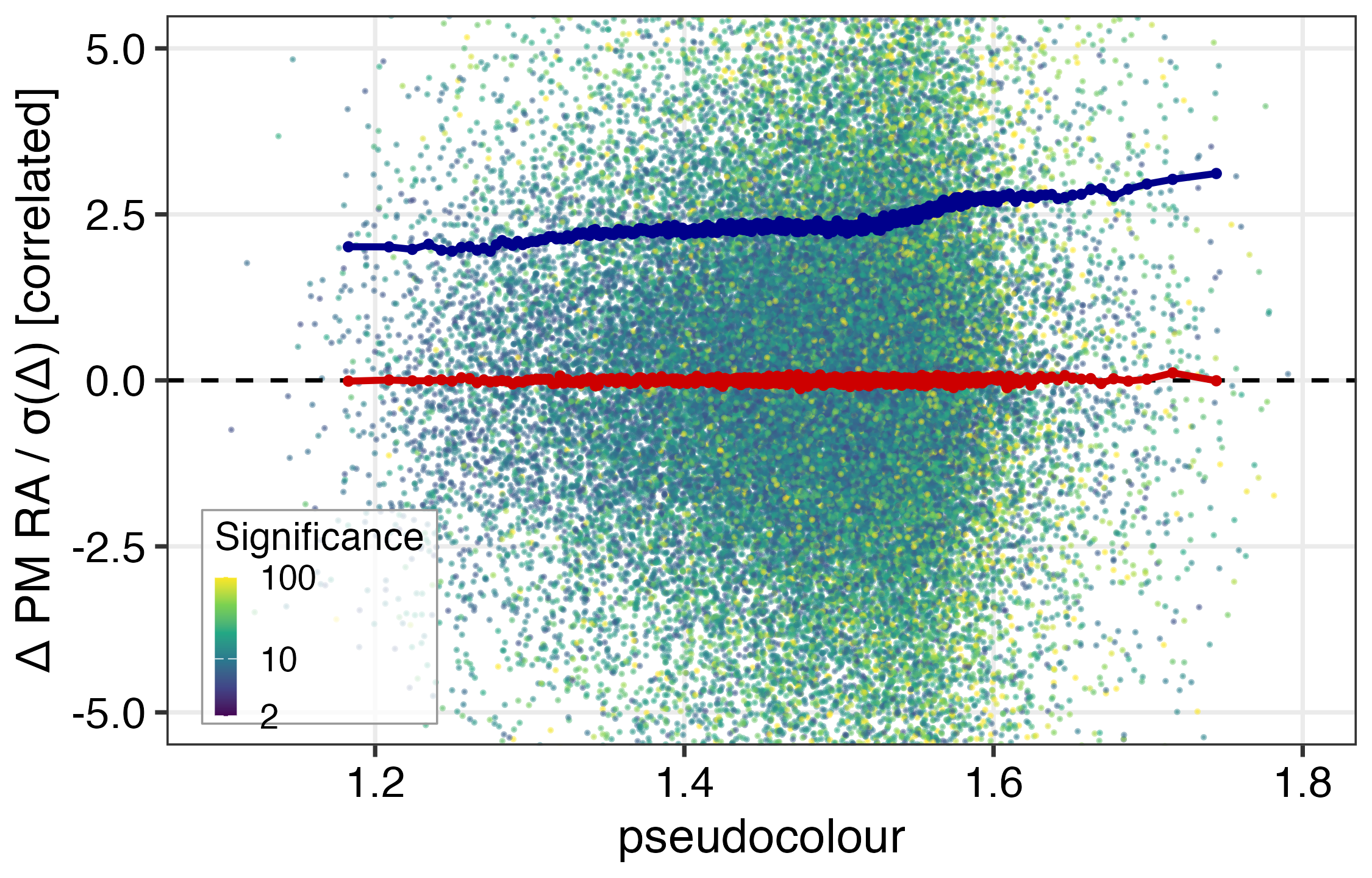}

\includegraphics[width=0.33\textwidth, height=\heighfactor\textwidth]{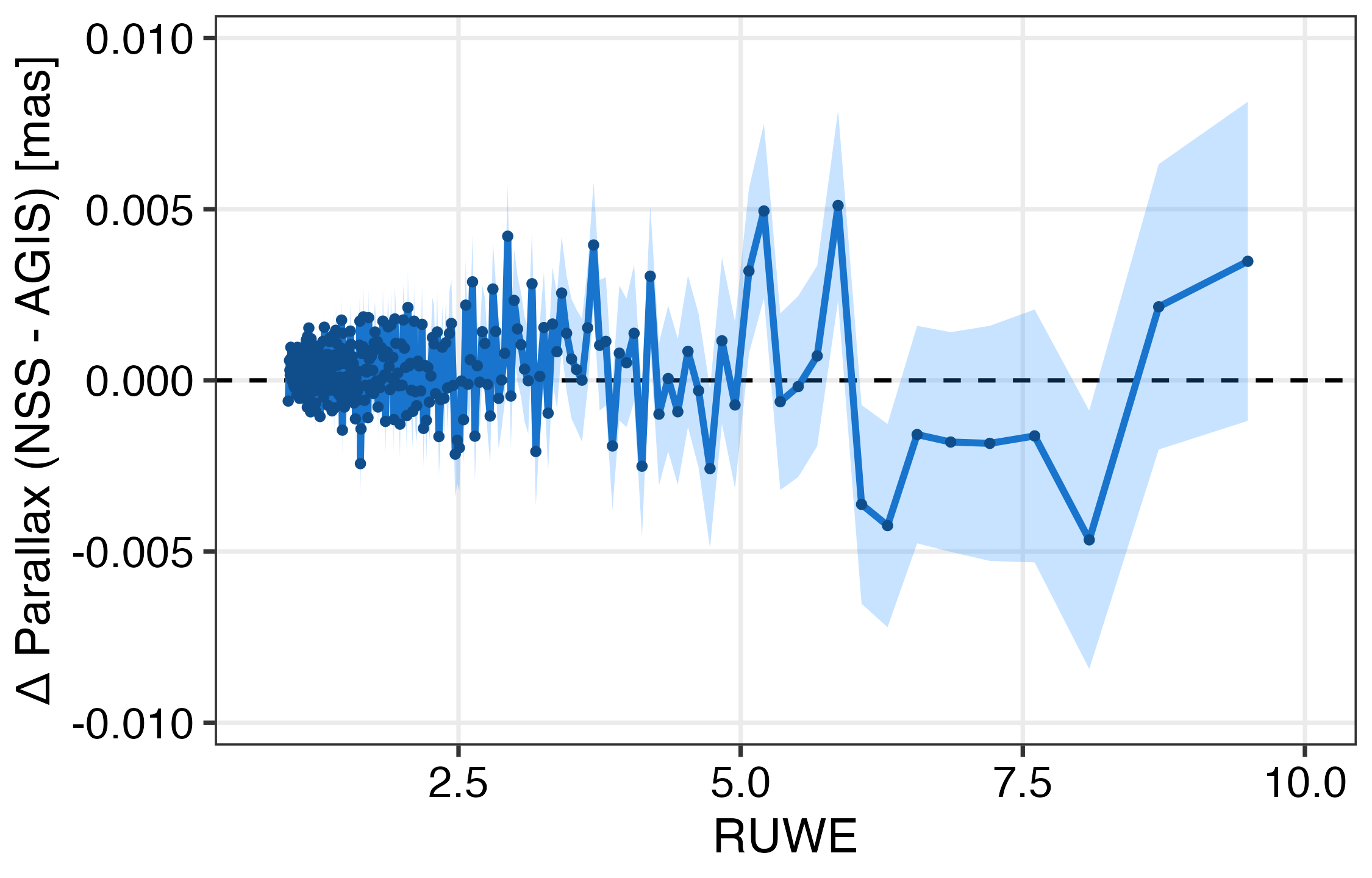}
\includegraphics[width=0.33\textwidth, height=\heighfactor\textwidth]{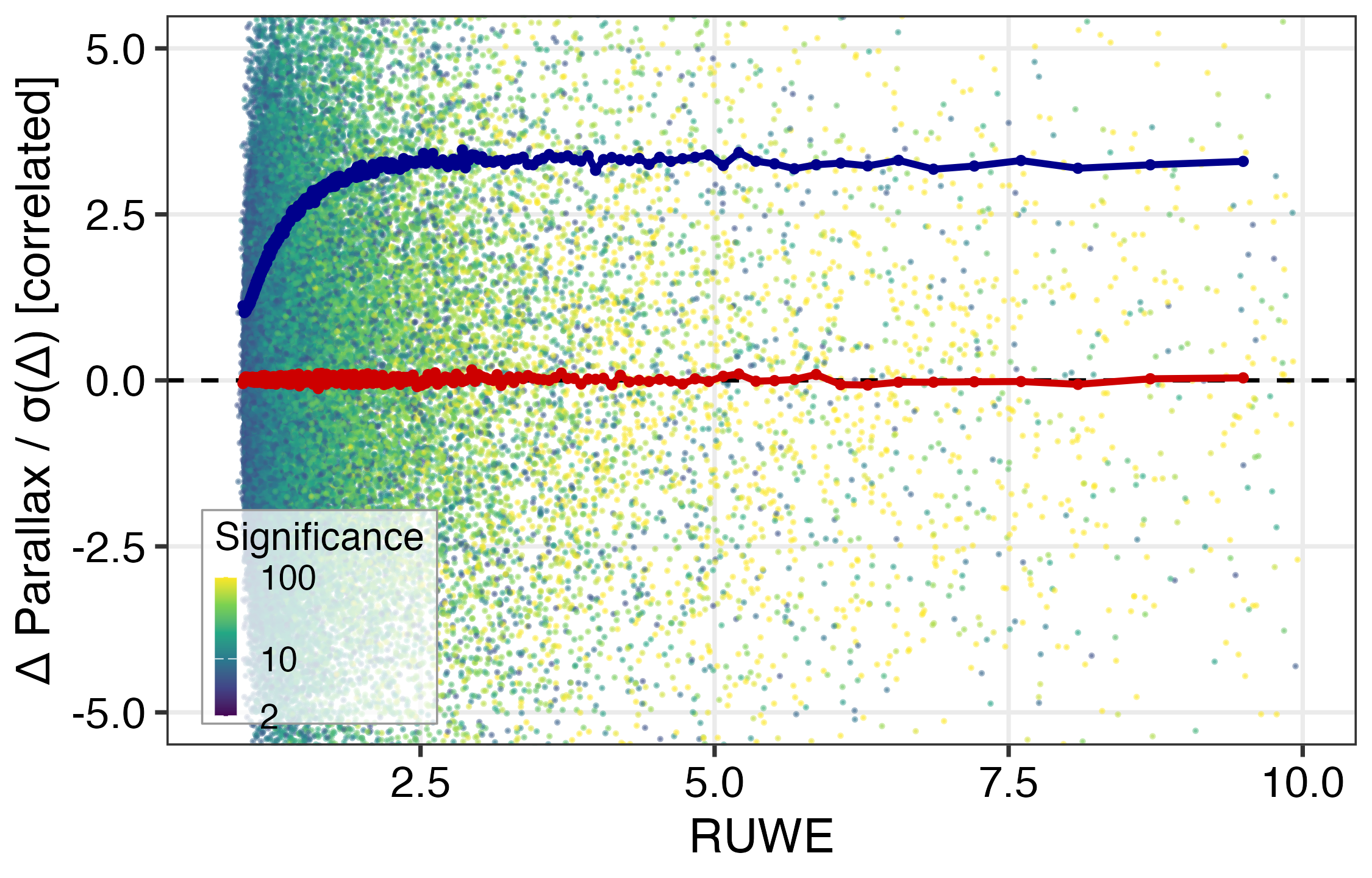}
\includegraphics[width=0.33\textwidth, height=\heighfactor\textwidth]{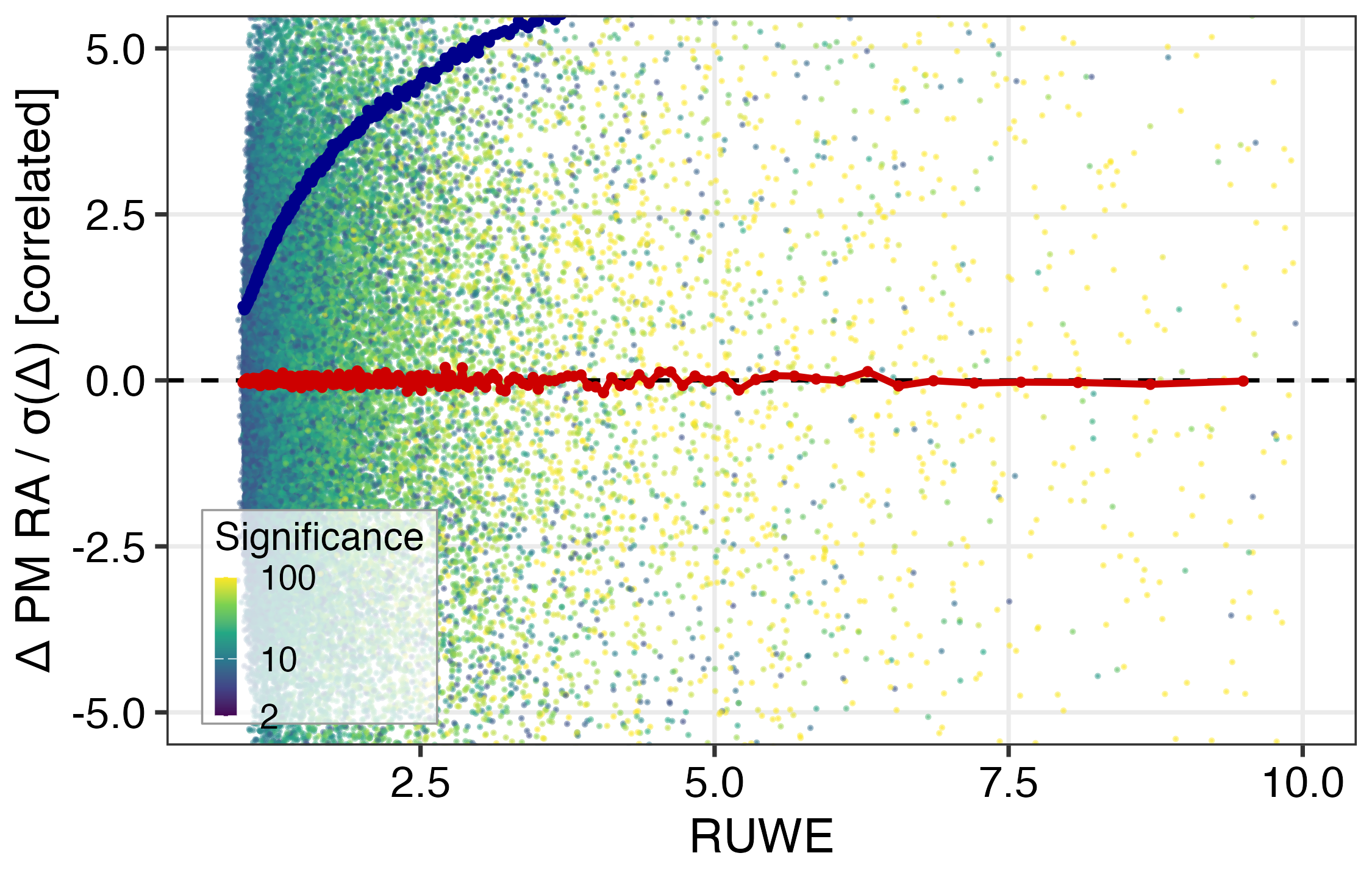}
    \caption[NSS vs AGIS]{Median differences between NSS (\fieldName{Orbital} plus \fieldName{AstroSpectroSB1}) and AGIS parallaxes by equal-population bins with $1\sigma$ uncertainty (left), parallax differences scaled by the quadratic sum of their uncertainties times a factor to account for correlations (middle), and scaled proper motion differences in right ascension (right). On the middle and right figures, the scaled differences are coloured by significance, median are represented in red and gaussian MAD in blue. From top to bottom, differences vs $G$ magnitude, pseudocolour, and RUWE.}
    \label{fig:NSSvsAGIS}
\end{figure*}

\begin{figure*}[h]
    \centering
\includegraphics[width=0.33\textwidth, height=\heighfactor\textwidth]{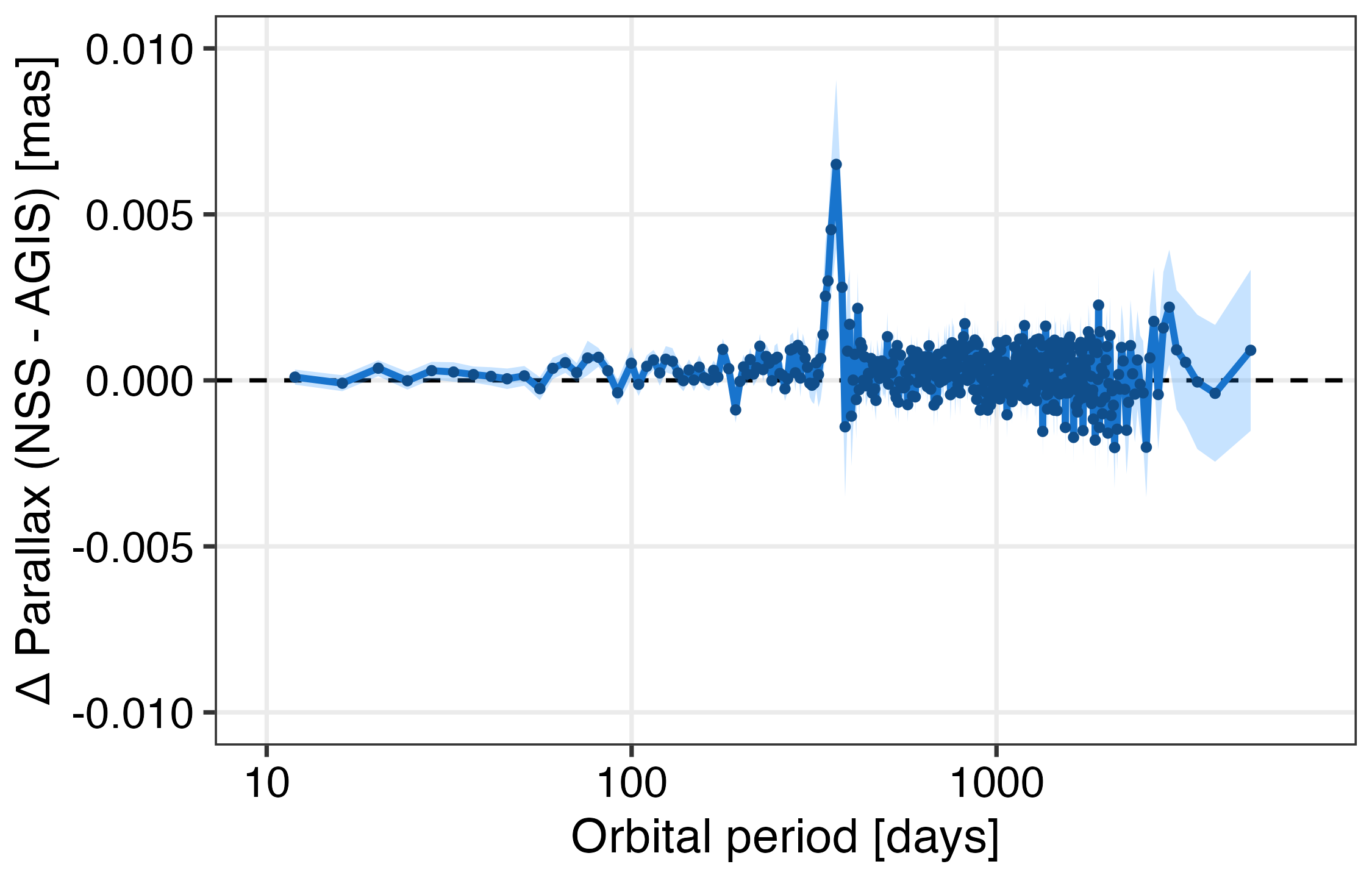}
\includegraphics[width=0.33\textwidth, height=\heighfactor\textwidth]{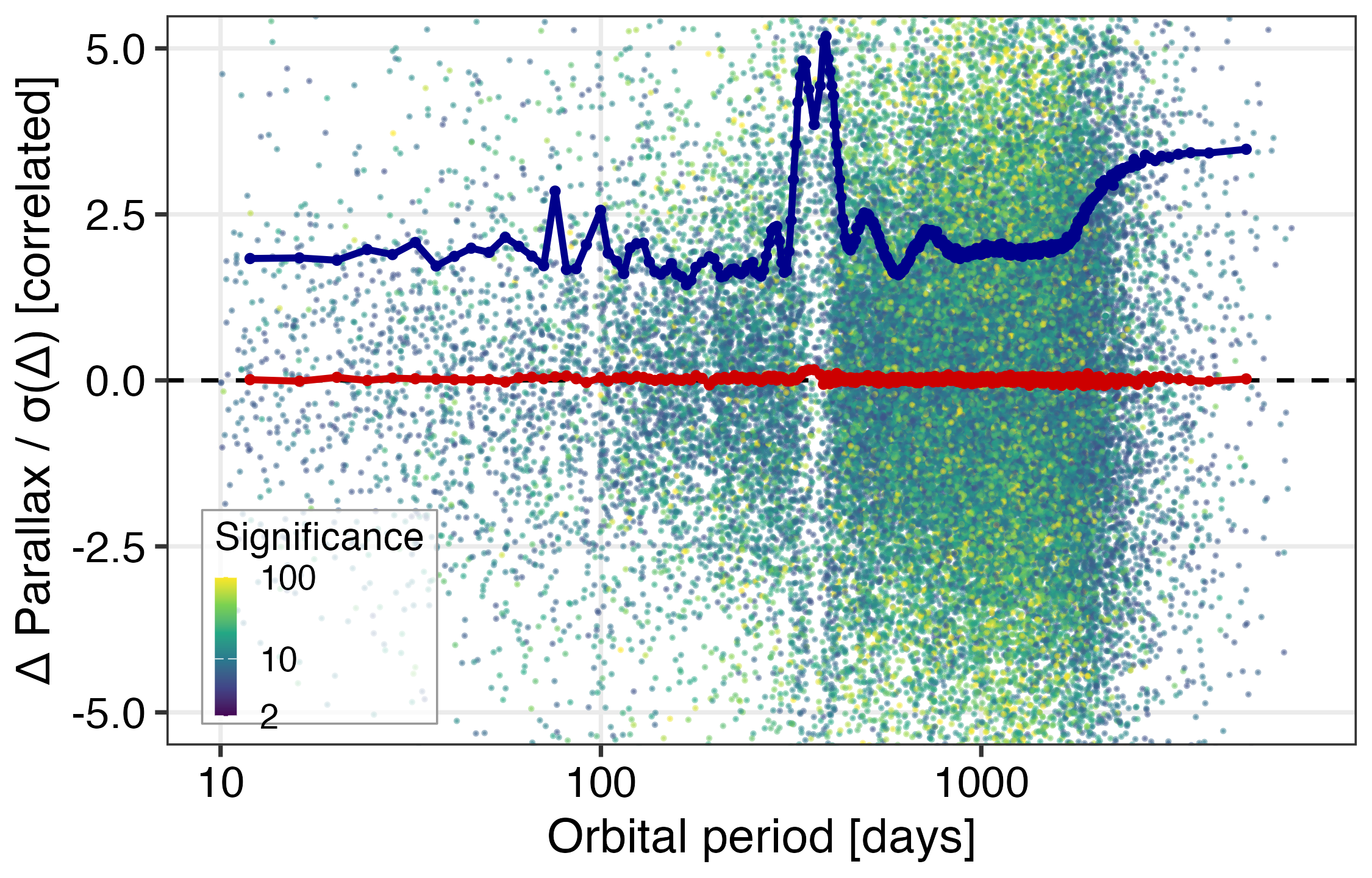}
\includegraphics[width=0.33\textwidth, height=\heighfactor\textwidth]{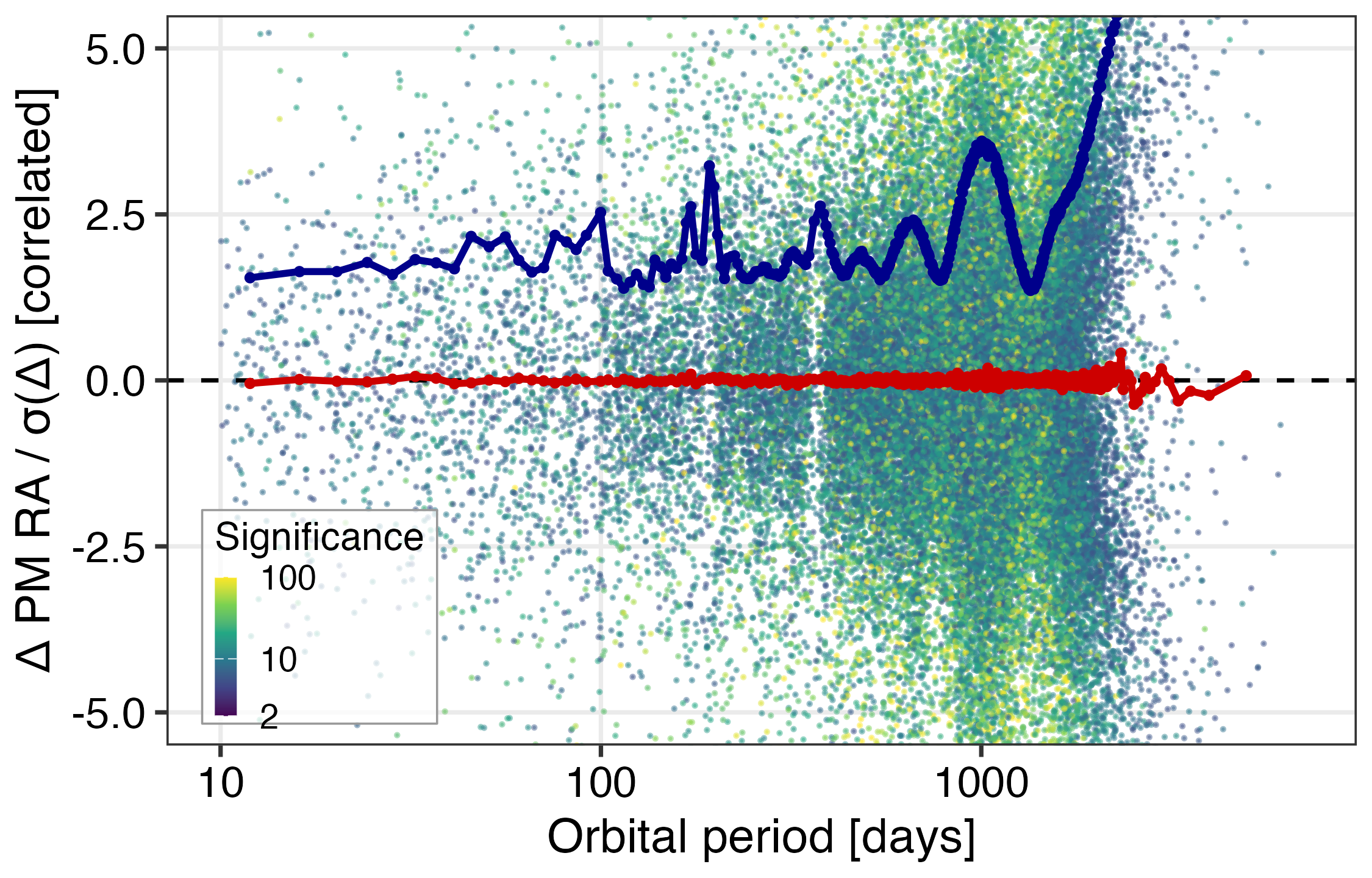}

\includegraphics[width=0.33\textwidth, height=\heighfactor\textwidth]{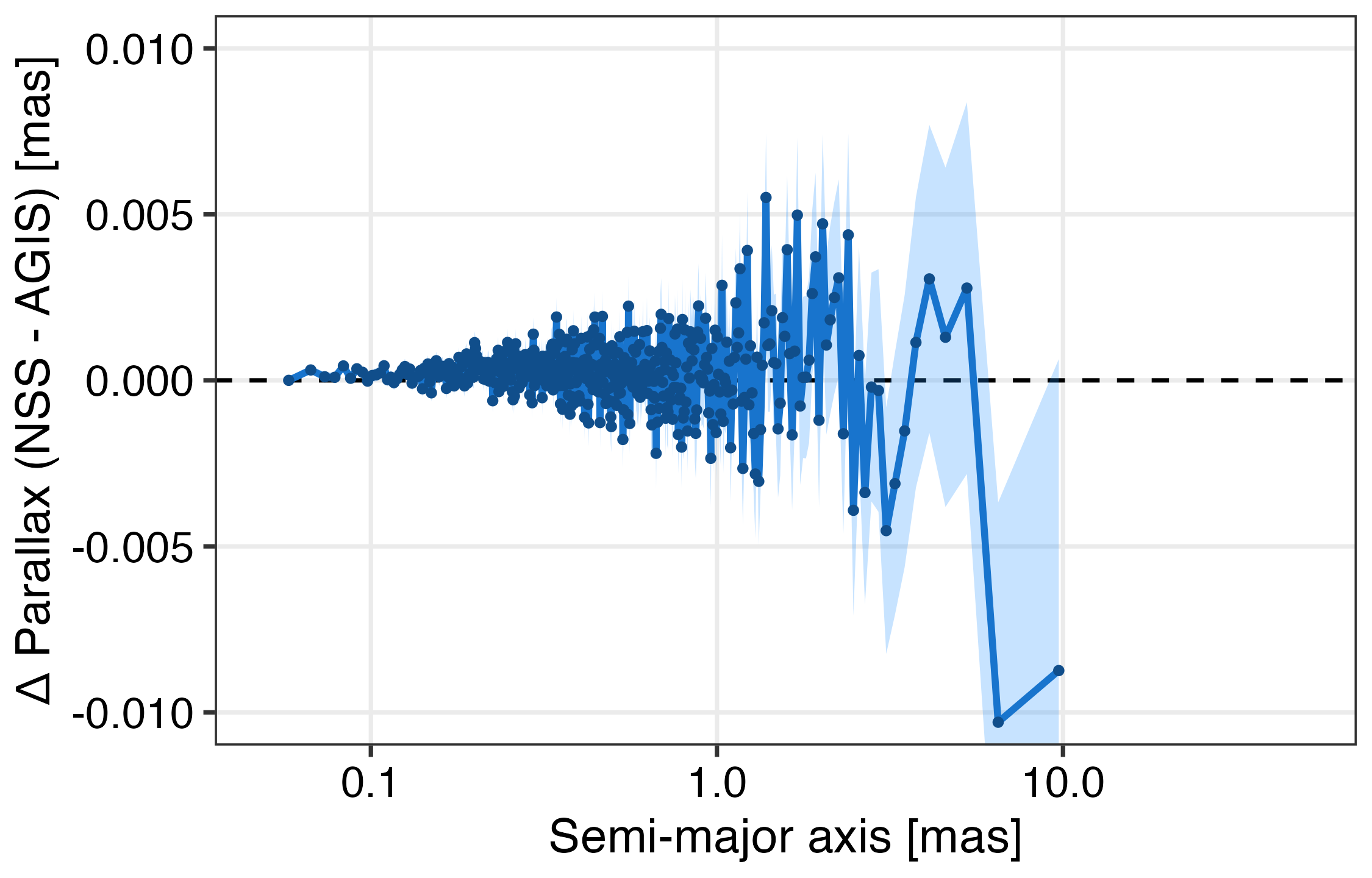}
\includegraphics[width=0.33\textwidth, height=\heighfactor\textwidth]{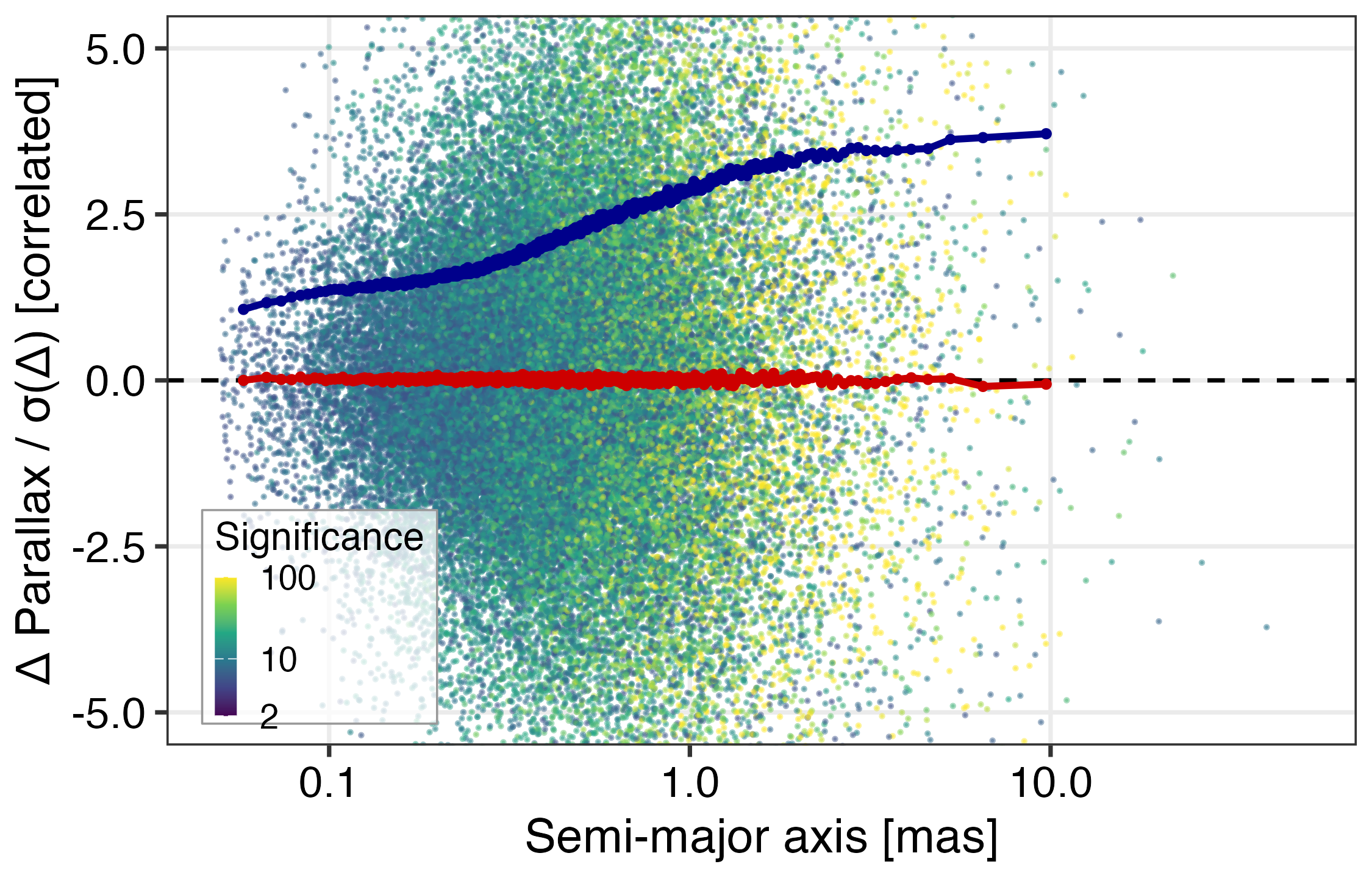}
\includegraphics[width=0.33\textwidth, height=\heighfactor\textwidth]{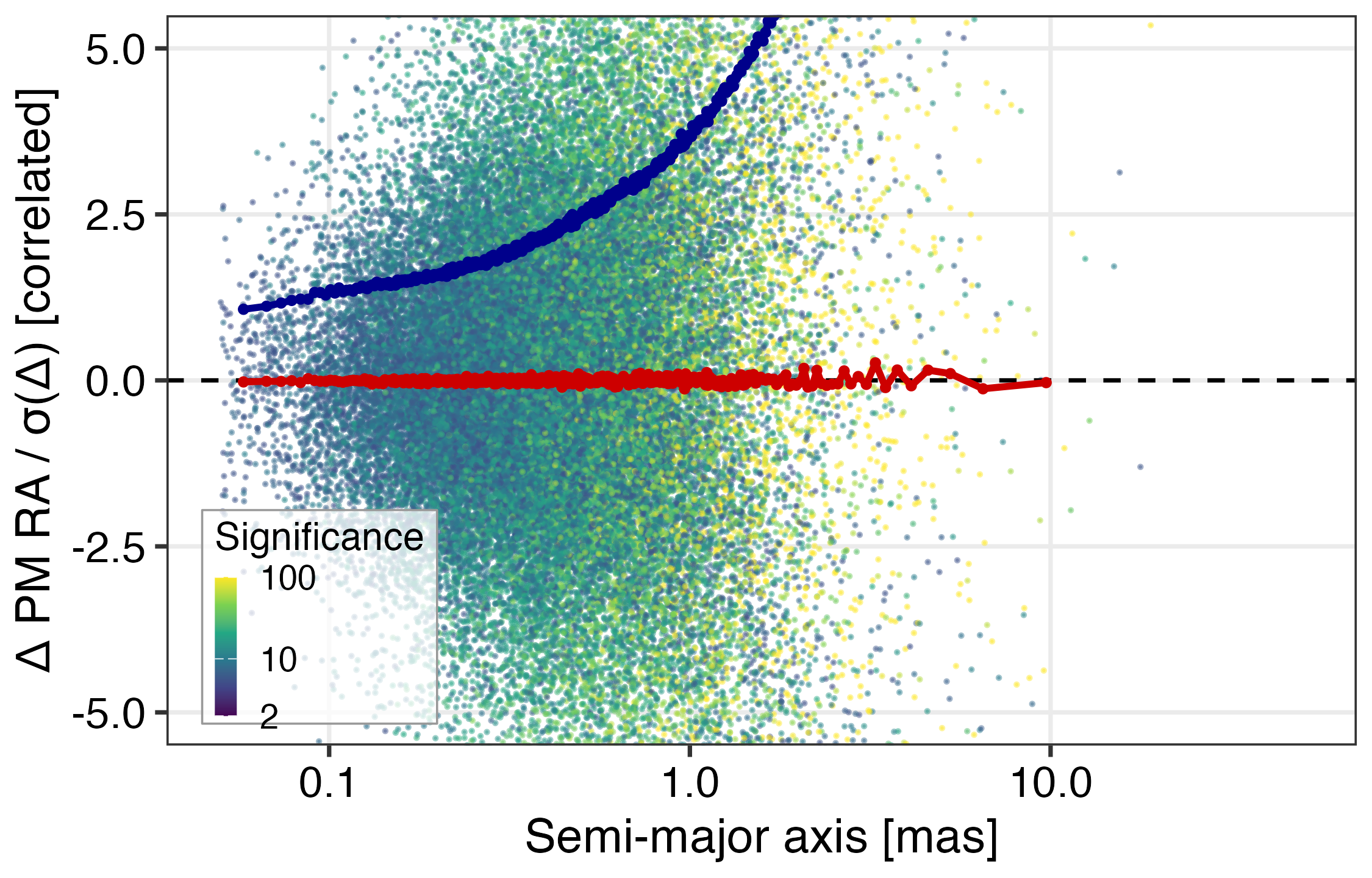}
    \caption[NSS vs AGIS]{Median differences between NSS (\fieldName{Orbital} plus \fieldName{AstroSpectroSB1}) and AGIS parallaxes. Top: differences vs period; bottom: vs semi-major axis. See \figref{fig:NSSvsAGIS} for details.}
    \label{fig:NSSvsAGIS2}
\end{figure*}

\def\heighfactor{0.20}
\def\thisSol{the \fieldName{Orbital} + \fieldName{OrbitalPoorlyConstrained} solutions, noted O/PC,}

\begin{figure*}[h]
    \centering
\includegraphics[width=\textwidth, height=\heighfactor\textwidth]{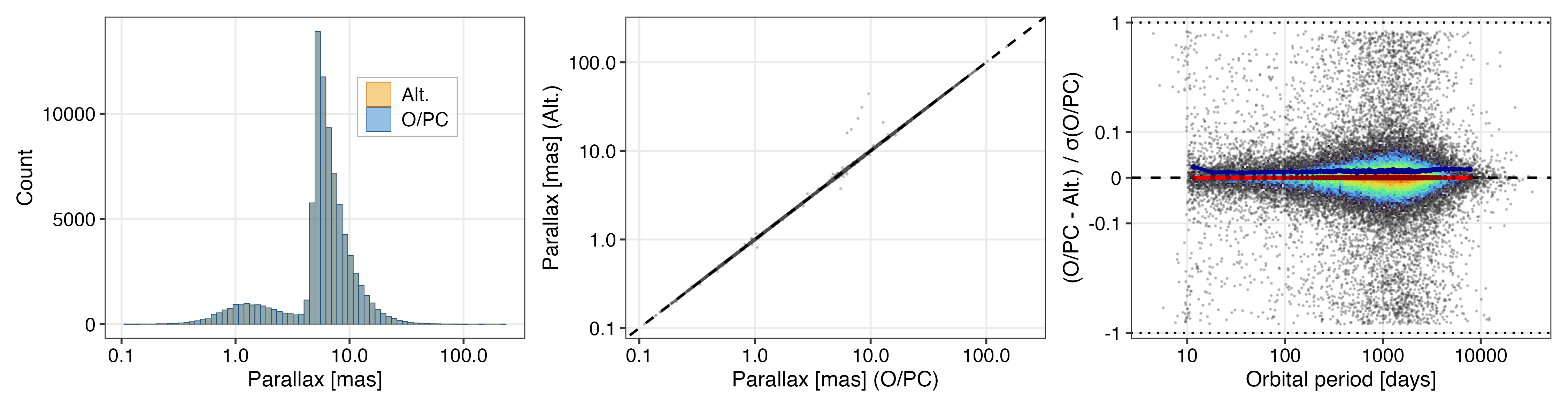}
\includegraphics[width=\textwidth, height=\heighfactor\textwidth]{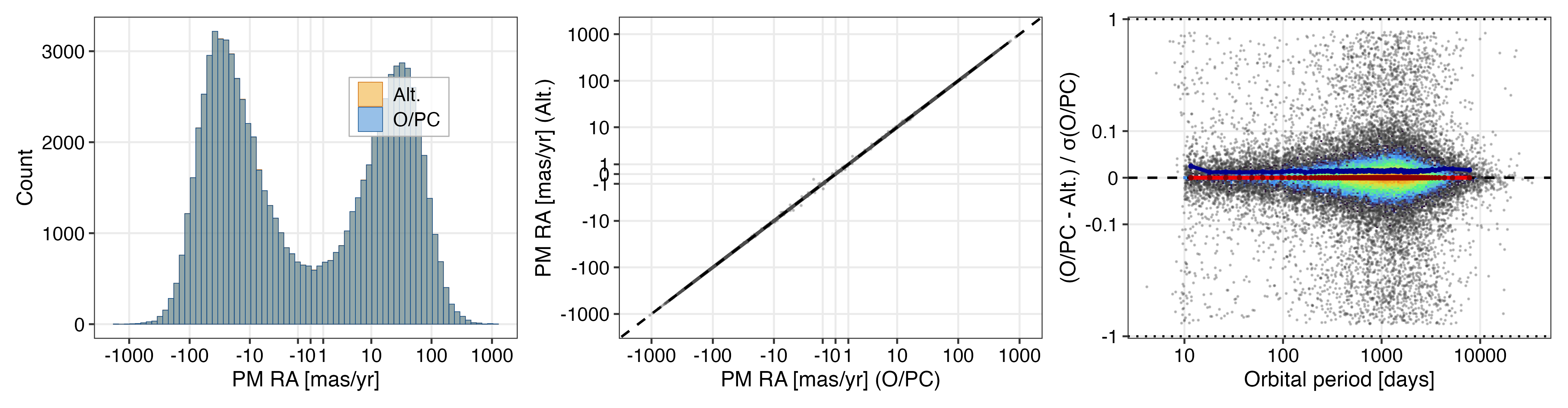}
\includegraphics[width=\textwidth, height=\heighfactor\textwidth]{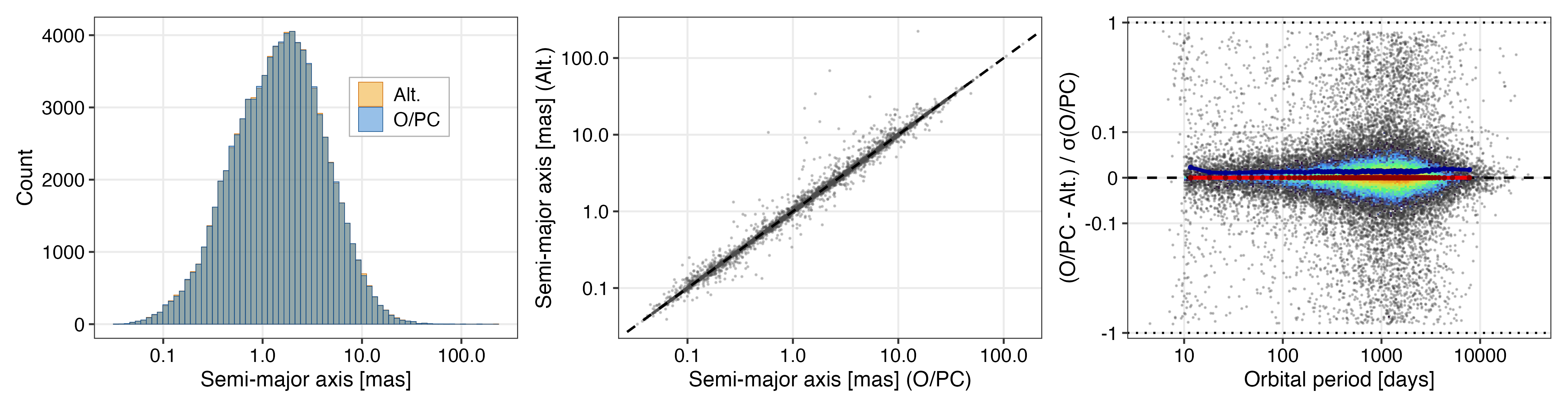}
    \caption{Differences between {\thisSol} and the \fieldName{OrbitalAlternative} solution (noted Alt) for the parallax, proper motion in right ascension, and semi-major axis, from top to bottom. Left: histogram of the two solutions (yellow: Alt, blue: O/PC) ; Middle: Alt vs O/PC; Right: differences normalised by the O/PC uncertainty vs the geometric average of the Alt and OASPC period, with density of points represented in colour gradient.
    }
\label{fig:432437astro}
\end{figure*}

\begin{figure*}[h]
    \centering
\includegraphics[width=\textwidth, height=\heighfactor\textwidth]{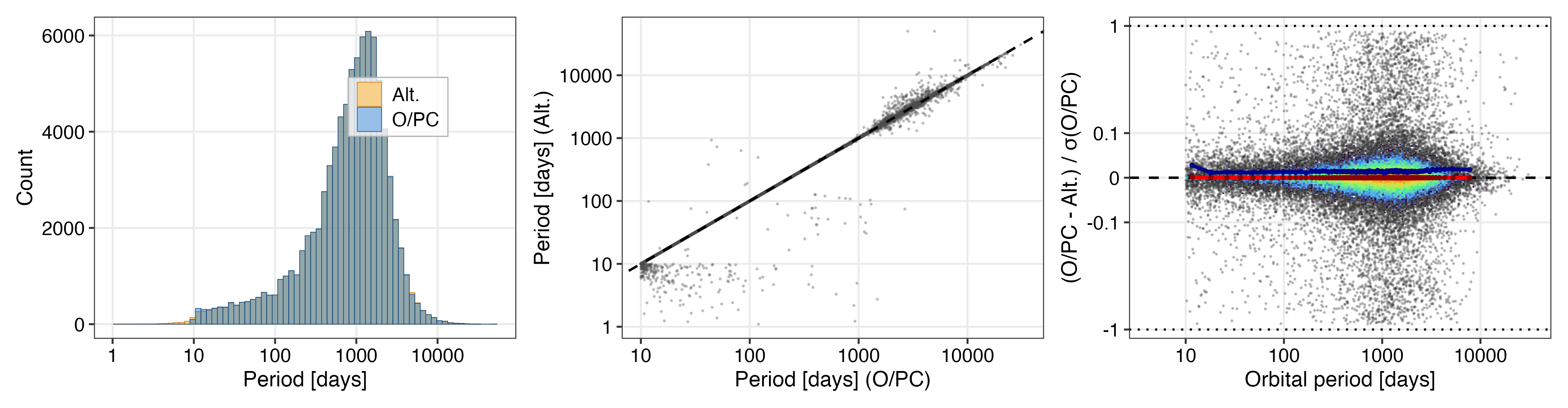}
\includegraphics[width=\textwidth, height=\heighfactor\textwidth]{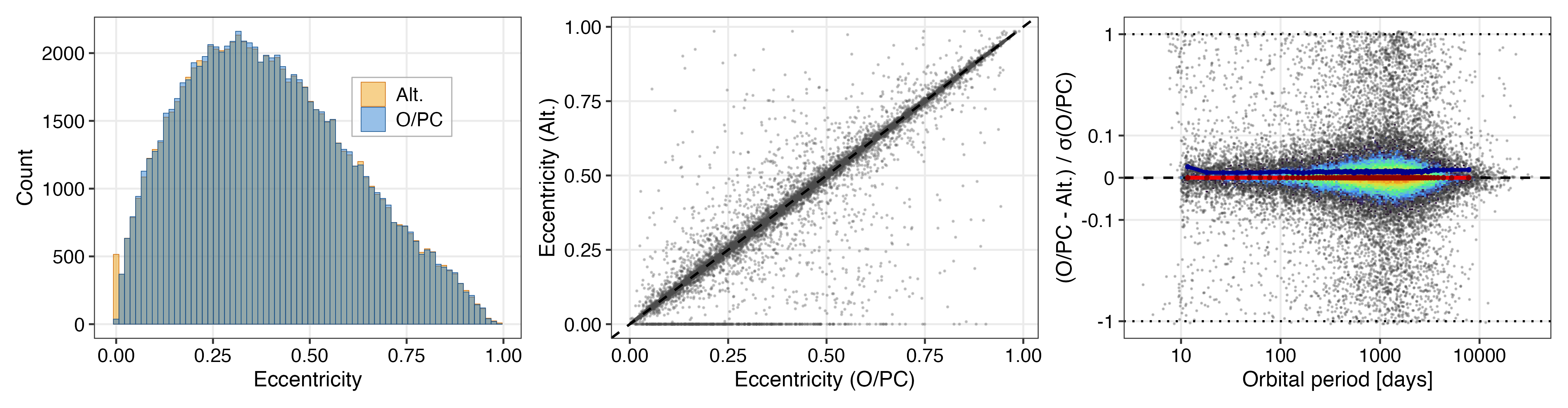}
    \caption{Differences between {\thisSol} and the \fieldName{OrbitalAlternative} solution  for period (top) and eccentricity (bottom).
    See \figref{fig:432437astro} for details.}
\label{fig:432437periodecc}
\end{figure*}

\begin{figure*}[h]
    \centering
\includegraphics[width=\textwidth, height=\heighfactor\textwidth
]{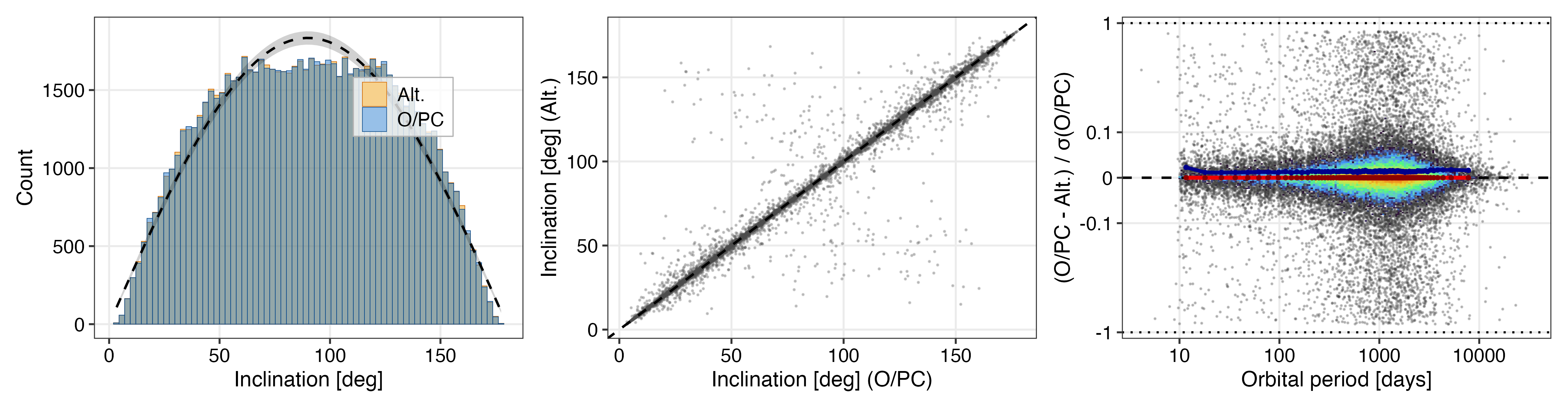}
\includegraphics[width=\textwidth, height=\heighfactor\textwidth
]{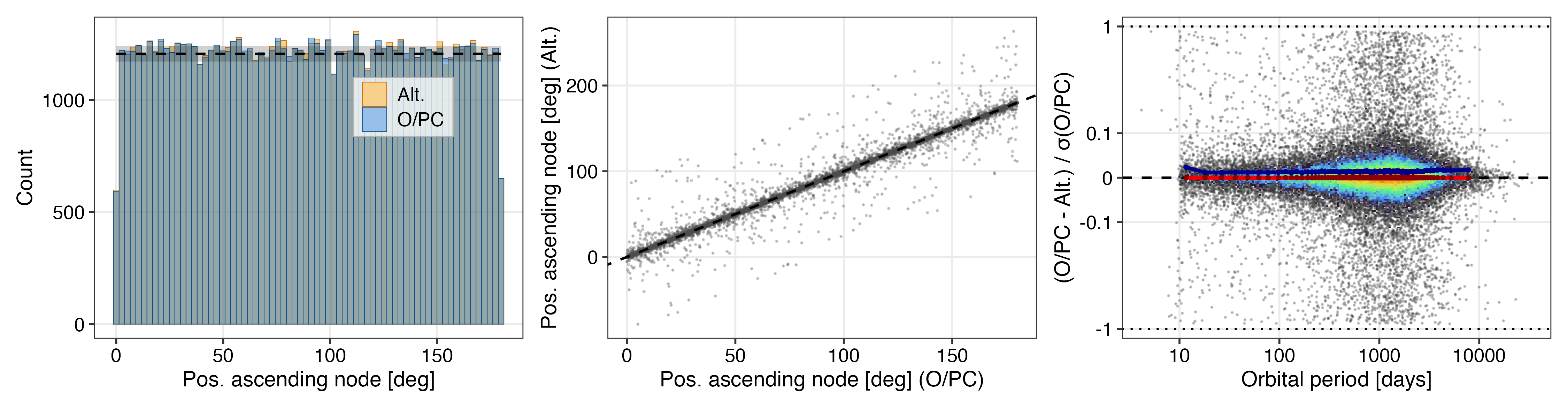}
\includegraphics[width=\textwidth, height=\heighfactor\textwidth
]{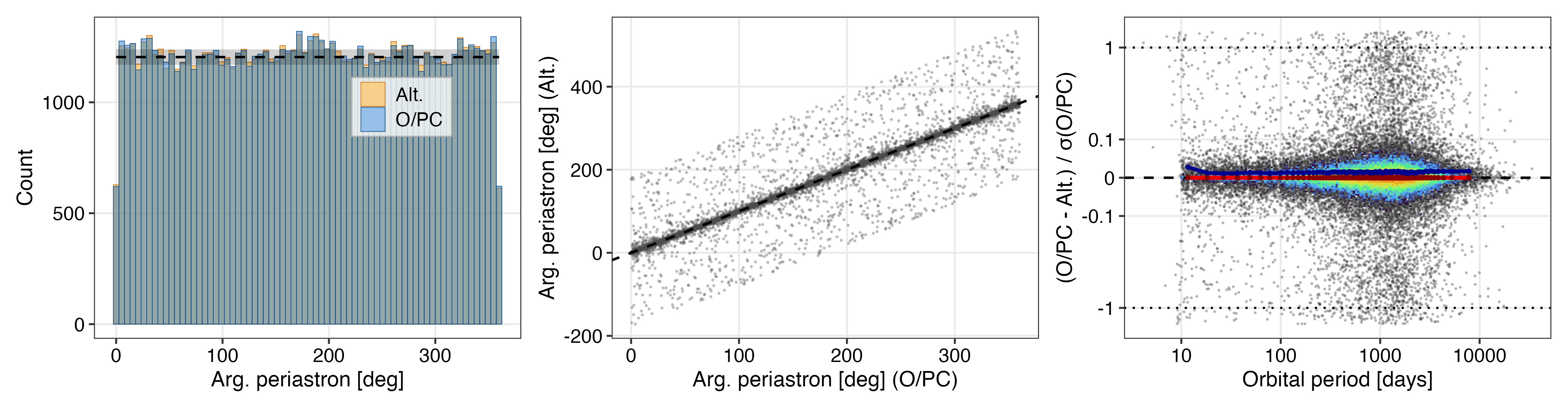}
    \caption{Differences between {\thisSol} and the \fieldName{OrbitalAlternative} solution for the orientation angles (inclination, position ascending node and argument of periastron from top to bottom). See \figref{fig:432437astro} for details.}
\label{fig:432437angles}
\end{figure*}

\def\heighfactor{0.31}
\def\heighfactor{0.22}
\begin{figure*}[h]
    \centering
\includegraphics[width=\textwidth, height=\heighfactor\textwidth]{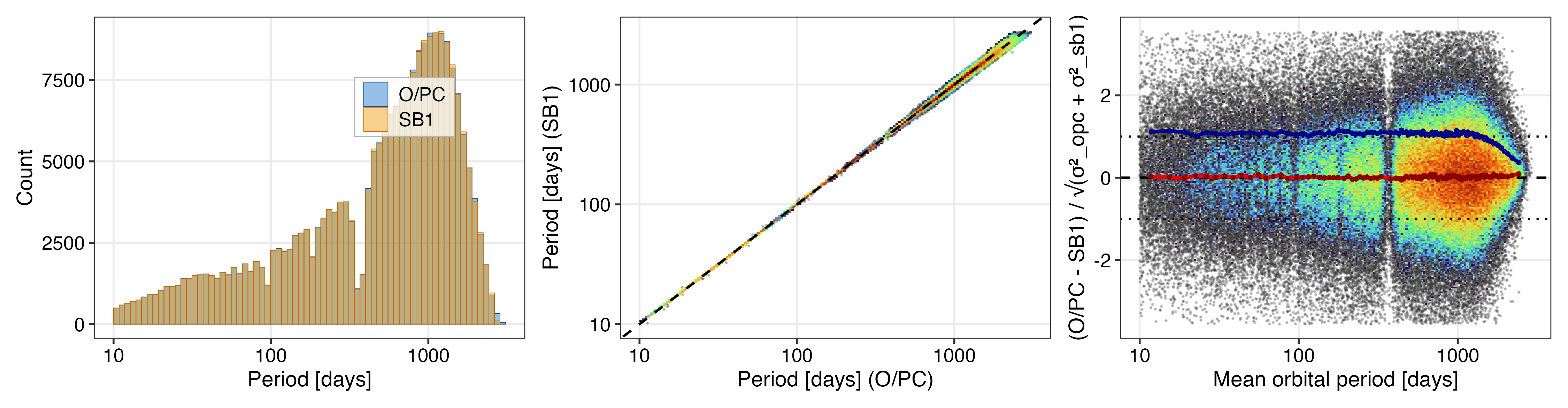}
\includegraphics[width=\textwidth, height=\heighfactor\textwidth]{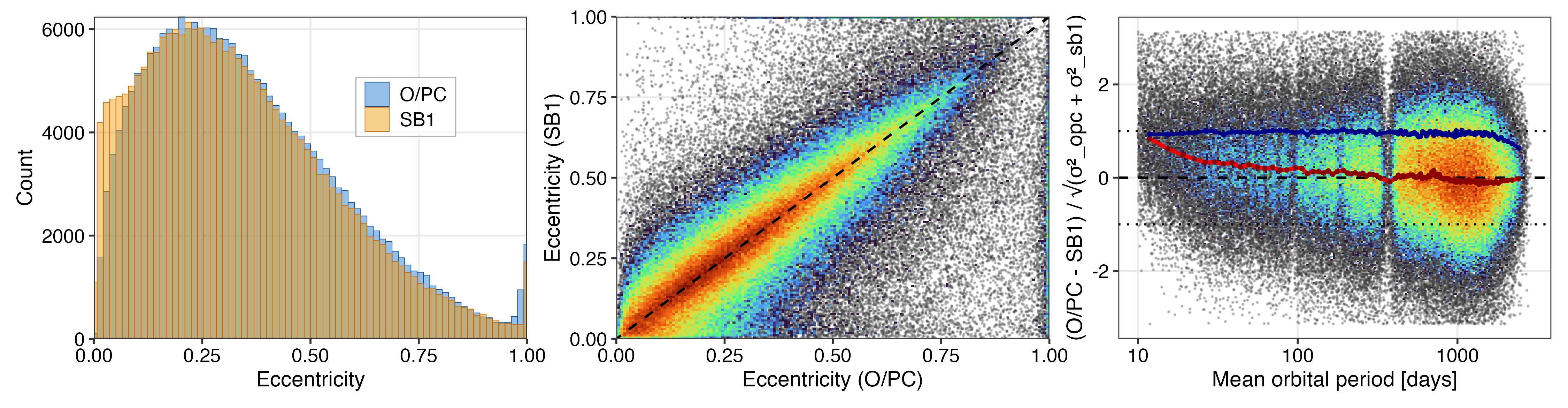}
\includegraphics[width=\textwidth, height=\heighfactor\textwidth]{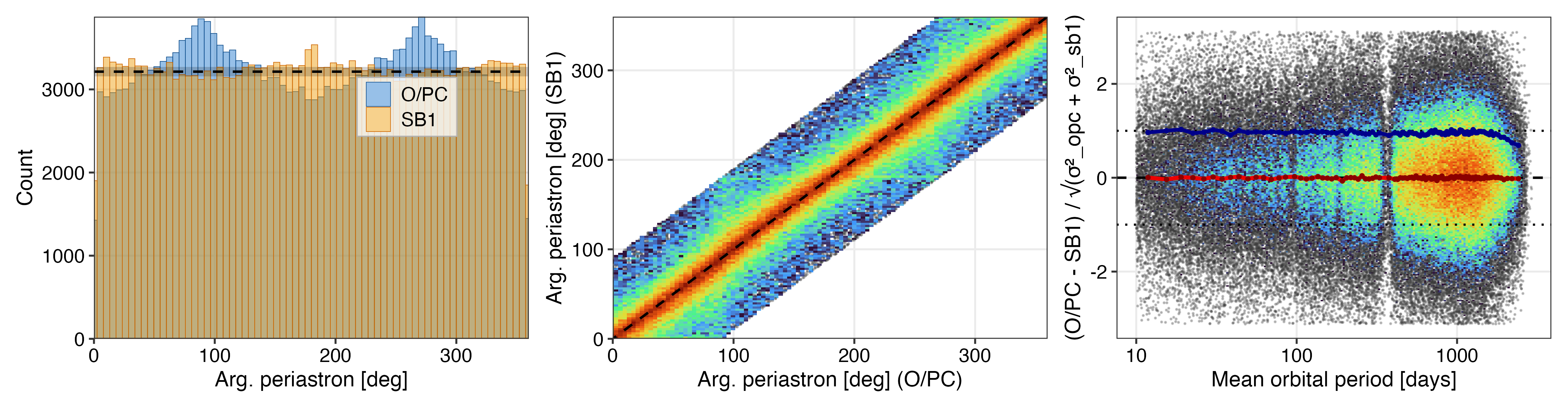}
\includegraphics[width=\textwidth, height=\heighfactor\textwidth]{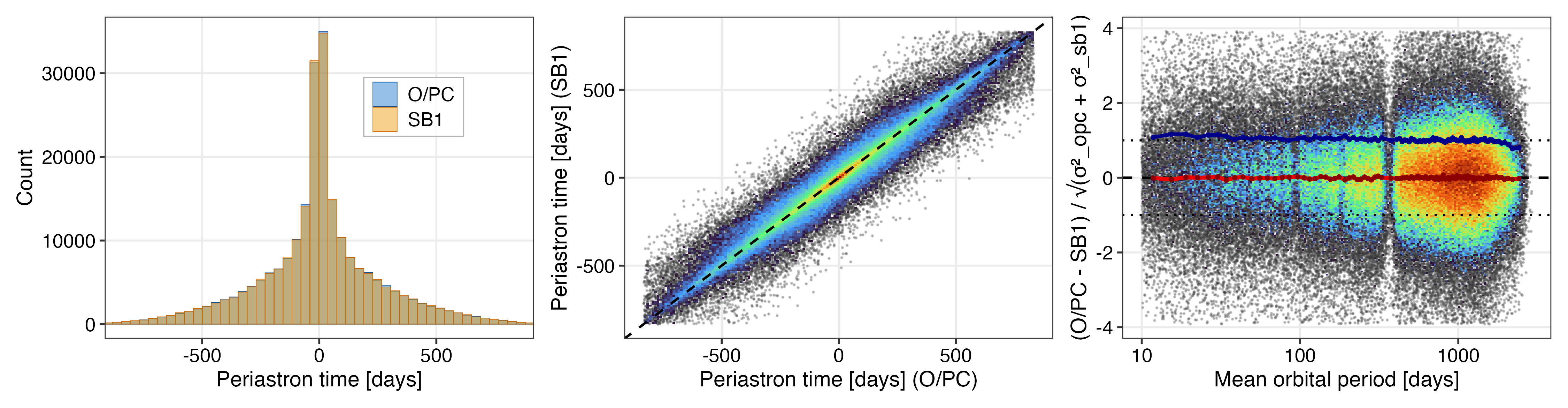}
    \caption{Comparisons between original (unpublished) orbital \fieldName{SB1} solutions for sources that are published as \fieldName{AstroSpectroSB1} combinations. For period, eccentricity, argument of periastron and time of periastron, Left: histogram of the two solutions (yellow: SB1, blue: O/PC) ; Middle: SB1 vs O/PC; Right: differences normalised by the quadratic sum of the uncertainties vs the average of the SB1 and O/PC period, with density of points represented in colour gradient, median in red, gaussian MAD in blue. In the middle and right figures, the $\omega_{\rm O/PC}$ ambiguity has been solved and expanded over 0-360$\deg$ based on $\omega_{\rm SB1}$. The O/PC periastron date has also been corrected in the middle and right figures.}
\label{fig:432434param}
\end{figure*}

\section{Missing VIMO flux}\label{sec:app_missing}

During the data processing, the field \fieldName{ref_flux_g} for \fieldName{VIMO} has not been populated in the archive. This missing average flux used is indicated in \tabref{tab:cu4nss_reflux_vimo}. Please note that the value published for \fieldName{VIMF}, \fieldName{VIML}, \fieldName{VIMA2} and \fieldName{VIMA4} is the median of flux whereas this is the average value that had been used for the processing.

\begin{table*}[t]
  \caption{Value of the reference average flux for \fieldName{VIMO} solutions.}
  \label{tab:cu4nss_reflux_vimo}
  \small\centering
  \begin{tabular}{rr | rr | rr}
    \hline\noalign{\smallskip}
    \gdr{4} source\_id & flux (e$^-$\,s$^{-1}$) & \gdr{4} source\_id & flux (e$^-$\,s$^{-1}$) & \gdr{4} source\_id & flux (e$^-$\,s$^{-1}$) \\
    \hline\noalign{\smallskip}
    100798797923874816 & 3231942 & 101358960442870528 & 360926 & 170744436288594560 & 138317\\
208536708218638208 & 193428 & 209908284552822784 & 44131 & 232284926731659136 & 530744\\
249983559241626624 & 114240 & 340698456850978432 & 23614 & 371883217954079744 & 66056\\
453310918807639168 & 31605 & 461548150687340928 & 137193 & 466011549421348224 & 20695\\
467339278432995200 & 70087 & 509360890554910336 & 3299605 & 513317899767551232 & 73889\\
513582023072716544 & 58434 & 524042192591198592 & 925161 & 527479880108956672 & 8988493\\
539626910913366016 & 305191 & 579731975490466432 & 98774 & 662867355337746304 & 462797\\
838699261986910848 & 31521 & 921886348942516864 & 2657753 & 977765217789499648 & 204418\\
997235468477954176 & 181008 & 1000215939558867456 & 19645 & 1103184722468004224 & 177793\\
1113735700466973568 & 195061 & 1117908591908994944 & 41805 & 1149193614730258688 & 1099066\\
1219216356342287232 & 341541 & 1271263560310099840 & 92037 & 1301244424900340736 & 112332\\
1350220830329440256 & 452785 & 1361635719530489984 & 101993 & 1409451590436374656 & 86717\\
1498298211635183744 & 245412 & 1508443474143703424 & 43779 & 1561491847871239680 & 255001\\
1610155309099174784 & 50705 & 1632813735487445376 & 116399 & 1701179684874451968 & 267683\\
1738944434660534656 & 85833 & 1798996358155683584 & 97093 & 1836278293505842816 & 71842\\
1843822008407421952 & 32341 & 1863963755766947840 & 185506 & 1891720823721569536 & 6683401\\
1906511935176994304 & 167831 & 1909061668281227264 & 33678 & 1922624212927398400 & 264462\\
1926507172602748032 & 1498750 & 1942063647228824448 & 116502 & 1966177208541367808 & 1323558\\
1971155384882224768 & 180719 & 1996670926588667904 & 519243 & 1999161148626687232 & 362006\\
2002350419545056128 & 29331 & 2024979880722916608 & 63101 & 2025036844810396160 & 226277\\
2029905482299047040 & 204078 & 2051565418993974912 & 702803 & 2060598697299549696 & 188617\\
2075351016605875328 & 81705 & 2084815715771774464 & 661512 & 2114735385658766592 & 158375\\
2135172042647386368 & 125269 & 2156463776078611712 & 1081128 & 2179335267214938752 & 880792\\
2193616755020113536 & 190542 & 2198798341012315136 & 82336 & 2238537199491802240 & 962093\\
2273075711577614720 & 326037 & 2277929333858561536 & 34983 & 2369275724805856640 & 73699\\
2604144916171575680 & 67603 & 2607500243407129600 & 139007 & 2733544034463035520 & 116816\\
2826865152590874112 & 61104 & 2860029515660059776 & 28727 & 2869179582708054912 & 65131\\
2894305966026592128 & 62116 & 2906327094151617408 & 192640 & 2912997594978306432 & 777398\\
2922328359894400256 & 1202073 & 2928001874259442432 & 573111 & 2930030267048939392 & 716870\\
2957955800806229632 & 109061 & 2963494521908963968 & 308717 & 2976702439697559040 & 111951\\
2981720507687881472 & 70501 & 3007666233323105664 & 88581 & 3012291977522721920 & 49696\\
3022431678050877824 & 177636 & 3110387243858840704 & 280498 & 3112795865816444928 & 138451\\
3149796283217560320 & 224609 & 3206503702795085568 & 66283 & 3306347364418120192 & 60834\\
3364478574242489088 & 144823 & 3376801458186850304 & 43281 & 3515945406297212416 & 5773824\\
3554680655483675136 & 123242 & 3636046921120692992 & 2669702 & 3662513128073681024 & 28413\\
3667935678903733248 & 985709 & 3880205263458233600 & 114453 & 4035449192898183296 & 330861\\
4069378193231120512 & 167523 & 4108774863089345408 & 521764 & 4114559359397904896 & 352360\\
4180632762623750656 & 64884 & 4204110527029995136 & 311985 & 4289916556211509120 & 413195\\
4295879684492629120 & 92815 & 4308187862502556032 & 2896159 & 4393913240736766464 & 280616\\
4441768767078851968 & 253483 & 4466340103180760704 & 93062 & 4519471803598504320 & 888493\\
4531499842312833792 & 292836 & 4543711155879454976 & 110831 & 4543911748032072832 & 148782\\
4583434208889857152 & 70171 & 4597156663759579520 & 121709 & 4615325062614695936 & 213219\\
4616408665683650816 & 161939 & 4672979775883238144 & 245526 & 4812453650500641664 & 139236\\
5006222783685872768 & 190373 & 5070651897330910976 & 1005830 & 5139342408807143168 & 691903\\
5255202347116908800 & 436597 & 5303294470289151104 & 1093792 & 5311728308600036608 & 191188\\
5323479304755873152 & 3191963 & 5369546093176703872 & 28416 & 5399303172779467776 & 78338\\
5448044695037722496 & 95164 & 5465210511088123520 & 158525 & 5510387828968085120 & 1387104\\
5519392756183625728 & 361262 & 5519426085129813120 & 46552 & 5520216225977649024 & 2865176\\
5548250680114562432 & 169231 & 5554038230133424768 & 182368 & 5556757807722088192 & 720420\\
5578429388066099840 & 258423 & 5585840813692767744 & 384473 & 5600678693057583616 & 963139\\
5607212815777279488 & 1005047 & 5608101904065789184 & 403627 & 5621637682477223040 & 356849\\
5622874774802006016 & 65725 & 5626289617398754432 & 3211053 & 5661733233706488832 & 55623\\
5662811781598122112 & 46637 & 5698227016771794816 & 128171 & 5699275920807943552 & 35448\\
5712607121337632768 & 194515 & 5715504330170496256 & 169113 & 5799964969444467584 & 38212\\
5823919548251034880 & 44077 & 5826952825977435904 & 113583 & 5829732357004284288 & 108795\\
5832108195495202560 & 83759 & 5834045569363942528 & 292272 & 5848472742412185344 & 1138620\\
5850103764882076032 & 139480 & 5851356692706882944 & 25395 & 5852970015519018240 & 104170\\
5854107430282649728 & 21335 & 5871062724230629888 & 107430 & 5883433363865562752 & 90879\\
5974157847854133504 & 40716 & 5997857408673511424 & 248913 & 6015313594556186752 & 191677\\
6036673433303308160 & 123146 & 6054299979119288576 & 2543800 & 6055827024626964480 & 224847\\
6064683178474767488 & 200665 & 6074037174875420032 & 43056 & 6075539721930163072 & 619956\\
6123633498690439296 & 485370 & 6130339694992401536 & 344919 & 6264845082720999808 & 1553911\\
6283438717693701376 & 144381 & 6284813760063464320 & 31621 & 6288281654097187584 & 179645\\
6387337721795514752 & 78598 & 6430470738320908928 & 189698 & 6447707919547919104 & 136785\\
6631123879452891648 & 3698167 & 6644164774549708032 & 131855 & 6718607995284001792 & 179786\\
6730203376193388032 & 147967 & 6731320617445255552 & 96744 & 6828579705185160064 & 1326195\\
6863532737455978112 & 2779905 & 6887630699440385792 & 3453051 &&\\
\hline
  \end{tabular}
\end{table*}
\end{appendix}
\end{document}